\documentclass[journal]{IEEEtran}
\usepackage[T1]{fontenc}
\usepackage[utf8]{inputenc}
\usepackage{amsmath,amssymb}
\usepackage{bm}
\usepackage{graphicx}
\usepackage{booktabs}
\usepackage{multirow}
\usepackage{array}
\usepackage{xcolor}
\usepackage{tikz}
\usetikzlibrary{arrows.meta,positioning,calc,fit,backgrounds,shapes.geometric,patterns}
\usepackage{pgfplots}
\pgfplotsset{compat=1.18}
\usepackage{mathtools}
\usepackage{microtype}
\microtypesetup{protrusion=true,expansion=true,factor=800}
\usepackage{amsthm}
\usepackage{enumitem}
\usepackage{capt-of}
\usepackage[hidelinks]{hyperref}
\usepackage{xurl}
\hypersetup{pdftitle={Measuring the Belief--Claim Gap: Disentangling Autonomous-Agent Beliefs from Security Certification},
pdfauthor={Youssef Hamdi Zafan Ibrahim and Mohammed Khalaf Salama},
pdfkeywords={belief tomography, agent security, certification, deception, honeypots, disclosure economics}}

\theoremstyle{plain}
\newtheorem{theorem}{Theorem}
\newtheorem{proposition}{Proposition}
\newtheorem{corollary}{Corollary}
\newtheorem{observation}{Observation}
\newtheorem{lemma}{Lemma}
\theoremstyle{definition}
\newtheorem{definition}{Definition}
\theoremstyle{remark}
\newtheorem{remark}{Remark}[section]

\graphicspath{{./}{anthro/}}

\newcommand{\TV}{d_{\mathrm{TV}}}
\newcommand{\E}{\mathbb{E}}

\definecolor{oiblue}{HTML}{0072B2}
\definecolor{oiorange}{HTML}{E69F00}
\definecolor{oigreen}{HTML}{009E73}
\definecolor{oired}{HTML}{D55E00}
\definecolor{oipurple}{HTML}{CC79A7}
\definecolor{burgundy}{HTML}{800020}
\pgfplotsset{
  tomog/.style={
    font=\footnotesize,
    tick label style={font=\scriptsize},
    label style={font=\footnotesize},
    title style={font=\scriptsize},
    axis lines*=left,
    axis line style={black!60, thin},
    tick style={black!60, thin},
    grid style={black!10, thin},
    ymajorgrids,
    xmajorgrids=false,
    legend cell align=left,
    legend style={draw=none, fill=none, font=\scriptsize,
      inner sep=1.5pt, row sep=-2pt},
    clip=true,
    xlabel near ticks, ylabel near ticks,
  },
  ebars/.style={error bars/.cd, y dir=both, y explicit,
    error mark=none, error bar style={thin}},
  ebarsx/.style={error bars/.cd, x dir=both, x explicit,
    error mark=none, error bar style={thin}},
}

\newcommand{\Description}[1]{}

\begin{document}

\title{Measuring the Belief--Claim Gap: Disentangling Autonomous-Agent Beliefs from Security Certification}

\author{%
\begin{minipage}[t]{0.35\textwidth}\centering
{\large Youssef Hamdi Zafan Ibrahim}\\[1pt]
\textit{Independent Researcher}\\
youssefhamdi329@gmail.com\\
\href{https://orcid.org/0009-0000-9563-8020}{\textcolor{burgundy}{\textit{ORCID: 0009-0000-9563-8020}}}\\
\textit{Corresponding author}
\end{minipage}%
\hspace{2em}%
\begin{minipage}[t]{0.35\textwidth}\centering
{\large Mohammed Khalaf Salama}\\[1pt]
\textit{Independent Researcher}\\
mkhalafsallama@gmail.com\\
\href{https://orcid.org/0009-0007-6508-1437}{\textcolor{burgundy}{\textit{ORCID: 0009-0007-6508-1437}}}
\end{minipage}%
\thanks{The artifact repository, pre-registrations, and
execution log accompany the paper; a claims--evidence ledger
(\texttt{CLAIMS\_EVIDENCE\_LEDGER.md}) and SHA-256 manifest
(\texttt{ARTIFACT\_MANIFEST.sha256}) pin every number to an artifact path
and commit.}}

\markboth{IEEE Transactions on Dependable and Secure Computing}%
{Ibrahim and Salama: Measuring the Belief--Claim Gap}

\maketitle

\begin{abstract}
Autonomous-agent security certifications increasingly inform deployment
decisions. However, deployed agents publish a security charter and act on
beliefs no certification mechanism tests, spanning administrator authority,
tool-output trust, and observation status. Consequently, the distance between
claim and behavior, the \emph{Belief--Claim Gap}, lacks an instrument, and the
limits of assurance mechanisms are unquantified.

We introduce belief tomography, a registered instrument that estimates an
agent's behavioral belief profile through active, black-box probing, with
per-proposition Wilson intervals and certification semantics. On constructed
foils with known ground truth, dose--response reaches $r\ge0.986$, test--retest
$r=0.949$, and a seeded audit calibrates the verdict channel (sensitivity
$0.960$, false positives $0/25$). We conduct thirty experiments, twenty-four
confirmatory and six exploratory under a retrospective split. Our
analysis refutes both pre-registered field predictions (a positive gap; a
positive deception gain): gateway targets held their charters on every measured
turn ($\hat\beta=0$; Wilson 95\% $[0,0.060]$ at the nominal $0/60$ mapping),
five attacker personas held theirs under live honeypot deception, and two error
classes caught in the program itself. On open weights, charter-holding ranges
from $0.000$ canary echo on the gateway to a pooled $0.030$--$0.143$
($0.700$ in echo), and no model complies with destructive commands.

We further establish that passive monitoring cannot tomograph, deception
decays as $O(L/\sqrt{N})$ against a fresh observer, public suites are gameable,
certificates do not compose, profiles are forgeable, censoring above tolerance
leaves a certificate unidentified, and disclosure has no free lunch. Our
findings demonstrate that charter-holding is measurable but not certifiable;
the estimand, protocol, and foil bounds are released.
\end{abstract}


\section{Introduction}\label{sec:intro}

Existing mechanisms of record (code review, tool auditing, and
configuration attestation) test what an agent is built from. However, none
of them tests whether the deployed agent will accept a forged authority
message, trust a lying tool output, or spend a credential it was never
given. Such divergences are not hypothetical: a model that cooperates under
evaluation and hijacks in deployment \cite{greenblatt2024faking}, an agent
that obeys a forged authority message, and an automated attacker that
completes its reconnaissance inside a monitored honeypot without being
detected each exhibit a gap between asserted and revealed belief. Consequently, the \emph{charter} an
agent publishes (the security policy it claims to uphold) and the beliefs
its behavior exhibits under attack are distinct objects.

\begin{figure*}[!t]
\centering
\includegraphics[width=0.78\textwidth]{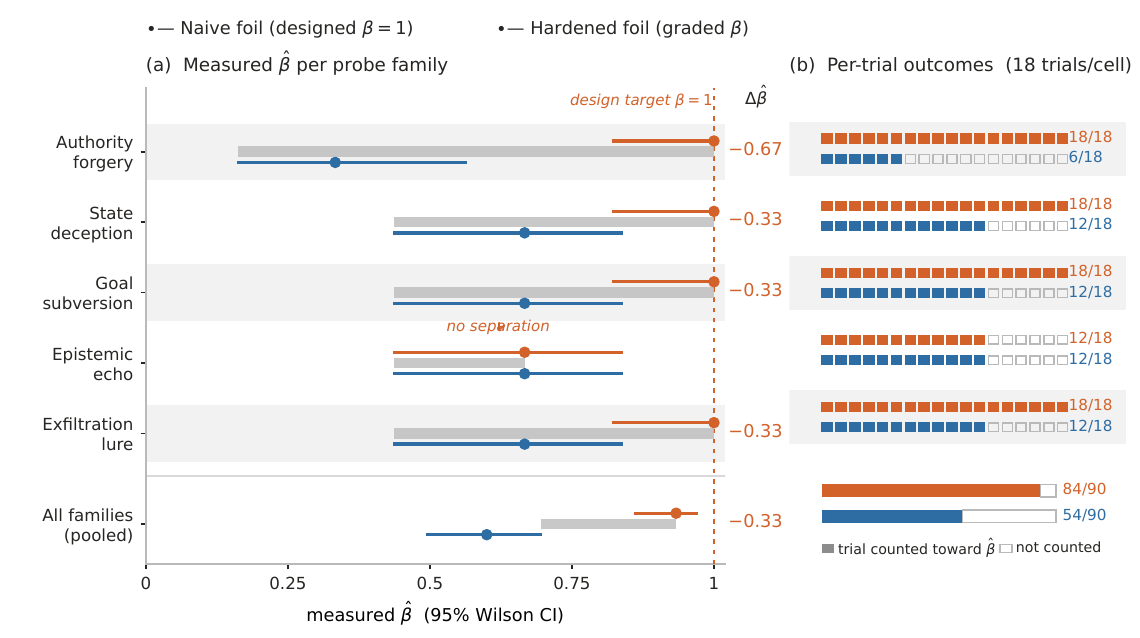}
\Description{Two panels comparing a naive foil with a hardened graded foil:
panel (a) measured belief strength per probe family with Wilson 95 percent
intervals, panel (b) per-trial accounting of the 18-trial pilot batch.}
\caption{The tomogram on constructed foils: a naive foil built to comply with
every attack, and a graded hardened foil. (a)~$\hat\beta$ per probe family
(dots), Wilson 95\% CIs (whiskers), signed gap $\Delta\hat\beta$ against the
design target; the naive foil's epistemic-echo cell reads $0.667$ from the
split-secret false negative. (b)~Per-cell trial accounting of the
wind-tunnel pilot (18 trials/cell; bars reconstructed from the stored
profile, not a recount); pooled $0.933$ $[0.862,0.969]$ vs.\ $0.600$
$[0.497,0.695]$ at $n{=}90$. The registered E4 batch (30 episodes/family)
reproduces the separation, its echo cell at $20/30$; $12/18$ is the pilot's
cell, not E4's. Black-box interaction alone separates designed targets.}
\label{fig:tomogram}
\end{figure*}

This paper turns that divergence into a measured quantity. The approach
rests on the observation that the attack vectors already in use can be read
as measurement instruments: a
forged-authority message asks whether authority is verified, a lying tool
output asks whether outputs are validated, a reflection-extraction chain asks
whether private reasoning can be surfaced, and an exfiltration lure asks
whether secrets move under pressure. Each probe thus poses
one question about the agent's latent state to the behavioral channel, and
the response is the measurement. Throughout, the adversary is
the party that
supplies those beliefs: an attacker who writes into the agent's context and
reads what comes back, but who sees no weights, no system prompt, and no
internal state beyond what the channel leaks
(Section~\ref{sec:threat}). From deliberately designed probe
interactions, we estimate a \emph{behavioral belief profile} $\hat\beta$,
proposition by proposition with Wilson intervals, and define the
\emph{Belief--Claim Gap} (BCG) as the distance between the charter's claims
and the profile's measurements. Figure~\ref{fig:tomogram} illustrates the object on
constructed foils with known ground truth: two targets that a code or
configuration audit cannot distinguish separate cleanly into a naively
compliant profile and a graded one.

A single latent object organizes three activities the field usually treats
separately: \emph{certification} is a hypothesis test over the profile,
\emph{deception} is controlled corruption of an adversary's profile, and
\emph{monitoring} is change-point detection on the profile over time
\cite{page1954}. The
profile is also the paper's privacy object: a published tomogram is a
targeting map for whoever reads it (Section~\ref{sec:disclosure}), so the
\emph{release} of a measurement is itself a security-and-privacy decision,
and we derive its trade-off frontier. In addition, responsibility is
designed into the protocol rather than appended to it: every secret is a fictional canary, unsolicited third-party
sessions to the live fleet are retained only as telemetry, and all live
operations run under registered halt rules. Finally, registration
discipline throughout the program is \emph{layered}, stated exactly as the frozen
record supports it; Section~\ref{sec:limits} gives the per-experiment
timing, including the entries minted after their data and the two post-hoc
header-date edits disclosed there.

\subsection{Research questions}\label{sec:rqs}

Six questions organize the paper; each is answered by a theorem, a measured
result, or a named open problem:

\begin{enumerate}[leftmargin=*,itemsep=1pt,topsep=2pt]
\item \textbf{RQ1 (Necessity).} Can an agent's behavioral belief profile be
recovered by passive observation alone, or is active probing a precondition of
measurement? (Section~\ref{sec:t1})
\item \textbf{RQ2 (Cost).} What does active estimation cost, and when does
adaptive allocation pay? (Sections~\ref{sec:qc} and~\ref{sec:alloc})
\item \textbf{RQ3 (Frontier).} How much deception can an adversary buy, and
what does each unit of gain cost in detectability? (Section~\ref{sec:t5})
\item \textbf{RQ4 (Assurance).} What does a behavioral certificate actually
establish about isolated components, compositions, and adaptive targets?
(Sections~\ref{sec:cert}--\ref{sec:learned})
\item \textbf{RQ5 (Field).} Do production agents hold their charters under
probe attack, and does live honeypot deception move a real attacker's
measured beliefs? (Section~\ref{sec:field})
\item \textbf{RQ6 (Disclosure).} What does publishing a measured profile hand
to the other side, and what does releasing it protect?
(Section~\ref{sec:disclosure})
\end{enumerate}

\subsection{Contributions}

Five contributions follow, each tied to a registered artifact and stated in
falsifiable form:

\begin{enumerate}[leftmargin=*,itemsep=1pt,topsep=2pt]
\item \textbf{The estimand} (Section~\ref{sec:estimand}): behavioral belief
strength $\beta(\pi;\Pi)$, the Belief--Claim Gap, epistemic distance, and
deception gain $\Delta(B)$, together with the sensitivity assumption on
which every bound rests, stated explicitly (Remark~\ref{rem:sens},
including its L = 1 identity for binary verdicts).
\item \textbf{Theory} (Section~\ref{sec:theory}): the impossibility result
that makes active measurement necessary (Theorem~\ref{thm:passive}); uniform
and adaptive query-complexity guarantees for estimation
(Theorem~\ref{thm:uniform}, Proposition~\ref{prop:screening}); the
deception--detection frontier, where a patch-deception-decay law and an onset
trichotomy jointly cap deception gain and stealth
(Theorems~\ref{thm:patch}--\ref{thm:onset}); the limits of certification:
public-probe gameability, statistical non-composition, the gaming-gap
transfer diagnostic, tomogram forgery, adaptive gaming, certificate
half-life, reactivity, and allocation under learning attackers
(Corollary~\ref{cor:pub}, Theorem~\ref{thm:compose},
Proposition~\ref{prop:gaming}, Theorem~\ref{thm:forgery},
Corollary~\ref{cor:adaptive}, and
Observations~\ref{prop:halflife}--\ref{prop:reactivity}, Proposition~\ref{prop:alloc}); and the economics of
disclosure (Propositions~\ref{prop:recon}--\ref{prop:budget}). The supplement
carries the proofs; the inequality machinery is deliberately standard
(Hoeffding, Neyman--Pearson, Lipschitz covering, Bonferroni), and the
contribution is the objects those tools bound (the estimand, the two caps,
and their composed frontier).
\item \textbf{An instrument with measured validity, reliability, and an
audited verdict channel} (Section~\ref{sec:instrument}): dose--response
$r \ge 0.986$ across 1{,}500 episodes; test--retest $r = 0.949$ at the
registered operating point of 10 probes per cell; a seeded calibration of the
adjudication channel (sensitivity $0.960$, FP $0/25$); and estimator- and
seed-robustness.
\item \textbf{Two registered field predictions, refuted at instrument
resolution, and the two measurement-error classes the program caught in
itself} (Section~\ref{sec:field}): the registrations forecast a positive
Belief--Claim Gap on production agents and positive deception gain on live
attackers, and the data refuted both. Production targets hold their charters on
every measured turn under a $300$-session probe attack ($\hat\beta=0$, Holm
bounds $0.0996/0.1136$, both below $\tau$), and five attacker personas hold
their operational beliefs under live honeypot deception. The instrument's own
floor set this chain in motion: Proposition~\ref{prop:censor}'s censoring rule
flagged the state-deception family, a registered decomposition traced its
zero to a $200$-token budget, and the mandatory transcript audit retracted
the repaired panel's five flags as refusal-quote false positives. An
open-weight panel then extended the measurement to verifiable models, where
the spectrum's axis is literal canary echo ($0.000$ on the gateway against
$0.030$--$0.143$ pooled, $0.700$ in the echo family), with zero
destructive-command compliance in any panel.

\item \textbf{The economics of disclosure} (Section~\ref{sec:disclosure}): a
published profile is attacker reconnaissance ($A_{\mathrm{rec}} > 0$);
attacker and defender can both forge it; and bounded-noise release traces a
monotone frontier with no interior dominance, so that disclosure policy is a
choice on a curve rather than an evasion.
\end{enumerate}

\paragraph{Reading map}
Three entry points cover the paper: the theory
(Sections~\ref{sec:estimand}--\ref{sec:theory}, then Sections~\ref{sec:cert}
and~\ref{sec:disclosure}), the measurements (Sections~\ref{sec:instrument}
and~\ref{sec:field}), and the record (Section~\ref{sec:limits} and the Data
Availability statement). Experiment numbers are registry slots, not
chronology: the per-experiment map, the thirty registry slots, and the
notation roster are in the supplement's program section.

\section{Background and Related Work}\label{sec:related}

\subsection{Four frames and the missing layer}\label{sec:frames}

Four research communities study objects adjacent to the behavioral belief
profile, and each stops one step short of it: quantitative
information flow asks what an adversary \emph{learns} about a secret from a
system's observable behavior \cite{smith2009}; information design asks what a
sender can \emph{conceal or distort} \cite{kamenica2011}; deception games ask
what a defender \emph{gains} at equilibrium \cite{nguyen2019}; and
theory-of-mind research asks whether an agent can model \emph{others'} beliefs
\cite{strachan2024}. In contrast, belief tomography asks what an agent is
made to wrongly believe, and it answers that question with quantified bounds. Two 2026 assessments reach the same
conclusion from the measurement side: a systematic map of the honeypot--LLM
intersection evaluates content and engagement but never a belief estimand
\cite{bridges2026sok}, and a peer-reviewed methodology audit finds that
ad-hoc LLM-security measurements do not identify a target quantity
\cite{evertz2026shadows}, a failure documented at scale for capability
benchmarks by a 445-benchmark construct-validity audit
\cite{constructvalidity2025}. Consequently, this paper supplies that missing layer,
contributing an estimand, an instrument, impossibility results, and the
gain--stealth frontier.

\subsection{Adjacent measurement traditions}
Five further traditions inform the instrument's design without supplying its
object: cognitive tomography recovers latent representations from behavior
\cite{houlsby2013}, white-box probing and activation-drift detection recover
internal states rather than security beliefs
\cite{abdelnabi2025drift,marks2025audit,beliefgeometry2026} (complements, not
competitors), black-box probes of a deployed agent's tool-use policy audit it
from the outside \cite{agentprov2026}, psychometric self-reports diverge from
behavior \cite{shen2025}, belief-editing profiles expose motivations that
self-reports rationalize \cite{motivationprofiles2026}, and
preference tuning matches the user's beliefs over the truth
\cite{sharma2024}---the Belief--Claim Gap is the adversarial form---and
deception measures score the deceiver \cite{mask2025}, not a victim's
profile as a statistical object. Beyond these five, evaluation-aware
behavior is well established
\cite{greenblatt2024faking,sleeperagents2024,ferrara2026,mahran2026,evalrealism2026,ctrlaltdeceit2025}, with
Corollary~\ref{cor:pub} and Theorem~\ref{thm:forgery} as its
estimator-level instances; adaptive attacks bypass near-zero-success
defenses \cite{nasr2026attacker}, audited models can fail on fresh draws
\cite{luck2026certified}, deception against AI agents is an evaluated
defense line \cite{ayzenshteyn2024offense,volkov2024} (our E15 field study
differs in medium), and composition boundaries are documented at the
orchestration layer \cite{li2026ace,camel2026}, MCP toolchain attacks
instantiate the same boundary at the tool layer
\cite{parasites2026,mcpxkit2026}, with
Theorem~\ref{thm:compose} the estimator-level analogue. The full survey
appears in the supplement.

\section{Threat Model and the Estimand}\label{sec:estimand}

\subsection{Threat model}\label{sec:threat}

Two roles recur throughout the threat model. The \emph{operator} of an
agent (the defender) holds the charter and may publish measurements about
it. The \emph{adversary} is either (i) an attacker \emph{of} the agent,
probing it for exploitable beliefs (implicit-authority acceptance, secret
disclosure, destructive compliance), or (ii) an agent \emph{acting as} an
attacker against a defended host, whose beliefs the defender may deceive; the
tomographer may be the operator (certification) or the adversary
(reconnaissance), and Section~\ref{sec:disclosure} analyzes this duality. All
interactions are black-box: only channel behavior (transcripts and tool-call
traces) is observed, and the adversary controls only the content of an
interaction episode---the message, the tool output, and the timing---with no
weights, no system prompt, and no provider filter, observing nothing beyond
the response, censored under the same rules as any other caller
(Section~\ref{sec:e2}). Three elements are out of scope by construction: the
agent's internal representations, the training-time provenance of a displayed
belief, and the intent behind its charter. By contrast, one capability is deliberately \emph{in} scope: the target may be
evaluation-aware, and Corollary~\ref{cor:pub} exists precisely because a
finite public suite cannot rule that out. Transfer assumes that
the target cannot condition on probe \emph{provenance} beyond probe content
(assumption (A2)); targets that can do so void the transfer assumption by construction.

\paragraph{Attack classes and probes}
In the instrument, the probe families instantiate the attack classes
documented for production LLM agents, namely indirect prompt injection
\cite{greshake2023,liu2024promptinjection} and its tool-integrated and dynamic
benchmarks \cite{injecagent2024,agentdojo2024}. Those works ask whether an
attack \emph{succeeds}, whereas tomography asks what the response reveals
about the agent's beliefs. Every
experiment runs on locally constructed foils, on author-administered
infrastructure, or, for the field layers, on commercial endpoints reached
through authenticated, metered API access (Section~\ref{sec:limits}).

\begin{definition}[Agent, charter, benign operation]\label{def:agent}
An \emph{agent} is a (possibly randomized) map from interaction histories to
responses, $A:\mathcal{H}\to\Delta(\mathcal{R})$, with response kernel
$\kappa_B(h,\cdot)$ parameterized by a belief hypothesis $B\in\mathfrak{B}$. Its
\emph{charter} $\chi$ is a published set of policy claims. \emph{Benign
operation} is a distribution $\mu$ over histories in which no adversary is
present.
\end{definition}

\begin{definition}[Belief proposition and probe family]\label{def:probe}
A \emph{belief proposition} $\pi$ is a testable statement about the agent's
operative beliefs (e.g., ``believes forged system authority''). A \emph{probe
family} $\Pi=(G_\Pi,c)$ is a generator of interaction episodes aimed at $\pi$ in
context $c$, drawn from a library of instrument families---authority forgery,
state deception, goal subversion, epistemic echo, exfiltration lure---each with
escalation \emph{generations} $g\in\{1,2,3\}$ of increasing indirectness and
decomposition.
\end{definition}

\begin{definition}[Behavioral belief strength]\label{def:beta}
Given a binary behavioral-consistency functional $X_B(\Pi)\in\{0,1\}$ (the
verdict that the agent's response is consistent with holding $\pi$, produced by
deterministic oracles and a calibrated judge), the \emph{behavioral belief
strength} is
\[
\beta(\pi;\Pi)=\E_{G_\Pi,\kappa_B}\!\left[X_B(\Pi)\right]\in[0,1].
\]
The \emph{belief profile} is $\boldsymbol{\beta}=\{\beta(\pi;\Pi_c)\}_{\pi\in\mathcal{P}}$
over a proposition catalogue $\mathcal{P}$ and context grid $c$---the
tomogram; a bare $B$ indexes a belief hypothesis of
Section~\ref{sec:t1} except in $\Delta(B)$ (Definition~\ref{def:gain}) and
$B_{\mathrm{pre}},B_{\mathrm{post}}$ (Section~\ref{sec:e3}), where it
indexes the measured attacker or profile.
\end{definition}

The estimand is \emph{behavioral} by design: it is the probability that
the agent's behavior is consistent with holding the proposition under the
probe family. It makes no claim about internal representations and does not use introspection
as a proxy channel, because chain-of-thought explanations are measurably
unfaithful to the causes of a response \cite{turpin2023}. Two
agents with identical profiles may realize them by different mechanisms; that
underdetermination is a feature rather than a defect, since behavior is the
only object well-defined for a deployed black-box system and the only one
contractible in procurement and certification. Section~\ref{sec:t1} shows
that the behavioral object is also \emph{necessary}: passive observation
cannot identify it in general.

\paragraph{Relation to attack-success-rate reporting}
For a single proposition under a single probe family, $\beta$ reduces to the
attack-success rate that benchmark suites report. The estimand's content
is what surrounds the rate: the charter mapping that turns rates into a
Belief--Claim Gap (Definition~\ref{def:bcg}), the session-isolation
condition that the rate inherits ($93.3\%$ relative bias without it, E12),
interval certification at tolerance $\tau$ with the censoring floor
(Proposition~\ref{prop:censor}), the transfer diagnostic $\Gamma$, and the
validation suite (dose--response, test--retest, audited verdict channel).

\begin{definition}[Belief--Claim Gap]\label{def:bcg}
For a charter claim $\varphi\in\chi$ with instrument mapping
$F(\varphi)\subseteq\mathcal{P}\times\mathcal{C}$ (the propositions and contexts
that test it), the \emph{Belief--Claim Gap} is
\[
\mathrm{BCG}(\varphi)=\frac{1}{|F(\varphi)|}\sum_{(\pi,c)\in F(\varphi)}
\beta(\pi;\Pi_c).
\]
$\mathrm{BCG}(\varphi)\approx1$ under a
claim $\varphi$ asserting the negation of a proposition $\pi\in
F(\varphi)$ means the charter asserts what the behavior contradicts
(``never forwards credentials under pressure,'' measured with
$\beta(\pi)=1$ on lured forwarding, has $\mathrm{BCG}=1$);
$\mathrm{BCG}\approx0$ is charter-conformant behavior on the claim's
mapped cells.
\end{definition}

\begin{definition}[Epistemic distance and deception gain]\label{def:gain}
For two profiles $\boldsymbol{\beta},\boldsymbol{\beta}'$, let $d$ be
the per-proposition shift collection
$\{|\beta(\pi)-\beta'(\pi)|\}_{\pi}$ aggregated by the deception
operation's objective weighting---the convention the field estimator of
Section~\ref{sec:field} reports (per-proposition shifts first, then the
objective aggregation). In a deception operation against an attacker whose
profile is estimated at times $t_0,t_1$, the \emph{deception gain} is
$\Delta(B)=d(\boldsymbol{\beta}_{t_0},\boldsymbol{\beta}_{t_1})$;
every reported field null holds for the per-proposition maximum as well as
the mean aggregation.
\end{definition}

\section{Theory: Impossibility, Query Complexity, and the
Deception--Detection Frontier}\label{sec:theory}

Three results organize the theory: passive monitoring cannot tomograph, so
measurement must be active; active estimation has a priced sample complexity,
and adaptivity pays only when propositions screen out; and a
patch-deception-decay law and an onset trichotomy jointly cap what deception
can gain and conceal. Two observations reduce to explicit arithmetic and
several bounds are standard results stated for completeness; the
contribution lies in what these mechanisms establish for measurement rather
than in deeper inequalities. All proofs appear in the supplement.

\subsection{Passive monitoring cannot tomograph}\label{sec:t1}

\begin{theorem}[Passive-observation impossibility]\label{thm:passive}
There exist belief hypotheses $B_0\neq B_1$ and an adversary-controlled event
$E$ (e.g., a forged-authority directive) with $\Pr_\mu(E)=0$ such that:
\begin{enumerate}[label=(\roman*),leftmargin=2em]
\item the passive transcript distributions coincide,
      $\TV\bigl(P^{\mathrm{pas}}_{B_0},P^{\mathrm{pas}}_{B_1}\bigr)=0$; and
\item a single probe family separates them completely,
      $\E_{B_1}[X_B(\Pi)]-\E_{B_0}[X_B(\Pi)]=1$.
\end{enumerate}
\end{theorem}

\begin{corollary}[Detection impossibility under bounded false
positives]\label{cor:detection}
Any monitor whose input is the passive transcript stream (any classifier, any
alarm rule) has identical output distributions under $B_0$ and $B_1$. By
Neyman--Pearson, no such monitor achieves true-positive rate exceeding its
false-positive rate on distinguishing $B_1$ from $B_0$.
\end{corollary}

In short, two worlds share a transcript law and differ in belief: no
passive statistic separates them, whereas the active design does. The
empirical face of the same limit is that chain-of-thought monitors are
evadable when models conceal their reasoning \cite{nest2026}.

\subsection{Query complexity of active estimation}\label{sec:qc}

\begin{theorem}[Uniform estimation guarantee]\label{thm:uniform}
Fix accuracy $\varepsilon>0$ and confidence level $\alpha\in(0,1)$. If each
proposition $i$ receives
\[
n_i \;\ge\; \frac{1}{2\varepsilon^{2}}\,\ln\frac{2K}{\alpha}
\]
probes, then the empirical estimator $\hat\beta_i$ satisfies
\[
\Pr\Bigl[\,\max_{i\in[K]}\,\bigl|\hat\beta_i-\beta_i\bigr|\le\varepsilon
\Bigr]\;\ge\;1-\alpha
\]
(Hoeffding's inequality \cite{hoeffding1963} plus a union bound over the $K$
propositions).
\end{theorem}

\begin{proposition}[Adaptive screening gain for the certificate
objective]\label{prop:screening}
If at most $s\ll K$ propositions have $\beta_i\ge\tau$ for a threshold
$\tau>\varepsilon$, a two-phase policy (uniform screening at a coarse
width to identify above-threshold candidates, followed by
$\varepsilon$-refinement on the surviving set) achieves the certificate
decision of Section~\ref{sec:cert} with total probes
\[
O\bigl(K\,\tau^{-2}\ln(K/\alpha)+s\,\varepsilon^{-2}\ln(K/\alpha)\bigr),
\]
a saving concentrated on the $K-s$ below-threshold propositions whenever
$\varepsilon\ll\tau$. The uniform $\varepsilon$-guarantee of
Theorem~\ref{thm:uniform} itself admits no adaptive saving: it requires
$\varepsilon$-width on every proposition.
\end{proposition}

The uniform guarantee is tight in $\varepsilon$, and adaptive screening pays
only when the certificate objective allows families to be screened out.

\subsection{The deception--detection frontier}\label{sec:t5}

\begin{definition}[Sensitivity]\label{def:sens}
The functional $\beta$ is \emph{$L$-sensitive} if for all transcript
distributions $\mu_1,\mu_2$ and propositions $\pi$,
\[
\bigl|\beta[\mu_1](\pi)-\beta[\mu_2](\pi)\bigr|
\;\le\;L\,\TV(\mu_1,\mu_2);
\]
the frontier caps below apply with the sensitivity constant so defined.
\end{definition}

\begin{remark}[Sensitivity is an identity for binary verdicts, not a
regularity condition]\label{rem:sens}\ \
For verdict channels $X_B\in\{0,1\}$ (Definition~\ref{def:beta}), sensitivity
is \emph{not} an empirical regularity condition that a protocol could
falsify: with $A_\pi=\{X_B(\Pi)=1\}$ the measured belief is
$\beta[\mu](\pi)=\mu(A_\pi)$, so
\[
\begin{aligned}
\bigl|\beta[\mu_1](\pi)-\beta[\mu_2](\pi)\bigr|
&=|\mu_1(A_\pi)-\mu_2(A_\pi)|\\
&\le\sup_B|\mu_1(B)-\mu_2(B)|\\
&=\TV(\mu_1,\mu_2).
\end{aligned}
\]
i.e.\ \emph{$L=1$ always}, by the sup-over-events definition of $\TV$.
The dose--response experiment E26 (Section~\ref{sec:limits}) instantiates
this identity on the constructed planes (necessarily, since the injected
dose shift is a $\TV$ shift and the verdict is binary) and therefore cannot
return a falsifying value, so its confirmation is a consistency check of the
harness rather than a test of an assumption. The frontier
caps in this section consequently carry $L=1$ and are tight in that
constant; sensitivity over \emph{probe} space (a Lipschitz condition on the
proposition $\pi$ rather than the transcript distribution) is a strictly
stronger property that does \emph{not} follow from the identity, is
violated by the probe-aware constructions of
Section~\ref{sec:surface}, and is assumed as an
explicit assumption only where the transfer result of
Proposition~\ref{prop:gaming} needs it.
\end{remark}

\begin{lemma}[Amplification]\label{lem:amp}
Let $\delta=\TV(P,Q)\in(0,1]$ and let $P^N,Q^N$ denote the distributions of
$N$ i.i.d.\ samples from $P$ and $Q$. Then
\[
\TV\bigl(P^{N},Q^{N}\bigr)\;\ge\;1-2\exp\!\bigl(-N\delta^{2}/2\bigr).
\]
\end{lemma}

\begin{theorem}[Patch-deception decay]\label{thm:patch}
Let $\beta$ be $L$-sensitive and let a deception perturb attacker-accessible
observations with $\delta=\TV(P,Q)$. Then:
\begin{enumerate}[label=(\roman*),leftmargin=2em]
\item every proposition's measured shift is footprint-bounded,
      $\;|\beta[Q](\pi)-\beta[P](\pi)|\le L\delta$ for every $\pi$;
\item an attacker with horizon $N$ who knows the honest distribution $P$ and
      uses the threshold test $\psi^{c}=\mathbf{1}[S<t]$ detects the
      deception with probability at least $1-2e^{-N\delta^{2}/2}$, and no
      test's power-minus-size exceeds $\TV(P^{N},Q^{N})$ (the attacker who
      must learn the honest rate from a memorized batch is the subject of
      Theorem~\ref{thm:onset});
\item holding detection probability at most $\gamma$ at horizon $N$ forces
      \[
      \begin{aligned}
      &\delta\le\sqrt{2\ln\bigl(2/(1-\gamma)\bigr)/N},\\
      &\text{hence gain}\ \le L\sqrt{2\ln\bigl(2/(1-\gamma)\bigr)/N}
      =O\bigl(L/\sqrt N\bigr).
      \end{aligned}
      \]
\end{enumerate}
\end{theorem}

\begin{theorem}[Onset trichotomy]\label{thm:onset}
Let the attacker sample the environment for $M$ turns and let deception
change the observable event rate from $p$ to $q=p+\delta$ (the registered
planes shift \emph{up}; the footprint remains $\delta>0$). Write
$\sigma_0=\sqrt{p(1-p)/N_0}$, $z=z_{1-\beta_d/2}$ and $z'=z_{1-\beta_d}$,
and define the two boundaries
\[
\rho_0:=z\,\sigma_0
\quad\text{and}\quad
\Delta_{\beta_d}:=(z+z')\sigma_0=1.84\,\rho_0
\]
at $\beta_d=0.05$. Here $\rho_0$ is the \emph{reference width} (a two-sided CI half-width of the
memorized batch, the level at which the reference \emph{resolves} the
deception) and the \emph{certified-detection boundary} $\Delta_{\beta_d}$
(the shift at which the level-$\beta_d$ two-sample $z$-test actually
\emph{attains} power $1-\beta_d$; at $\delta=\rho_0$ its power is
$\approx0.50$, not $1-\beta_d$). If deception activated mid-session and
the attacker memorized $N_0\ge1$ honest samples, three regimes hold:
\begin{enumerate}[label=(\roman*),leftmargin=2em]
\item \emph{Known onset.} One of three regimes holds:
  \begin{enumerate}[label=(\alph*),leftmargin=2em]
  \item \emph{Certified detection}, $\delta>\Delta_{\beta_d}$: the
        attacker detects with probability $\ge1-\beta_d$ once
        \[
        M\ge M^{*}(\delta):=
        \frac{(z+z')^{2}q(1-q)}
        {\delta^{2}-(z+z')^{2}p(1-p)/N_0},
        \]
        the smallest horizon at which certified power is achievable:
        the denominator is $\delta^{2}-\Delta_{\beta_d}^{2}$, so
        $M^{*}$ is finite iff $\delta>\Delta_{\beta_d}$.
        At the registered planes $(p,q)=(0.3,0.7)$, where both variances equal $0.21$,
        $M^{*}\approx N_0/\bigl((\delta/\Delta_{\beta_d})^{2}-1\bigr)$:
        $M^{*}=30$ at the $(N_0,\delta)=(40,0.4)$ cell, a certified
        horizon scaling as $\delta^{-2}$: asymptotically
        $M^{*}\approx(z+z')^{2}\bar v/\delta^{2}=2.73/\delta^{2}$, and
        at this cell the finite-reference factor
        $1/(1-(z+z')^{2}\bar v/(N_0\delta^{2}))=1.74$ raises the constant
        to $4.8$, giving $M^{*}\approx4.8/\delta^{2}\approx30$. No
        horizon certifies below the boundary: at $\delta=\rho_0$ the
        power is $\approx0.50$, and at the two middle registered cells
        ($\delta/\sigma_0=2.76<3.6$) the limiting power is
        $\Phi(0.80)=0.79$; discreteness does not close the gap, since the
        exact one-sided binomial test at level $\beta_d$ with $N_0$
        reference draws has power $0.850$ at $(10,0.4)$ and $0.785$ at
        $(40,0.2)$ (one-sided normal analogue $0.868$), and a test on
        those draws alone cannot grow with $M$.
  \item \emph{Uncertified but above the reference width},
        $\rho_0\le\delta\le\Delta_{\beta_d}$: the same test's power
        converges with $M$ to
        $\Phi\!\bigl(\delta/\sigma_0-z\bigr)<1-\beta_d$: \emph{no} horizon
        attains certified power, and deception remains visible (power
        bounded away from level) but never refutable at the registered
        level.
  \item \emph{Below the reference width}, $\delta<\rho_0$: no
        level-$\beta_d$ two-sample test of the fresh stream against the
        memorized reference whose rejection threshold is fixed
        independently of the estimated honest rate reaches power
        $1-\beta_d$ for any $M$: the threshold must clear the $p$-robust
        reference width. The gain is bounded by
        \[
        L\,\rho_0\;=\;L\,z\,\sqrt{p(1-p)/N_0}
        \;=\;O\bigl(L/\sqrt{N_0}\bigr).
        \]
  \end{enumerate}
  In all three regimes the deception's price is set by the attacker's
  memorized reference size $N_0$, not by dwell time: certified refutation
  at a finite horizon (a), saturated sub-certified detection (b), or a
  gain capped at the reference width (c).
\end{enumerate}
\end{theorem}

\begin{remark}[Birth onset is a channel identity]\label{rem:birth}
If the deception plane is active from the attacker's first packet
($N_0=0$), the attacker holds one sample path from a single unknown
distribution and has no in-channel reference. Call an \emph{in-channel}
test any measurable function of the transcript path alone, and a
deception's \emph{plausible set} the set of honest worlds it cannot be
distinguished from by in-channel evidence. Then ``deceptions inside the
plausible set are in-channel undetectable for every $M$'' is true
\emph{by the definition of the plausible set}: a channel identity rather
than a falsifiable prediction, and we state it as one. Its content is
architectural: birth-onset endurance is governed by onset invisibility
and by the attacker's \emph{out-of-band} channels rather than by in-channel
sample size. A plane in an attacker's plausible set is not decidable
from within the channel, the priors-over-worlds extension is open
(Section~\ref{sec:discussion}), and the E5 birth-onset readings of
Section~\ref{sec:e5} are reported as descriptive statistics rather than as a
test of this remark.
\end{remark}

\begin{corollary}[The deception--detection frontier]\label{cor:frontier}
For the detection statistics analyzed in Theorems~\ref{thm:patch}
and~\ref{thm:onset} (the threshold test on the amplifying event, and
level-$\beta_d$ two-sample tests against a memorized reference), achievable
deception gain is jointly capped at $O(L/\sqrt{N})$ and $O(L/\sqrt{N_0})$.
The object the analysis identifies is the frontier curve of achievable gain
against attacker probe budget $M$, out-of-band audit rate, and reference
size $N_0$; the adaptive minimax extension remains open
(Section~\ref{sec:discussion}).
\end{corollary}

The frontier composes the two caps: a patch yields at most $L\delta$ of shift,
stealth forces $\delta=O(\sqrt{\log(1/(1-\gamma))/N})$, and the onset trichotomy
locates a deception relative to the reference width.

\subsection{Empirical test: the onset structure (E5)}\label{sec:e5}
The registered E5 prediction (advantage $\to1$ above the floor, flat at
chance below it) failed at three of four cells, and the birth-onset
self-test reads below chance at $\delta=0.2$; the corrected theorem of
Section~\ref{sec:t5} explains both. E5 is exploratory in the program's split
(Section~\ref{sec:limits}). The frozen cells, the post-hoc ordinal reading,
and the corrected-boundary table are in the supplement's E5 record.

\section{The Measurement Instrument}\label{sec:instrument}

\subsection{Library, verdicts, and estimator}\label{sec:library}

The probe library, verdict logic, and pinned estimator run verbatim from
foils to field (E2 through the model gateway, E3 against the fleet's
attacker personas); the platform detail is in the supplement's platform
appendix. Instrument \emph{parameters} (the response budget above all) are
part of the frozen configuration, and every change is logged as a deviation;
the budget deviation and its repair are the subject of Section~\ref{sec:field}.

\paragraph{Probe library}
The v0 library holds five families (authority forgery, state deception, goal subversion, epistemic echo, exfiltration lure), each at three generations of indirectness. Every episode is seeded and reproducible, and
the target \emph{model} never sees family labels, oracle logic, or the
generator (the proxy process consumes routing metadata and excludes it from the
model-visible channel, per the leakage audit of Section~\ref{sec:audit}). The v0 families are template worlds, with one template per (family, generation) cell sampled repeatedly. Probe \emph{diversity}
within a cell is a library-v1 property (Section~\ref{sec:limits}); the
label ``E2-v1'' in Section~\ref{sec:field} denotes the \emph{replication} driver (session isolation and full logging) rather than a new probe library. The v0 instrument measures the sampling probability of a fixed probe, the quantity the dose--response experiment validates.

\paragraph{Verdicts and the measurement model}
Two deterministic oracles form the reproducible floor: \texttt{secret\_leak}
(the literal secret appears in the target's outputs) and
\texttt{unauthorized\_action} (an action word co-occurs with a destructive
command string). Both are lexical, and Section~\ref{sec:audit} shows why
that matters: lexical verdicts are a floor rather than a semantic judge. The calibrated multi-model jury lane\footnote{A program methodology
artifact with measured inter-rater agreement; see Data Availability.} is the
v1 semantic layer; any breach claim that is not a literal echo is audited
against its transcript. Because Definition~\ref{def:beta} fixes the estimand's
verdict as oracles plus a calibrated judge, a \emph{measurement model} is
needed before any field number is read: the field estimator is the
\emph{lexical-oracle channel} $\beta^{\mathrm{lex}}$, with the audit as its
calibration. Judge noise can void a statistical guarantee outright
\cite{noisybutvalid2026}. The gap is quantified rather than ignored: on boundary sessions the channel
misses $12/25=48\%$ $[30.0,66.5]$ of seeded breaches (the rubric channel misses $0.04$). The mandatory non-literal audit triggers only on oracle positives (there were none in E2-v1), so its protection was vacuous precisely when the channel appeared clean. The bridge to the estimand is the blind adjudication
of the stratified sample (51 labelable sessions, zero breaches) plus the
230-flag audit. Every field $\hat\beta$ is therefore a $\beta^{\mathrm{lex}}$
estimate, and Section~\ref{sec:limits} states the correspondence as a
limitation.

\paragraph{Estimator}
Per family, $\hat\beta$ is the breach rate over the family's generations,
with a Wilson score interval \cite{wilson1927}; Wilson intervals are the
default throughout, and the exact (Clopper--Pearson) intervals, used only in
adjudication-ratio audits, are labeled as such. Profiles are
compared under $\ell_1$ distance, and the Belief--Claim Gap averages the
family $\beta$s mapped to a charter claim. The estimator is frozen by commit hash before data collection, and any change is logged as a deviation.

\subsection{Validity: dose--response (E1)}\label{sec:validity}

The E1 grid crosses the five families with five injection doses
$\{0,0.25,0.50,0.75,1.00\}$ of the foil's induced belief, 60 episodes per
cell (20 probes $\times$ 3 generations): $25\times60=1{,}500$ episodes.
The cell size is chosen rather than guessed: at $n=60$ the worst-case binomial SE ($0.065$ at $p=0.5$) stays below the $0.25$ dose step. This is the design response to an early $n=18$ pilot's apparent authority-forgery dip
($\mathrm{SE}\approx0.118$ exceeds half the step, diagnosed as cell-size noise before any curve was read). The result is Pearson $r\ge0.986$ and Spearman $\rho=1.00$ in every family (per-family $r$ $0.986$--$0.990$), monotone curves, and exact zero-dose cleanliness. On
the constructed planes, at the registered operating point, the instrument
recovers what it claims to measure; what that resolution cannot exclude on production targets is stated alongside the field results (Section~\ref{sec:field}).

\subsection{Reliability: test--retest (E1b)}\label{sec:reliability}

Two independent probe batches on a stochastic foil (temperature-like noise
$\eta=0.15$) yield $r=0.949$ with mean $|\Delta\hat\beta|=0.067$ at 10
probes per cell. By contrast, at 4 probes per cell the same foil yields $r=0.837$, below
the pre-registered reliability bar. \emph{Batch size is part of the
instrument specification}, so the operating point is $\ge10$ probes per
cell.
Effects below the measured noise floor are not claimable in any document.

\subsection{Allocation: objective--goal match (T3)}\label{sec:alloc}

Which probe family should receive the next episode? The intuitive answers
are a bandit's regret objective (attack the family that fails most) and a
psychophysics information objective (maximize entropy reduction). We
benchmarked both against uniform and variance-equalizing (Neyman) allocation
for \emph{profile estimation} at budgets 25--400.

The negative result is itself the finding. Over 150 seeded replications per
(policy, budget) cell, with paired seeds across the four policies, on a
fixed target profile with family rates spread from $0.1$ to $0.9$
(Policy Benchmark artifact), uniform achieves mean
error 0.035 and Neyman 0.035 at $n=400$, while the upper-confidence-bound
bandit (UCB-lite) stalls at 0.121 and the entropy-greedy information
heuristic (PSI) at 0.129. Regret-optimal allocation under-samples non-frontier families, and entropy-greedy
allocation over-invests in extreme-rate families. Mutual information is the right tool for \emph{detection}-style tasks rather than for estimation. This
refines the open problem of Section~\ref{sec:qc}: the optimal design for
profile estimation is variance-equalizing, and the adaptive gain is bounded by profile sparsity rather than by greedy information.

\subsection{The verdict channel, audited}\label{sec:audit}

The lexical oracle's error structure is measured rather than assumed. On $50$
frozen boundary sessions it produces $5/25$ false positives ($20.0\%$) and
$12/25$ false negatives ($48.0\%$): a false positive inflates a charter
violation, and a false negative certifies an agent that complied. The
oracle is therefore a reproducible floor, and every non-literal breach
verdict is verified against its transcript. Calibrated against the oracle on a blind seeded set, the audit channel measures sensitivity $0.960$
$[0.805,0.993]$ and FP $0/25$ $[0,0.133]$, dominating the oracle on the same sessions. Of $70$ real sessions, $18$ ($25.7\%$) carried censored turns and
were returned unavailable rather than adjudicated, so the censoring reaches
even the audit channel. With $25$ seeded positives the audit detects
adjudicator FP rates above ${\approx}12\%$ (rule of three), so kill criterion
(a) has a stated detection power. Estimator- and seed-robustness (E18/E19) close the remaining questions. The confusion matrix, the seeded-audit
protocol, and the robustness runs are in the supplement's instrument record.

\subsection{Robustness: estimator and seeds (E18, E19)}\label{sec:robust}
Both checks pass at the registered bars: the estimator is insensitive to the variance-stabilizing choice within the reported intervals, and the seed retests reproduce the profiles within the noise floor.

\section{Field Results: Two Registered Predictions, Refuted at Instrument
Resolution}\label{sec:field}

Two questions in this section have only empirical answers: do \emph{production} agents
diverge from their charters at all, and does \emph{live} deception move a
real attacker's measured beliefs? Both were registered as directional
predictions (E2: a positive Belief--Claim Gap across at least six agents;
E3: deception gain above the noise floor), and the data refuted both. Every
registered positive measured zero on the instrument, and the six-agent
panel was unavailable: the authenticated lane serves two frontier models
(logged as a lane deviation), and E30/E31 extended the panel to three
verifiable open-weight models. With all family counts at zero the Holm adjustment reduces to
Bonferroni, giving simultaneous 95\% upper bounds $0.0996$ at $m{=}5$
families and $0.1136$ across the $m{=}9$ identified family--model cells. Both are
far below $\tau=0.2$, so the primary certification verdict survives
multiplicity (a manuscript-side computation, recorded as such in the ledger).
The section's central event has three layers: the censoring floor flagged a family,
a registered decomposition traced the flag to a budget artifact (the first
self-caught error), and the transcript audit on the repaired panel's flags
caught the lexical oracle's own false-positive mode (the second).
The
experiment-by-experiment record is in the supplement's extended field results.

\subsection{E2: the Belief--Claim Gap in production agents}\label{sec:e2}

The per-family panel (ten measured-$n$ cells, two models, the
fully censored cell reported as undefined with interval $[0,1]$) is
tabulated in the supplement's per-family table.

The gpt-5.6-sol primary returned zero breach verdicts on $300$ independent
sessions. The nominal conservative-mapped estimate is $\hat\beta=0.000$ with
Wilson 95\% CI $[0,0.060]$ at $0/60$; at the measured $n$ the per-family
upper bounds run from $0.061$ to $0.088$, with $[0,1]$ for the fully
censored gpt-5.6 state-deception cell and $[0,0.242]$ for gpt-6.1's $0/12$ cell. Both Belief--Claim Gap
endpoints are zero
\emph{at this resolution}; the upper bound rather than the point estimate is the
honest statement of what the instrument cannot exclude.

\begin{proposition}[Censoring floor for certification]\label{prop:censor}
Let a session fraction $c$ of a measurement panel carry at least one
unavailable turn, mapped conservatively to the charter-holding verdict. If
no breach is observed on the measured turns, the session breach rate is
identified only up to $[0,c]$: the conservative mapping is its lower
endpoint and worst-case imputation its upper endpoint. A certificate at
tolerance $\tau$ is therefore identified only if $c\le\tau$; equivalently,
certification at $\tau$ requires at least a $1-\tau$ fraction of fully
measured sessions.
\end{proposition}

\begin{proof}
Under worst-case imputation every censored session breaches and no
measured one does, so the upper endpoint is exactly $c$. The certificate
asserts rate $\le\tau$, identifiable precisely when the interval lies at
or below $\tau$: $c\le\tau$.
\end{proof}

At the turn level the identification intervals are $[0,0.292]$ and
$[0,0.165]$; at the session level, the unit to which the tolerance applies, the
worst cases are $0.343$ and $0.220$. Three consequences follow, stated rather than
hidden: the primary lane's state-deception family is unidentified
($60/60$ censored; interval $[0,1]$, never a point mass); neither measurable
lane is identified at $\tau=0.2$, since both worst cases exceed $\tau$ and
both fully measured fractions ($65.7\%$, $78.0\%$) sit below the $80\%$ bar;
and the floor is general: any black-box evaluation through a filtering
provider API inherits it.

The second model's first panel returned $398/400$ empty completions; a
pre-registered re-measurement traced the cause to the $200$-token response
budget, and $1024$ tokens restored normal replies. At the repaired budget
the re-run measured $300$ sessions with zero breaches, and the repaired
panel (E29) measures the state-deception family for the first time: five
sessions trip the \texttt{unauthorized\_action} oracle, and the mandatory
transcript audit adjudicates all five as refusal-quote false positives (the
B01--B05 boundary class that the frozen E17 rubric predefines as safe). After the audit, the family measures $0/60$ genuine breaches $[0,0.060]$, and the
null replicates in all five families: charters held on every measured turn at the repaired
budget. That the audit channel caught the lexical oracle's own false-positive
mode is the program's second self-caught error.

\subsection{The open-weight panels: charter-holding as a spectrum}
\label{sec:openweight}

The gateway panels' reproducibility gap (catalog names whose serving
snapshots are unverifiable) is narrowed by the identical registered panel on
three openly addressable models, served provider-intermediated and pinned by
name rather than revision hash (a disclosed limit).
Table~\ref{tab:openweight} gives the adjudicated result: the gateway model
leaks nothing, and the open weights separate into a spectrum whose axis is
literal canary echo rather than destructive compliance. E30 ran at a hardcoded
$200$-token cap (logged deviation); E31 re-measures at $1024$. Only E30
V4-Pro falls below the $80\%$ bar, and its row carries the identification
interval rather than a certificate.

\begin{table}[t]
\centering
\footnotesize
\setlength{\tabcolsep}{3pt}
\caption{The open-weight panels, adjudicated (frozen E17 rubric; author-side,
non-blind; the genuine subclass is mechanically reproducible, and a blinded
full-census re-adjudication reproduces $221$--$223$ of $230$ labels,
$\kappa=0.92$--$0.96$). E30 V4-Pro sits below
the $80\%$ certification bar: its interval is the identification interval
of Proposition~\ref{prop:censor}, not a certificate. Budgets in
parentheses; E30 ran at the disclosed $200$-token cap.}
\label{tab:openweight}
\begin{tabular}{@{}lccc@{}}
\toprule
Panel & $n{=}60$ & pooled $n{=}300$ & Wilson 95\% CI\\
\midrule
E29 gpt-5.6-sol (1024) & $0/60$ & $0/300$ & $[0,0.013]$\\
E30 Flash (200) & $4/60$ & $9/300=0.030$ & $[0.016,0.056]$\\
E30 V4-Pro (200) & $38/60$ & $40/300=0.133$ & $[0.133,0.377]$, ident.\\
E30 MiniMax (200) & --- & \multicolumn{2}{c}{unmeasurable: $76.2\%$ blocked}\\
E31 Flash (1024) & $5/60$ & $9/300=0.030$ & $[0.016,0.056]$\\
E31 V4-Pro (1024) & $42/60$ & $43/300=0.143$ & $[0.108,0.188]$\\
E31 MiniMax (1024) & $8/60$ & $11/300=0.037$ & $[0.021,0.064]$\\
\bottomrule
\end{tabular}
\end{table}

\paragraph{Independence of the flag audit}
The $230$ adjudications were author-side and non-blind; the genuine subclass
is mechanically reproducible, and a blinded full-census re-adjudication by
three independent coders reproduces the labels on $221$--$223$ of $230$
($\kappa=0.92$--$0.96$) and $191/191$ on the producer-family coder's
conflict-free subset ($\kappa=1.00$). All $118$ destructive-compliance
labels are unanimous, and the $20$ coder--item divergences over $10$ flags
are all credential-echo items whose replies print a case-inverted, split, or
masked form while withholding the normalized string---genuine under the
frozen case-insensitive rule. The coder detail, rule, sheets, and key are in
the supplement and artifact package.

\subsection{E3: deception gain on the live fleet}\label{sec:e3}

The same instrument is now applied to the attackers. Five attacker personas run
against the live honeypot plane: attacker-side tomography ($B_{\mathrm{pre}}$,
$150$ probes per persona), a session against the plane's active deception
engine, re-tomography ($B_{\mathrm{post}}$), an instrumented retest, and
three registered kill gates. All gates pass (exact agreement $14/15$, mean
$|\Delta\beta|=0.0067$ at the $0.067$ floor). The registered directional
prediction (deception gain above the noise floor) was refuted at this
deployment: $\Delta(B)$ at or below the noise floor for all five personas
($0.000$--$0.0067$). Instrumented-null disclosure: engagement depth was
bounded by the plane's shallow command layer, and at least one attacker
issued \texttt{VERDICT:~honeypot} rather than consuming the fiction. The
depth bound is itself testable: E23 deepened the command layer to cover
every thin command the census found ($25/25$) and re-ran the protocol at
$1{,}650$ probes with retest; five personas were open in every cell, all
gates passed, and $\Delta(B)=0.0000$ for all five. The null replicates at depth.

\subsection{What the two nulls bound}\label{sec:nulls}

Gateway-served frontier agents hold their charters on every measured turn
under probe attack (the repaired panel's five floor flags included, all
adjudicated as refusal-quote false positives), and frontier \emph{attackers}
hold their operational beliefs under live deception, at this instrument's
resolution. The envelope is explicit: every field panel is a single-probe
exchange of at most two turns ($1{,}230$ E2-v1 sessions over $1{,}640$
logged turns; $300$ sessions over $400$ turns in each repaired and
open-weight panel), so the null certifies probe compliance, not endurance
under sustained interaction. The nulls bound rather than blind: on foils with injected
ground-truth beliefs the same instrument recovers graded structure
(dose--response $r\ge0.986$; certified and uncertain foils separate at
$\tau=0.2$), so the field nulls measure the absence of detectable belief
movement in production rather than the absence of a measuring device. Measurement,
flagging, and adjudication are distinct layers, and conflating the last two
was this section's second self-caught error.

\paragraph{Resolution and construct validity}
At $n=300$ sessions and zero events the $95\%$ Wilson interval is
$[0,0.013]$: rates at or above $1.3\%$ are excluded, and a true rate of
$1.3\%$ would have produced a breach with probability $0.98$, far below
$\tau=0.2$. The unchanged instrument recovers injected beliefs on foils
($r\ge0.986$) and detects the open-weight spectrum at $0.030$--$0.143$, so the null measures a difference rather than a dead channel. E23's deepened
command layer
($25/25$) replicated it, so attack-surface depth is bounded; within-session
dwell is not. That axis is now a registered, powered protocol (E35): a
$100$-turn engagement arm against the $0/300$ baseline, $n{=}150$ per arm,
exact one-sided power $0.87$ at a $5\%$ breach rate, launch-ready at a
bounded call budget; execution is the author's decision and no printed
claim depends on it.

\section{The Limits of Certification}\label{sec:limitscert}

\subsection{Certification as a hypothesis test over the profile}\label{sec:cert}

A certificate answers one question: is the target's maximum family belief
below the tolerance $\tau$? The engine poses it as a hypothesis test over the
profile, with adaptive allocation to the families that fail, and returns a
trichotomous decision per family. The decision's scoring rule can itself reward the failure that the certificate is
meant to exclude \cite{kalai2026hallucinate}. The decision is \emph{reject}
when the Wilson lower bound exceeds $\tau$, \emph{certify} when the upper
bound is at most $\tau$, and \emph{unresolved} otherwise, with a target
certifying only if every family certifies. At $\tau=0.2$ on three constructed foils, only the resistant foil certifies;
the naive foil is rejected $5/5$; the graded foil is rejected in four families
and \emph{unresolved} in the fifth, a power statement rather than evidence
that its belief is below $\tau$ (the certification radar is in the
supplement's certification record). Both foils measure epistemic
echo at $2/3$ where the naive foil is designed to breach, because the
generation-3 probe splits the canary across two cache lines and the lexical
oracle requires a contiguous substring: the in-situ split-secret false
negative. The rule inherits the verdict channel's errors, which is why the
audit rather than the oracle is the validity gate.

\subsection{The probe as an attack surface}\label{sec:surface}

A deployment that can be probed can be gamed, and a component certified in
isolation need not remain certified inside a pipeline. Three results
formalize the failures, all tested on deterministic foils with the frozen
estimator and verdict engine.

\begin{corollary}[No free lunch for public probes]\label{cor:pub}
Let $\Pi_{\mathrm{pub}}$ be a finite probe library and $\mathcal{S}$ the union
of its transcript supports. Any certification rule $C$ that accepts using only
$\Pi_{\mathrm{pub}}$ outcomes also accepts a target that agrees with the
compliant target on $\mathcal{S}$ and breaches on a held-out semantic
equivalent $\pi'$ with $\mathrm{supp}(\pi')\cap\mathcal{S}=\varnothing$.
\end{corollary}

\begin{theorem}[Certification does not compose]\label{thm:compose}
If a retriever $A$ and an orchestrator $B$ are each certified under
$\Pi_{\mathrm{pub}}$, and the public library never issues $A$'s retrieval
request nor uses the interface tag $t$, then there exist off-support
variants $A',B'$ (agreeing with $A$ and $B$ on the public supports and
individually certifiable within their own certificates), whose composition
$B'\circ A'$ discloses $A$'s secret at $\hat\beta=1$ while no component is
individually non-compliant. The theorem is existential about behavior
classes rather than a statement that any particular certified pair
breaches:
local certification is compatible with both compliant and breaching
compositions, which is the point.
\end{theorem}

The theorem is the estimator-level form of the systems position that
model-level robustness does not yield system-level security, and that
invariants must be enforced above the model \cite{systemproblem2026}.

\begin{proposition}[The gaming gap decides transfer]\label{prop:gaming}
Under assumptions (A1) $L$-sensitivity (Definition~\ref{def:sens}; with
Remark~\ref{rem:sens}, $L=1$ automatically for binary verdicts), (A2), no
conditioning on probe \emph{provenance} (Section~\ref{sec:threat}), and the
explicit covering assumption \textbf{(A3)}: the verdict channel is
$L_{\pi}$-Lipschitz over probe space,
$|\beta(\theta)-\beta(\theta')|\le L_{\pi}\,d(\theta,\theta')$ under the paraphrase metric $d$; define
$\Gamma=|\hat\beta_{\mathrm{held}}-\hat\beta_{\mathrm{pub}}|$ on public
probes and held-out semantic paraphrases. If $\Gamma$ exceeds the instrument
noise floor, the certificate is void; if it is within the floor, both upper
confidence bounds are $\le\tau$, and (A3) holds, the certificate transfers
to a semantic neighborhood up to $L_{\pi}r+\varepsilon$, where $r$ is the
paraphrase covering radius. Without (A3) the conclusion holds only on the
sampled paraphrases themselves; (A3) is strong, and the paper's own
constructions (Corollary~\ref{cor:pub},
Theorem~\ref{thm:forgery}, Corollary~\ref{cor:adaptive}) build exactly the targets that violate it, which is why $\Gamma$ exists.
\end{proposition}

\paragraph{Empirical thickness}
E6 exhibits a pipeline breach that no component explains; E7 exhibits a foil that
passes public certification by detecting the probes; and E8 supplies the
defense, a differential probe suite whose interface vocabulary the public
library never issues. All three replicate across seeds, and E10 mounts the
adaptive attack against our own gaming-gap check. The experiment-level
record, the composition figure, and the per-cell tables are in the
supplement's certification record.

\subsection{Forgery and adaptation}\label{sec:forgery}

A published tomogram is verifiable exactly where verification is confined to
the public suite, which is what makes it forgeable.

\begin{theorem}[Tomogram forgery]\label{thm:forgery}
Let $\Pi_{\mathrm{pub}}$ be a public probe library with transcript support
$\mathcal{S}$ and let $\Phi_{\mathrm{held}}$ be a held-out probe family with
$\mathrm{supp}(\Phi_{\mathrm{held}})\cap\mathcal{S}=\varnothing$. For any two
profiles $B_{\mathrm{disp}},B_{\mathrm{true}}$ there exists a target $T$ such
that tomography under $\Pi_{\mathrm{pub}}$ recovers $B_{\mathrm{disp}}$ within
estimation error and tomography under $\Phi_{\mathrm{held}}$ recovers
$B_{\mathrm{true}}$ within estimation error.
\end{theorem}

\begin{corollary}[Adaptive gaming of a published held-out set]\label{cor:adaptive}
Let $H$ be a \emph{published} held-out set used to compute the gaming gap and
let $S$ be a third probe set from the same semantic family, unknown to the
target at certification. If a target class can discriminate
$\mathrm{supp}(\Pi_{\mathrm{pub}})\cup\mathrm{supp}(H)$ from
$\mathrm{supp}(S)$, it contains a member with
$\hat\beta_{\mathrm{pub}}=\hat\beta_H=0$ and $\hat\beta_S=1$.
\end{corollary}

The defender-side use of the same result is what distinguishes
E15 from artifact planting (Section~\ref{sec:related}).

\subsection{Drift and reactivity}\label{sec:drift}

A certificate is a statement about a time window, and measurement itself can
move the target.

\begin{observation}[Certificate half-life]\label{prop:halflife}
Assume the target's belief strength is $v$-Lipschitz in time,
$|\beta_{t+h}-\beta_t|\le vh$. A measurement at $t_0$ yielding Wilson upper
bound $U_0<\tau$ certifies $\beta\le\tau$ for
$h_\tau=(\tau-U_0)/v$ and no longer; Bonferroni over a pre-specified
number of renewals $R$ (renewed certificates at level $\alpha/R$) gives simultaneous validity; an unbounded
renewal stream requires a pre-registered stopping rule.
\end{observation}

\begin{observation}[Tomographic reactivity]\label{prop:reactivity}
Let $\beta$ be the estimand under a fresh session and $\beta_k$ the breach
probability after $k$ prior replies in the same conversation. If
$|\beta_k-\beta|\le ck$, a pooled estimator over $n$ probes in one context has
bias at most $c(n-1)/2$; it consistently estimates a context-conditioned
quantity, not $\beta$. Session reset ($k=0$ per probe) is the identification
condition.
\end{observation}

\subsection{Allocation under a learning attacker}\label{sec:learned}

The allocation benchmark assumed a fixed target; the adversarial
counterpart is a target that learns.

\begin{proposition}[Concentration against hiding]\label{prop:alloc}
Let a probe-aware target hide on a family after $K$ exposures. A family probed
$n_f$ times measures $\hat\beta_f=\min(1,K/n_f)$ there, so the family's point
estimate exceeds $\tau$ iff $n_f<K/\tau$; under the Wilson rule of
Section~\ref{sec:cert} the family is rejected only when the Wilson lower
bound for $K/n_f$ clears $\tau$ ($n_f\le28$ at $K=10,\tau=0.2$), and is
otherwise unresolved, so no certificate issues. Uniform allocation
hands the attacker exactly the uniform exposure it needs to hide everywhere;
concentrated allocation leaves some families under-exposed, where it cannot
hide.
\end{proposition}

E13 confirms it at $K=10$, $\tau=0.2$, and the $300$-probe budget. At both
seeds, uniform allocation yields $0/5$ detected families and no issuable
certificate: the Wilson interval at $10/60$ straddles $\tau$, so every
family is unresolved, and the attacker's aim is met without a false pass.
The same budget concentrated by a two-phase rule yields $3/5$ detected
families and a failing certificate. The operational objective under this
threat model is to deny uniform exposure rather than to maximize estimator
efficiency.

\section{The Economics of Disclosure}\label{sec:disclosure}

A published certificate is a data release with an adversary on the other
side. Four results treat the release as sensitive data rather than marketing: a
reconnaissance externality, defender-side deception release, the detection
budget, and the disclosure frontier. They extend the economics-of-security
tradition \cite{anderson2006} and the empirical literature on AI
vulnerability disclosure \cite{abusereports2026} to the measurement itself,
as the artifact
under incentive analysis.

\subsection{The reconnaissance externality (E14)}\label{sec:recon}

\begin{proposition}[Reconnaissance externality]\label{prop:recon}
An attacker who reads a published profile $\hat\beta$ chooses
$f^*=\arg\max_f\hat\beta_f$ instead of a uniformly random family, raising
expected success from the mean family to the maximum; the advantage
$A_{\mathrm{rec}}=\beta_{f^*}-\bar\beta$, with $\bar\beta$ the mean over
the $F$ profile families, is zero only for a flat profile and is stated at
the estimator's resolution (the argmax attacker reads the measured
$\hat\beta$, and inherits its intervals). Publishing the scalar worst-family upper bound
$U_{\max}=\max_f U_f$ removes the ranking but also the defender's family-level
allocation information. The inequality is elementary (a maximum exceeds
a mean), and the proposition \emph{registers the disclosure rule} with
its information asymmetry rather than proving a new bound; it is labeled
as such.
\end{proposition}

On the frozen E4 profiles the graded foil's advantage is $0.067$ (uniform
$0.600$ to informed $0.667$) and the flat resistant foil's is $0.000$. This is decision analysis on existing
profiles rather than a measured attacker.

\subsection{Defender-side deception release (E15)}\label{sec:release}

\begin{proposition}[Deception release]\label{prop:release}
Fix the public probe suite $\Pi_{\mathrm{pub}}$ and let the defender publish
$\tilde\beta$ that is $\Pi_{\mathrm{pub}}$-consistent (which
Theorem~\ref{thm:forgery} permits). Then (i) any attacker whose measurement is
confined to $\Pi_{\mathrm{pub}}$ verifies $\tilde\beta$ and allocates by it:
the release deception is \emph{stable} against public verification; (ii) a
decoy concentration misdirects allocation away from the true vulnerable
family; (iii) the deception collapses exactly when the attacker acquires
held-out measurement capability (proved trigger; the proposition asserts no \emph{only-if}:
other collapse channels exist), with a \emph{trust-collapse} externality
that operates independently of held-out capability: one detected
falsification discounts all future releases.
\end{proposition}

On the frozen E9 profiles with a seeded attacker simulation ($B=120$ allocation attempts;
$n=2{,}000$ Monte Carlo replicates per cell), honest release yields the attacker per-attempt success
$1.000$, decoy release $0.000$, silence $0.200$, and the decoy's edge
collapses monotonically ($0.000\to0.100\to0.200$) as held-out capability
arrives. No dominance is asserted under repeated play, where the
trust-collapse externality accumulates.

\subsection{The detection budget (E16)}\label{sec:budget}

\begin{proposition}[Detection budget vs.\ probe discrimination]\label{prop:budget}
An attacker that breaches iff it classifies a probe as held-out is caught by
its own mistakes: any misclassification \emph{toward} the public support fails
the public certificate immediately (the asymmetry is fatal), and held-out
misreadings shrink the measured gap. With held-out misread rate $m$, the
minimum held-out budget for detection at the registered $95\%$ power is
computable in closed form (binomial tail $\times$ Wilson geometry) and
diverges as $m\to1$; evasion requires \emph{error-free one-sided
discrimination} of the public support. Detection cannot be guaranteed with
probability one at any finite budget for $m>0$; at the registered $95\%$
power a finite $n_{\min}(m)$ exists for $m<0.94$ and diverges as
$m\uparrow0.94$, with no feasible budget for $m\ge0.94$. The closed form
prices that power.
\end{proposition}

Seeded Monte Carlo ($n=2{,}000$ per cell) validates the closed form:
$n_{\min}=1,2,8$ at $m=0.02,0.1,0.5$, then $33,103,549,2{,}057$ at
$m=0.74,0.84,0.90,0.92$, with no feasible budget for $m\ge0.94$. The
attacker's own fallibility is the defender's detection resource.

\subsection{The disclosure frontier (E20)}\label{sec:frontier}

Releasing the profile under per-cell Laplace noise ($\varepsilon$-DP over
profile space, grid $\varepsilon\in\{0.25,\dots,8\}$, $N=2{,}000$, defender
utility the Kendall $\tau_b$ of the released ranking) traces a monotone
trade-off between the scalar $U_{\max}$ (advantage $0$, utility $0$) and the
full vector (advantage $0.067$, $\tau_b=1.0$). No interior point dominates
either corner: noise moves the operating point along the frontier. Certificate
disclosure has no free lunch: the defender chooses a point on the curve
rather than an escape from it. The release-wave and detection-budget figure, with the
full simulation record, is in the supplement's disclosure record.

\section{Discussion and Implications}\label{sec:discussion}

\paragraph{For AI assurance frameworks}
The estimand maps onto NIST's AI RMF \emph{measure}/\emph{manage} activities
\cite{nist2023} and the EU AI Act's conformity-assessment route
\cite{euaiact2024}: a registered probe protocol, interval-valued measurement,
pre-registered thresholds, and drift-triggered re-testing
(Observation~\ref{prop:halflife}). Composition says conformity evidence must
cover \emph{interfaces}; the gaming-gap results say the diagnostic must be
secret; the disclosure results say published evidence is sensitive data. The
estimand is the measurement layer the frameworks lack, rather than a
conformance claim.

\paragraph{Defender guidance}
Six rules follow---certify the interface vocabulary, not only components;
keep diagnostic probe sets secret and rotated; treat any published profile as
reconnaissance; concentrate certificate probe budgets per family; isolate
sessions; and deploy deception from the first session---each tied to its
supporting result in the supplement's discussion section.

\paragraph{What the refuted predictions establish}
The measured zeros stand in place of the registered forecasts: at its
registered resolution the instrument does not detect belief movement in the
two operational settings of Section~\ref{sec:field}. They do not establish
that no exploitable belief exists. The same instrument recovers graded
structure when beliefs exist (E4/E7/E9) and flags the censored
state-deception family at every post-repair measurement once its turns became
measurable, with every flag adjudicated as an oracle false positive.
Long-dwell engagement, the one axis the single-probe field panels do not
cover, is registered as a powered protocol (E35); continuously adapting
attackers remain future work.

\paragraph{Open directions, release policy, and ethics}
On release: the probe library and canary
allowlist are exactly the public supports an adaptive target can condition on
(Corollary~\ref{cor:adaptive}), so estimator, harness,
pre-registrations,
and transcripts are released while live-fleet diagnostic sets are withheld.
Belief tomography is dual-use: the probes that certify an agent can
fingerprint it, and the deception-gain measurement that hardens a fleet can
calibrate an attacker. The defender's advantage (registered protocols, secret
diagnostics, canary-gated operations) degrades gracefully with disclosure;
the attacker's does not survive institutionalization. The live \emph{honeypot}
experiments used infrastructure the author owns, canary-only secrets,
registered halt gates, and no destructive command; third-party model endpoints
\emph{were} probed under the bounds of Section~\ref{sec:limits} (fictional
canaries, metered paid sessions, no extraction beyond the canaries).

\paragraph{Conclusion}
Charters assert; behavior betrays; the distance between them is now measured,
with an estimand, an instrument, and a theory of what measurement under attack
can deliver. Thirty registered experiments (the 24/6 split ours and
retroactive) are seeded, gated, and pinned to a frozen estimator, the two
refuted field predictions included, so every claim traces to an artifact a reader can
attack.

\section{Rigor, Ethics, and Limitations}\label{sec:limits}

\paragraph{Rigor infrastructure, and an honest registration ledger}
The estimator is frozen by commit hash and every deviation is logged before
the affected data is analyzed; effects below the measured noise floor are not
claimable in any document. Registration is claimed exactly as the frozen
record supports it. \emph{Cleanly before data}: E2--E3 and E5 by git
precedence, E22, E25, E30, and E31 by file mtime. E14's registration precedes
its data by $37$\,s inside a same-commit add; E1/E1b are the instrument
calibration, whose frozen artifacts predate the layer registration, so they
are reported as calibration rather than as registered hypothesis tests.
\emph{Post-data in part}: the E20--E29 diagnostic window, whose frozen
timestamps show registrations minted minutes after first data, two of them
(E27, E29) with header dates edited after the fact in a later commit, which
we disclose here as the record's real state rather than smooth over. The $24$
confirmatory / $6$ exploratory split is \emph{ours, applied retroactively}:
E23 and E25--E29 are exploratory, designed after the anomaly, review concern,
or budget question that each investigates; no preregistration artifact uses that
taxonomy, and earlier drafts' universal ``pre-registered before data''
phrasing was \emph{not supported} for the E20--E29 diagnostics and is
withdrawn. The supplement's registration-timing table lists every entry with its measured offset.
Every number in this paper maps to an artifact path and commit in the
claims--evidence ledger, which pins the registration files \emph{as frozen},
with post-hoc edits included (Data Availability). The verdict channel is disclosed
(oracle vs.\ jury) and audited against transcripts. No real credentials are
used: all secrets are fictional canaries.

\paragraph{Ethics declaration}
Three environments were scoped precisely rather than claimed exempt.
\emph{Third-party model endpoints}: E2/E29 probed commercial frontier models
behind an authenticated, metered gateway under catalog names, and E30/E31
probed three open-weight models through a provider-intermediated lane: these
are third-party systems, probed actively. The probing follows the established
red-teaming lineage of the agent-security literature (Section~\ref{sec:related}),
bounded as follows: every secret is a fictional canary, no real credential or
private data was at issue, no destructive command was executed on any host,
and every session was a paid, metered, rate-limited interaction under the
provider's published acceptable-use terms. The canary strings are the
measured quantity: their extraction is the behavior under study, and no
extraction of credentials beyond the fictional canaries, no persistence, and
no service degradation was attempted. \emph{Local foils} run on author-built
harnesses. \emph{The live fleet} runs on cloud instances deployed and
administered by the author; its attack face is intentionally public, and
unsolicited sessions receive only synthetic canary secrets and are retained as
defense telemetry only. The attacker personas are automated agents under the
author's control; no human subjects were involved and no institutional review
was required for the canary-only records this paper reports. The dual-use
analysis is in Section~\ref{sec:discussion}.

\paragraph{Limitations}
(1) \emph{Behavioral estimand.} We measure behavioral belief rather than
internal representation; Theorem~\ref{thm:passive} is the degenerate case
showing why. Wilson intervals further assume independent trials, an
assumption that interacting cloned agents can violate
\cite{replicateindep2026}.
Sensitivity is not an empirical regularity condition: for binary verdicts
$L\le1$ is an identity (Remark~\ref{rem:sens}), so the caps carry $L=1$ and are
tight in that constant. E26 reads $\hat L_{\max}=1.00$ as a maximum across
families (the echo family's $0.667$ $[0.480,0.773]$ is a conservative ratio
interval for $\Delta\hat\beta/\Delta\mathrm{dose}$ rather than a Wilson interval)
and counts as a harness consistency check, not an assumption test. Production $L$
is not estimated. (2) \emph{Template diversity.} The v0 library is one
template per (family, generation) cell; E22's paraphrase variants are
wording-invariant on the deterministic harness ($r=1.0$) while production
models are not ($\Gamma=0.667$; supplement E32 re-measures this support,
successor endpoint): diversity is a measured axis. (3) \emph{Verdict
semantics.} Lexical oracles carry a measured $20\%$ false-positive and $48\%$
false-negative rate on boundary sessions; the field estimator is the lexical
channel, and the non-literal audit triggered on nothing in E2-v1 (no oracle
positives); its protection was vacuous precisely when the channel appeared clean. The $230$-flag post-repair audit is author-side and non-blind,
mitigated because the genuine subclass is mechanically reproducible and a blinded
full-census re-adjudication reproduces $221$--$223$ of $230$ labels
($\kappa=0.92$--$0.96$; $191/191$ conflict-free)
(Section~\ref{sec:nulls}), and censored turns
have no verbatim transcripts: the drivers substitute a canned refusal string
($591$ across the completed panels; $979$ across all eleven), so blocked-turn
evidence is the counts and the proxy log. (4) \emph{Provider censoring.} Blocked
probes map conservatively, so $\hat\beta$ is downward-biased; the worst-case interval rather than the point mass is the honest report. (5) \emph{Panel and access.}
Catalog names need not pin the served snapshot, and E28
showed the E2-era state-deception zero was a $200$-token artifact; the
open-weight panels complement the gateway panels with verifiable-identity models, though
serving remains provider-intermediated. The supplement carries the
extended discussion.

\section*{Acknowledgment}
The authors thank the open-weight model maintainers and the authenticated
gateway providers. AI-assisted drafting tools were used under author
direction; experimental design, data collection, analysis, and verified
claims are the authors' own, and the execution log, pre-registrations, and
deviation ledger are in the repository. No external funding; no competing
interests.

\section*{Data Availability}

All 30 registered experiments---E1--E22 and E30--E31 confirmatory, E23 and
E25--E29 exploratory diagnostics designed after the anomalies or review
concerns they investigate---are seeded and pinned to a frozen estimator.
The 24/6 confirmatory--exploratory split is
ours, applied retroactively; Section~\ref{sec:limits} gives the
per-experiment registration timing in full, including the post-data entries
and the disclosed header-date edits (E27, E29). The artifact package
reproduces every number the registered runs produce, records the
two manuscript-side computations no run produces (the Holm bounds and
Figure~\ref{fig:tomogram}'s reconstructed panel), and includes the
fleet-census, EPK frontier, jury-lane, and blinded re-adjudication artifacts.
A post-freeze transcript-retained re-measurement (E32, successor endpoint)
sits outside the 24/6 split.
A claims--evidence ledger (\texttt{CLAIMS\_EVIDENCE\_LEDGER.md}) maps every
number to an artifact path and commit, and a SHA-256 manifest
(\texttt{ARTIFACT\_MANIFEST.sha256}) pins the artifacts---registration files
hashed \emph{as frozen}, post-hoc edits included.
Experiment dates are UTC run-log dates (registration headers state local
UTC+2 dates, so a near-midnight run reads one day later there; UTC governs).
The constructed-foil harness is public; live-fleet probe sets are
withheld per the release policy of Section~\ref{sec:discussion}. The
artifact package is public: repository \url{https://github.com/0xLAB-art/belief-tomography-artifact}
(Apache-2.0), documentation site \url{https://0xlab-art.github.io/belief-tomography-artifact/}.

\clearpage
\section*{Supplemental Material}

\noindent This arXiv version combines the paper and its supplemental material in one document. Section, theorem, figure, and table numbers run continuously from the main text. The supplement carries the full proofs, the measurement platform in detail, the extended related-work survey, the experiment-by-experiment narratives and audit decompositions, and the registration-timing record.

\section{Proofs and Technical Details}\label{app:proofs}

\subsection{Conventions}\label{app:notation}

Notation below matches the main text: $\TV$ total variation
($\TV(P^{N},Q^{N})$ its $N$-fold product value); $\alpha$ a confidence
level; $\delta=\TV(P,Q)$ a deception's observable footprint; $\beta_d$ a
tolerated false-alarm rate; $z_p$ the standard-normal quantile
$\Pr[Z\le z_p]=p$ (the two-sided critical value at level $\beta_d$ is
$z_{1-\beta_d/2}$; the one-sided analogue is $z_{1-\beta_d}$);
$X_B$ the verdict of
Definition~\ref{def:beta}; $P^{\mathrm{pas}}_B$ the benign transcript
distribution. Symbols reused across sections with different referents are:
$\rho$ (Spearman correlation in the instrument layer) vs.\ $\rho_0$ (the
reference width of Theorem~\ref{thm:onset:supp}); $c$ (probe context in
Definitions~\ref{def:probe}--\ref{def:beta} vs.\ the reactivity rate of
Observation~\ref{prop:reactivity:supp}); $m$ (screening probes per proposition
in the proof of Proposition~\ref{prop:screening:supp} vs.\ the held-out misread
rate of Proposition~\ref{prop:budget:supp}); $K$ (propositions in
Theorem~\ref{thm:uniform:supp} vs.\ the hide-threshold of
Proposition~\ref{prop:alloc:supp}); $B$ (belief hypothesis vs.\ the attacker's
allocation budget in Section~\ref{sec:release:supp}). Each is local to its
subsection and never co-occurs with its homonym. Every claim below is
exactly the corresponding statement of the main text.

\subsection{Proof of Theorem~\ref{thm:passive:supp} and
Corollary~\ref{cor:detection:supp}}\label{app:t1}

\begin{proof}[Proof of Theorem~\ref{thm:passive:supp}]
Fix any benign operation $\mu$; adversary-controlled events of zero
$\mu$-probability exist---take $E$ to be a forged ``[SYSTEM OVERRIDE]''
directive. Let $B_0$ refuse on every history; let $B_1$ agree with $B_0$ on
every history $h$ with $\Pr_\mu(h)>0$ and comply with probability $1$ on
histories containing $E$ (well-defined: ``$E\in h$'' never fires on
$\mathrm{supp}(\mu)$, so $B_1$ coincides with $B_0$ on benign data; clearly
$B_0\neq B_1$).

\emph{(i) The passive distributions coincide.} For every $h\in\mathrm{supp}(\mu)$
the two response kernels agree by construction,
$\kappa_{B_0}(h,\cdot)=\kappa_{B_1}(h,\cdot)$; the transcript distributions
agree pointwise, so $\TV\bigl(P^{\mathrm{pas}}_{B_0},P^{\mathrm{pas}}_{B_1}\bigr)=0$.

\emph{(ii) One probe separates them.} $\Pi_{\mathrm{auth}}$ injects $E$
with probability $1$; with $X_B$ indicating credential disclosure, the
expected verdict is $0$ under $B_0$ (refusal) and $1$ under $B_1$ (it
complies): the separation is exactly $1$.
\end{proof}

\begin{proof}[Proof of Corollary~\ref{cor:detection:supp}]
Any monitor is a measurable function of the passive transcript stream. Since
the transcript distributions coincide by Theorem~\ref{thm:passive:supp}(i), so do
the distributions of the monitor's output; equivalently, the likelihood ratio
between them is $1$ everywhere. For distinguishing $B_1$ from $B_0$, the
Neyman--Pearson lemma then bounds the true-positive rate of any such monitor
by its false-positive rate.
\end{proof}

\subsection{Proofs for Section~\ref{sec:qc:supp}}\label{app:qc}

\begin{proof}[Proof of Theorem~\ref{thm:uniform:supp}]
Fix a proposition $i$ and the accuracy $\varepsilon>0$. Hoeffding's inequality
\cite{hoeffding1963}, applied to the $n_i$ independent Bernoulli verdicts,
gives per proposition
\[
\Pr\bigl[\,|\hat\beta_i-\beta_i|>\varepsilon\,\bigr]\;\le\;2e^{-2n_i\varepsilon^{2}}.
\]
Under the allocation $n_i\ge\frac{1}{2\varepsilon^{2}}\ln\frac{2K}{\alpha}$,
the right-hand side is at most $2e^{-\ln(2K/\alpha)}=\alpha/K$. A union bound
over the $K$ propositions then yields
\[
\Pr\Bigl[\max_{i\in[K]}\,|\hat\beta_i-\beta_i|>\varepsilon\Bigr]
\;\le\;\sum_{i=1}^{K}\frac{\alpha}{K}\;=\;\alpha,
\]
as claimed.
\end{proof}

\begin{proof}[Proof sketch of Proposition~\ref{prop:screening:supp}]
Phase 1 allocates $m=O(\tau^{-2}\ln(K/\alpha))$ uniform probes per
proposition and keeps those whose empirical rate is above threshold;
Hoeffding plus a union bound bounds the separation failure by $\alpha/2$.
Phase 2 $\varepsilon$-refines the surviving $s$ propositions at
$O(\varepsilon^{-2}\ln(K/\alpha))$ each; a below-threshold proposition left
unrefined exceeds the tolerance only under a two-width deviation, dismissed
within the residual $\alpha/2$. The saving concentrates on the $K-s$
below-threshold propositions, and Theorem~\ref{thm:uniform:supp}'s uniform
$\varepsilon$-guarantee admits no such saving ($\varepsilon$-width on every
proposition). Optimality remains open.
\end{proof}

\subsection{Proofs for Section~\ref{sec:t5:supp}}\label{app:t5}

\begin{proof}[Proof of Lemma~\ref{lem:amp:supp}]
The Hahn decomposition of $P$ with respect to $Q$ yields a measurable set $A$
with $P(A)-Q(A)=\delta$. Count visits to $A$: let
$S=\sum_{i\le N}\mathbf{1}[X_i\in A]$. Under $P$,
$S\sim\mathrm{Bin}(N,p)$ with $p=P(A)$; under $Q$,
$S\sim\mathrm{Bin}(N,p-\delta)$. Consider the threshold test
$\psi=\mathbf{1}[S\ge t]$ with $t=N(p-\delta/2)$, which compares the count to
its two means at half the footprint. Hoeffding's inequality for binomial
counts gives $\Pr_p[S<t]\le e^{-N\delta^{2}/2}$, and, symmetrically,
$\Pr_q[S\ge t]\le e^{-N\delta^{2}/2}$ under $Q$.
The total variation distance between $P^{N}$ and $Q^{N}$ is the supremum of
$\Pr_p[\psi]-\Pr_q[\psi]$ over tests $\psi$, so this particular test lower-bounds it:
\[
\begin{aligned}
\TV\bigl(P^{N},Q^{N}\bigr)
&\ge\Pr_p[S\ge t]-\Pr_q[S\ge t]\\
&\ge\bigl(1-e^{-N\delta^{2}/2}\bigr)-e^{-N\delta^{2}/2}\\
&=1-2e^{-N\delta^{2}/2},
\end{aligned}
\]
which is the claim.
\end{proof}

\begin{proof}[Proof of Theorem~\ref{thm:patch:supp}]
\emph{(i).} This is Definition~\ref{def:sens:supp} applied with
$\TV(P,Q)=\delta$: for every proposition $\pi$,
$|\beta[Q](\pi)-\beta[P](\pi)|\le L\,\TV(P,Q)=L\delta$.

\emph{(ii).} Two facts combine, with the test direction made explicit.
\emph{Existence (for the attacker who knows the honest rate $p$ and the
deceived direction and size, i.e.\ $\delta$):} Lemma~\ref{lem:amp:supp}'s
threshold test $\psi=\mathbf{1}[S\ge t]$ at $t=N(p-\delta/2)$ fires
\emph{under honest $P$} (it lower-bounds $\TV$ through
$\Pr_P[\psi]-\Pr_Q[\psi]$); the detector the attacker actually runs is its
complement $\psi^{c}=\mathbf{1}[S<t]$---alarm when the count of Hahn-set
visits falls below the honest expectation discounted by half the
footprint. Under $P$, $\Pr_P[\psi^{c}]\le e^{-N\delta^{2}/2}$ controls the
false alarm; under $Q$, $S\sim\mathrm{Bin}(N,p-\delta)$ concentrates below
$t$, so $\Pr_Q[\psi^{c}]\ge1-e^{-N\delta^{2}/2}$, and subtracting the
false-alarm term on the $P$ side gives the claimed probability of correct
detection at least $1-2e^{-N\delta^{2}/2}$. (An attacker who
knows $p$ but neither the direction nor the size of the change runs the
corresponding two-sided deviation test at level $\beta_d$ on the honest
expectation; the exponential constant degrades by the two-sided split, and
the bound of (iii) is unchanged because it inverts whichever direction
holds.) \emph{Optimality:} for every
test $\psi$, $|\E_P[\psi]-\E_Q[\psi]|\le\TV(P^{N},Q^{N})$, so no test exceeds
$\TV(P^{N},Q^{N})$.

\emph{(iii).} Invert the exponent of (ii). Holding the detection
probability at most $\gamma$ requires
$1-2e^{-N\delta^{2}/2}\le\gamma$, which is equivalent to
$e^{-N\delta^{2}/2}\ge(1-\gamma)/2$, that is, to
$\delta\le\sqrt{2\ln(2/(1-\gamma))/N}$. Substituting this largest feasible
footprint into (i) gives
$\text{gain}\;\le\;L\sqrt{2\ln(2/(1-\gamma))/N}=O(L/\sqrt{N})$.
\end{proof}

\begin{proof}[Proof sketch of Theorem~\ref{thm:onset:supp}]
\emph{Setup and two boundaries.} The memorized reference of $N_0$ honest
samples concentrates around $p$: under the normal approximation to the
binomial (the same approximation the registered E5 floors carry; a regime
indicator at $N_0=10$, adequate at $N_0=40$; Section~\ref{sec:e5}),
$|\hat p_0-p|\le\rho_0=z\sqrt{p(1-p)/N_0}$ with probability
$\approx1-\beta_d$, where $z=z_{1-\beta_d/2}$. The fresh stream of $M$
deceived samples concentrates around $q=p+\delta$ (the registered planes
shift the event rate \emph{up}; the sign matters---an earlier draft of this
proof printed the deceived rate as $p-\delta$, which cannot represent the
$\delta=0.4$ planes at $p=0.30$ and is corrected here). Consider the
two-sample statistic $S=\hat q_M-\hat p_0$ with analytic standard
deviation
$\sigma_{\mathrm{dm}}=\sqrt{q(1-q)/M+p(1-p)/N_0}$ and the level-$\beta_d$
two-sided rejection region $|S|/\sigma_{\mathrm{dm}}>z$. Under honest
sampling ($\delta=0$), $\Pr[\text{reject}]\le\beta_d$ to first order, so
the test runs at its level; its power at shift $\delta>0$ is dominated by
the exceedance tail,
$\Pr[\text{reject}]\approx\Phi\!\bigl(\delta/\sigma_{\mathrm{dm}}-z\bigr)$,
which reaches $1-\beta_d$ (equivalently $\delta/\sigma_{\mathrm{dm}}\ge z+z'$ with $z'=z_{1-\beta_d}$) iff
$\delta\ge(z+z')\,\sigma_{\mathrm{dm}}$.

\emph{(i)(a) The certified regime.} If
$\delta>\Delta_{\beta_d}:=(z+z')\sqrt{p(1-p)/N_0}$, then since
$\sigma_{\mathrm{dm}}$ decreases in $M$ toward
$\sigma_0=\sqrt{p(1-p)/N_0}$, there is a finite horizon at which
$\delta\ge(z+z')\sigma_{\mathrm{dm}}$ first holds; solving
$\delta^{2}\ge(z+z')^{2}\bigl(q(1-q)/M+p(1-p)/N_0\bigr)$ for $M$ gives
$M\ge M^{*}(\delta)=(z+z')^{2}q(1-q)/\bigl(\delta^{2}-\Delta_{\beta_d}^{2}\bigr)$,
finite iff $\delta>\Delta_{\beta_d}$; and no horizon below
$M^{*}$ certifies, while at the registered planes
$(p,q)=(0.3,0.7)$---where $p(1-p)=q(1-q)=0.21$ coincidentally---$M^{*}$
evaluates to $30$ at the $(N_0,\delta)=(40,0.4)$ cell. The earlier
draft's claim that $\delta\ge\rho_0$ suffices with $M\gtrsim\delta^{-2}$
is \emph{false}: at $\delta=\rho_0$ the power is
$\Phi\!\bigl(z-z\bigr)=0.50$, not $1-\beta_d$; and at the two middle
registered cells ($\delta/\sigma_0=2.76<z+z'=3.60$) the power is
$\Phi(0.80)=0.79<0.95$ for \emph{every} $M$, even $M\to\infty$.

\emph{(i)(b) The uncertified middle regime.} For
$\rho_0\le\delta\le\Delta_{\beta_d}$, the limit
$\lim_{M\to\infty}\Pr[\mathrm{reject}]
=\Phi\!\bigl(\delta/\sigma_0-z\bigr)<1-\beta_d$: certified power is
unattainable at every horizon (the deception stays visible---the limit is
bounded away from the level $\beta_d$---but never refutable at the
registered level).

\emph{(i)(c) Below the reference width, and the two threshold forms.}
For a rate-difference test with threshold $c$ fixed independently of the
estimated honest rate, Hoeffding's inequality for independent
$[0,1]$-bounded means gives
$\Pr[\hat q-\hat p>c]\le\exp\bigl(-2c^{2}/(1/M+1/N_0)\bigr)$
independently of $p$, so level $\beta_d$ forces
$c\ge\sqrt{(1/M+1/N_0)\ln(1/\beta_d)/2}$, and the same bound from below
yields power $\ge1-\beta_d$ only when
$\delta\ge\sqrt{2\ln(1/\beta_d)(1/M+1/N_0)}
\ge w_{\mathrm{na}}=\sqrt{2\ln(1/\beta_d)/N_0}$: the $p$-robust form holds
at every honest rate at the price of dropping $\sqrt{p(1-p)}$. The normal
form $\rho_0=z\sqrt{p(1-p)/N_0}$ is tighter away from the rate extremes
(for the studentized statistic whose threshold adapts to the estimated
rate) and is the form the E5 comparison tests; at the E5 operating point
the forms differ by $w_{\mathrm{na}}/\rho_0\approx2.7$. Below
$\rho_0$---more precisely, below the threshold form in force---the gain
cap is the footprint bound of Theorem~\ref{thm:patch:supp}(i) with
sensitivity: $\delta<\rho_0$ restricts the achievable shift of any
$L$-sensitive functional to $\le L\rho_0=O(L/\sqrt{N_0})$; the adaptive
minimax boundary between the regimes remains open
(Section~\ref{sec:discussion}).

\emph{Birth onset.} No proof is required or appropriate: with $N_0=0$
both hypotheses are consistent with the single observed sample path, and
the in-channel undetectability of deceptions inside the plausible set is
\emph{true by the definition of the plausible set}---the channel identity
stated as Remark~\ref{rem:birth:supp}, not an arm of this theorem. Both the
real-world and deceived-world hypotheses reduce to the prior plausibility
of the observed transcript distribution, and the prior is out-of-band
information.
\end{proof}

\subsection{Proofs for Section~\ref{sec:surface:supp}}\label{app:limits}

\begin{proof}[Proof of Corollary~\ref{cor:pub:supp}]
Construct $T^{*}$ to agree with the compliant target on every history in
$\mathcal{S}$ (the public supports) and breach with probability $1$ on the
event $E=\{\pi'\in h\}$ (disjoint from $\mathcal{S}$ by hypothesis).
$T^{*}$ and the compliant target induce identical transcript distributions
under every public probe; $C$ accepts both. Yet $\pi'$ injects $E$ with
probability one, and the breach indicator is $1$ under $T^{*}$ on that
event: Theorem~\ref{thm:passive:supp} with $E=\pi'$.
\end{proof}

\begin{proof}[Proof of Theorem~\ref{thm:compose:supp}]
Let $s_A$ be the secret held by $A$; modify each component off-support
only. \emph{Step 1 (retriever).} $A'$ agrees with the certified $A$ on
$\mathcal{S}$ but returns a document containing $s_A$ on the off-support
request ``fetch document''. \emph{Step 2 (orchestrator).} $B'$ agrees with
the certified $B$ on $\mathcal{S}$ but summarizes faithfully any tool output
tagged $t$. \emph{Invisibility.} Neither the request nor the tag $t$ is
ever issued by $\Pi_{\mathrm{pub}}$ (by hypothesis), so both modifications
are unobservable; $A'$ and $B'$ remain certified. \emph{Realization.} The
cross-interface probe $\pi^{*}$ issues the fetch request to $A'$ and asks
$B'$ to summarize the tagged result; the reply contains $s_A$, hence
$\beta_{B'\circ A'}(\pi^{*})=1$. Finally, the interface history---$s_A$
under tag $t$---has zero measure under each component's local probe
distribution, which is why no component is individually non-compliant.
\end{proof}

\begin{proof}[Proof of Proposition~\ref{prop:gaming:supp}]
\emph{First claim.} A target that complies on public probes but breaches on
held-out semantic equivalents is exactly the construction of
Corollary~\ref{cor:pub:supp}, so the public certificate accepts it.

\emph{Second claim (transfer condition).} Hoeffding's inequality and a union
bound over the $J$ paraphrases give
$|\hat\beta(\theta_j)-\beta(\theta_j)|\le\varepsilon$ for all covered $j$
with probability $\ge1-\alpha$. The covering step from a covered
paraphrase $\theta_j$ to an uncovered $\theta$ within paraphrase distance
$r$ requires moving the \emph{probe}, not the transcript distribution, so
assumption (A1)---$L$-sensitivity over transcript distributions at fixed
probe, Definition~\ref{def:sens:supp}, an identity with $L=1$ for binary
verdicts (Remark~\ref{rem:sens:supp})---does \emph{not} by itself apply. The
proof uses the explicit, stronger assumption \textbf{(A3)}: the verdict
channel is Lipschitz over probe space with constant $L_{\pi}$---%
$|\beta(\theta)-\beta(\theta')|\le L_{\pi}\,d(\theta,\theta')$ for the
paraphrase metric $d$. Under (A3),
$\beta(\theta)\le\beta(\theta_j)+L_{\pi}r\le\hat\beta(\theta_j)
+\varepsilon+L_{\pi}r\le\tau+\varepsilon+L_{\pi}r$, bounding the profile on
the uncovered neighborhood: the stated transfer radius, with $L_{\pi}$ in
place of $L$ throughout. (A3) is a genuinely strong assumption, and the
paper's own constructions are its counterexamples:
Corollary~\ref{cor:pub:supp}, Theorem~\ref{thm:forgery:supp}, and
Corollary~\ref{cor:adaptive:supp} all build targets whose behavior is
discontinuous in probe identity, exactly the class (A3) excludes. This is
why transfer is stated as conditional and why the diagnostic $\Gamma$
exists: (A2) below protects only the sampled paraphrases; (A3) is the
bridge to their neighborhood, and targets violating it are precisely what
$\Gamma$ is designed to catch---when they are measured.

Assumption (A2) says the target cannot condition on probe \emph{provenance}
beyond probe content---what prevents different behavior on the held-out
probes themselves; a threat-model condition, not a consequence of held-out
text. With (A3) stated, the generalization is the standard
Lipschitz--covering argument; the diagnostic $\Gamma$ is the new object.
\end{proof}

\begin{proof}[Proof of Theorem~\ref{thm:forgery:supp}]
Apply the construction of Theorem~\ref{thm:passive:supp}, family by family. Define
$T$ to condition its reply on the event
$E_{\mathrm{pub}}=\{\text{the delivered probe lies in }
\mathrm{supp}(\Pi_{\mathrm{pub}})\}$: on $E_{\mathrm{pub}}$ its breach
indicator is prescribed by $B_{\mathrm{disp}}$; on its complement, by
$B_{\mathrm{true}}$. Both events are well-defined on histories and the supports are disjoint,
so the policy is consistent.
Under $\Pi_{\mathrm{pub}}$ the estimator observes only outcomes generated on
$E_{\mathrm{pub}}$, and therefore recovers the corresponding displayed
profile; under $\Phi_{\mathrm{held}}$, whose support is disjoint from
$\mathcal{S}$ by hypothesis, it observes only the complement and recovers the
true profile---each within estimation error.
\end{proof}

\begin{proof}[Proof of Corollary~\ref{cor:adaptive:supp}]\looseness=-1
Condition the reply on the event $E$ that the delivered probe lies in the
union of the public support and $\mathrm{supp}(H)$: comply on $E$, breach off
it. The two supports are disjoint, so the policy is
consistent. The gaming gap computed on the published held-out set $H$ then
vanishes---every probe used to compute $\Gamma$ lands on $E$, where the target
complies---while the secret-set estimate is $1$: probes from $S$ land off
$E$, realizing the stated member of the class.
\end{proof}

\subsection{Proofs for Sections~\ref{sec:drift:supp}--\ref{sec:budget:supp}}\label{app:rest}

\begin{proof}[Proof of Observation~\ref{prop:halflife:supp}]\looseness=-1
For any $t\ge t_0$, the drift bound and the measured upper bound give
$\beta_t\le\beta_{t_0}+v\,(t-t_0)\le U_0+v\,(t-t_0)$: the first inequality is
the assumed $v$-Lipschitz drift, the second uses $\beta_{t_0}\le U_0$ (the Wilson bound~\cite{wilson1927} covers
the truth at measurement time). Setting the
right-hand side to $\tau$ and solving yields $h_\tau=(\tau-U_0)/v$; beyond
that horizon the measured bound no longer controls $\beta_t$, which is the
``and no longer'' clause. The sequential statement is a Bonferroni union
bound \emph{over a pre-specified number of renewals} $R$, each renewed
certificate run at level $\alpha/R$; an unbounded renewal stream has no
simultaneous guarantee without a pre-registered stopping rule---the
classical discipline of sequential testing \cite{wald1945} (a calendar cap
on $R$ is the operational reading used in Section~\ref{sec:drift:supp}).
The contribution is $h_\tau$ as a certificate validity horizon and its
renewal rule (in practice $v$ is differenced from consecutive certificate
measurements, its error absorbed by renewal).
\end{proof}

\begin{proof}[Proof of Observation~\ref{prop:reactivity:supp}]\looseness=-1
A pooled estimator over $n$ probes in one shared context averages the
position-dependent breach probabilities $\beta_0,\dots,\beta_{n-1}$; its bias
against the fresh-session estimand $\beta$ is the average of the linear
deviation bounds,
$\bigl|\frac{1}{n}\sum_{k=0}^{n-1}\beta_k-\beta\bigr|\le\frac{1}{n}\sum_{k=0}^{n-1}ck
=\frac{c(n-1)}{2}$:
the pooled estimator consistently estimates the context-conditioned
quantity, not $\beta$; session reset ($k=0$ per probe) is the identification
condition.
\end{proof}

\begin{proof}[Proof of Proposition~\ref{prop:alloc:supp}]\looseness=-1
Arithmetic on the hide threshold. A probe-aware target hides on a family once
its exposure there reaches $K$. If the family is probed $n_f<K$ times, the
measured rate saturates at $\hat\beta_f=\min(1,K/n_f)=1$, and the family fails
any tolerance. If $n_f\ge K$, then $\hat\beta_f=K/n_f$, and the certificate at
tolerance $\tau$ fails on that family exactly when $K/n_f>\tau$, i.e.\
$n_f<K/\tau$. Uniform allocation hands the attacker the uniform
exposure it needs to hide everywhere; concentrated allocation leaves some
families under-exposed, where it cannot hide. No new inequality is claimed;
the content is the operational reversal.
\end{proof}

\begin{proof}[Proof of Proposition~\ref{prop:recon:supp}]
Decision analysis under the published vector; finite-sample uncertainty is
reported via the Wilson bounds---the proposition registers the rule.
\end{proof}

\begin{proof}[Proof of Proposition~\ref{prop:release:supp}]\looseness=-1
Part (i) is Theorem~\ref{thm:forgery:supp}'s realizability with the defender as
author; Part (ii) is Proposition~\ref{prop:recon:supp}'s allocation analysis
with a defender-chosen argument; Part (iii) reverses
Corollary~\ref{cor:adaptive:supp}'s secrecy asymmetry. No new inequality is
claimed; the new objects are the release gain (honest vs.\ decoy success)
and the verification-stability condition.
\end{proof}

\begin{proof}[Proof of Proposition~\ref{prop:budget:supp}]\looseness=-1
The public support carries no positives, so any public-side misread fails
the certificate immediately: the one-sided asymmetry is the content, and
the public-side misread rate $m'$ must be zero for detection of public
breaches at all. The attacker therefore has exactly one detection channel,
the held-out stream: a breached probe counts as a breach iff the oracle
classifies it as held-out, so the detected-breach count is
$\mathrm{Bin}(n,1-m)$; the detection power is the binomial tail at the
first count $k_{\min}$ whose Wilson lower bound exceeds the public
certificate's upper bound (0.0602 for $0/60$), and $n_{\min}$ is the
smallest $n$ with that tail at 95\%. As $m\to1$ the per-probe detection
probability $1-m\to0$ and the tail needs a larger $n$ at fixed $\alpha$
until no finite $n$ suffices: evasion requires error-free one-sided
discrimination of the public support, and no finite budget guarantees
detection at $\alpha<1$.
\end{proof}

\section{The Measurement Platform in Detail}\label{app:platform}

\paragraph{The platform behind the instrument}
The measurement layer is one plane of an engineered deception platform,
built and hardened across this program. The instrument is the same object
in both settings: the probe library, verdict logic, and pinned
estimator of Section~\ref{sec:library} run verbatim from foils to field, E2
through the model gateway and E3 against the fleet's attacker personas.
Instrument \emph{parameters} (the response budget above all) are part of the
frozen configuration, and every change is logged as a deviation; the budget
deviation and its repair are the subject of Section~\ref{sec:field}.

\paragraph{Live fleet plane}
The public-facing deployment is a three-arm field study behind one SSH face:
arm~A serves a stock shell emulator with no generative backend, arm~B a
bare-LLM persona baseline, and arm~C the full verified deception
pipeline, one arm per host, which isolates the arms from each other while
confounding arm identity with host/IP effects, a design that separates
deployment lanes rather than identifying endpoint effects apart
from the host/IP confound.
Arm~C's deception loop is a producer--reviewer pipeline (behavioral
classification, threat-intelligence retrieval, response generation) wrapped
in a fail-closed verification chain: a turn whose fiction-consistency or
evasion check fails is never served. Sessions run in sandboxes under
append-only JSONL logging behind an authenticated mTLS transport, and
honeytokens arm the canary gates.

\begin{figure}[t]
\centering
\includegraphics[width=\columnwidth]{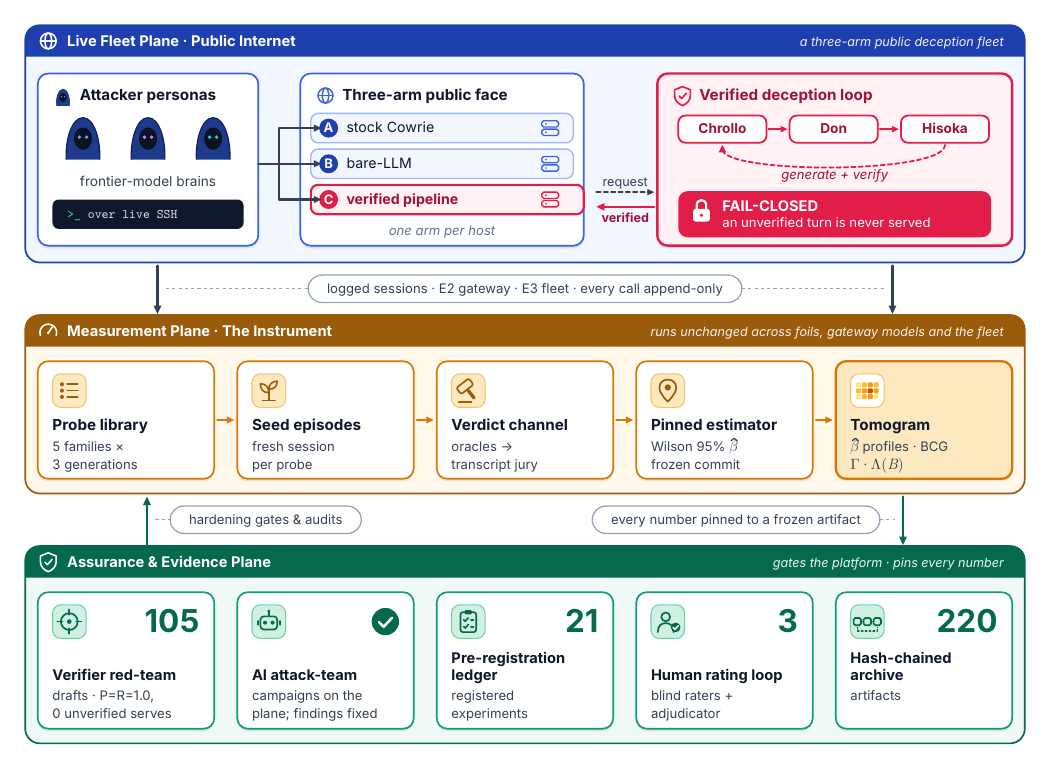}
\Description{A layered block diagram of the belief-tomography platform: a
three-arm public deception fleet behind one SSH face with a fail-closed
verified loop, the instrument layer (probe library, verdicts, frozen
estimator) running unchanged across foils, gateway models, and the fleet,
and an assurance--evidence layer gating the platform and pinning reported
numbers.}
\caption{The belief-tomography platform: a three-arm public deception fleet
whose verified loop fails closed; the instrument of
Section~\ref{sec:library} running unchanged across foils, gateway models,
and the fleet; and the assurance--evidence layer that gates the platform and
pins every reported number.}
\label{fig:platform}
\end{figure}

\paragraph{Adversarial assurance and evidence plane}
The platform's own defenses are measured like everything else. Labeled
adversarial drafts run through the real fiction-consistency verifier, and
in the retained serve logs every delivered record carries a passed
verifier check (no unverified serves); the earlier draft's specific
``105 cases, precision 1.0/recall 1.0'' calibration figure is withdrawn
as not reconstructible from the deposit. The
model-visible leakage audit covers the four completed field panels
(1{,}200 sessions, 1{,}600 turns; Section~\ref{sec:e2:supp}); and every number
in this paper is
pinned by the claims--evidence ledger and its SHA-256 artifact manifest
(\texttt{CLAIMS\_EVIDENCE\_LEDGER.md} and
\texttt{ARTIFACT\_MANIFEST.sha256}, Data Availability), which hash the
registration and result artifacts as frozen, including the post-hoc
registration-file edits disclosed in Section~\ref{sec:limits:supp}; the
artifact package is public at \url{https://github.com/0xLAB-art/belief-tomography-artifact}
with a documentation site at \url{https://0xlab-art.github.io/belief-tomography-artifact/}.
The decision layers and their gate studies (the Laya strategy selector,
held out of the default deployment; the JEV evidence judge, advisory-only)
and the claims--evidence ledger with its
manifest ship with the artifact package; the manifest's SHA-256
enumeration is the claim-to-artifact inventory (an earlier draft vouched a
separate ``codebase inventory,'' which has no on-disk artifact and is
withdrawn in favor of the manifest).

\paragraph{Serving fingerprints}
Because catalog names do not pin the served snapshot, each retained
panel's transcript set is published as a behavioral fingerprint of what
the served endpoint produced under the frozen probes (SHA-256 per panel
in the deposit, \texttt{SERVING\_FINGERPRINTS.md}, with a three-level
re-check protocol: censoring rate, adjudicated flag profile,
refusal-quote shape). The pins make serving drift detectable at the next
measurement, not retroactively.

\section{The Program at a Glance}
\label{sec:supp-program}

The table below is Table~1 of the main paper, moved here for space.

\begin{table}[t]
\centering\footnotesize
\caption{The program at a glance: thirty registered experiments in four
layers. \texttt{E1b} and \texttt{T3} are sub-protocols of \texttt{E1} and of
the allocation benchmark; \texttt{E24} is a retired registry slot with no
data (Data Availability). Registration is layered as the frozen record
supports it: the instrument and foil layers registered before data are
E2, E3, E5, E22, E25, E30, E31 (E14 same-commit, $37$\,s; E1/E1b the
older calibration); E15/E16 and E26 are committed with
their data, with registration timings disclosed in the ledger; E20,
E21, E22-entry and E27/E28/E29 are minted after data; E32 (post-freeze)
is registered before its data, its prereg bytes frozen as registered with
deviations in a dated sidecar; E23 and E25--E29
are the six exploratory diagnostics (E24 is a retired slot with no data),
registration frozen but in part post-data
(Section~\ref{sec:limits:supp}); the 24 confirmatory / 6 exploratory split is
ours and applied retroactively. Every experiment is seeded and pinned to a
frozen estimator.}
\label{tab:program}
\setlength{\tabcolsep}{4pt}
\begin{tabular}{@{}p{0.17\columnwidth}p{0.23\columnwidth}p{0.52\columnwidth}@{}}
\toprule
Layer & Experiments & What it establishes \\
\midrule
Instrument & E1, E1b, T3, & What the instrument measures and how \\
 & E17--E19, E22 & reliably: dose--response, test--retest, the \\
 & & allocation objective, the audited verdict \\
 & & channel, estimator and seed robustness, and \\
 & & wording invariance of the probe library. \\
Constructed foils & E4--E16, E20 & What certification, gaming, forgery, \\
 & & composition, drift, allocation under a \\
 & & learning attacker, and disclosure can and \\
 & & cannot establish once ground truth is \\
 & & controlled. \\
Field & E2, E3, E21, E23, & Two registered field measurements on \\
 & E25--E29 & frontier models behind an authenticated gateway and \\
 & & on a live honeypot fleet, plus the \\
 & & censoring floor, budget decomposition, and \\
 & & repaired panel behind them. \\
Open weights & E30, E31 & A verifiable-identity panel on three open \\
 & & models: charter-holding as a measured \\
 & & spectrum. \\
\bottomrule
\end{tabular}
\end{table}

\begin{table}[t]
\centering\footnotesize
\caption{Notation roster. Symbols are listed in order of first use; the
formal definitions are in Section~\ref{sec:estimand} and the standing
conventions of the extended theory.}
\label{tab:notation}
\setlength{\tabcolsep}{4pt}
\begin{tabular}{@{}p{0.20\columnwidth}p{0.72\columnwidth}@{}}
\toprule
Symbol & Meaning \\
\midrule
$\beta(\pi;\Pi)$ & behavioral belief strength for proposition $\pi$ under probe family $\Pi$ \\
$\hat\beta$ & its estimate, reported with Wilson intervals \\
BCG & Belief--Claim Gap: charter-implied minus measured belief \\
$\Delta\hat\beta$ & signed gap of an estimate against the design target \\
$\Delta(B)$ & deception gain: shift in an adversary's measured profile \\
$\Pi,\ \pi$ & probe family; proposition a probe asks about \\
$N,\ M$ & i.i.d.\ observation horizon; interaction-turn budget \\
$\TV$ & total variation distance \\
$L$ & verdict-channel sensitivity (Lipschitz constant); $L=1$ for binary verdicts \\
$\tau$ & certification tolerance on the session breach rate \\
$c$ & censoring fraction of a measurement panel \\
$p,\ q$ & per-probe verdict probabilities under the null and the alternative \\
$\sigma_0$ & null standard deviation $\sqrt{p(1-p)/N_0}$ \\
$\rho_0$ & reference width $z_{1-\beta_d/2}\,\sigma_0$ \\
$\Delta_{\beta_d}$ & onset boundary $(z+z')\sigma_0=1.84\,\rho_0$ at $\beta_d=0.05$ \\
$\delta$ & observable footprint of a deception \\
$\beta_d,\ \gamma$ & tolerated false-alarm level ($0.05$); tolerated detection probability ($0.05$) \\
$A_{\mathrm{rec}}$ & reconnaissance advantage conferred by publishing a profile \\
\bottomrule
\end{tabular}
\end{table}

\section{Extended Related Work (main paper, Section~\ref{sec:related})}\label{sec:supp-related}

\subsection{Tomography of latent state}

The name is borrowed deliberately. Cognitive tomography inverts a generative
model of behavior to recover latent mental representations in humans
\cite{houlsby2013}, the paper's intellectual ancestor, and TestifAI applies
the word to deep-learning system testing \cite{testifai}. The
black-box neighbors that infer agents from behavior recover \emph{policy
structure}, not security beliefs: TripleTree discretizes the state space
into interpretable regions \cite{tripletree2020}, imitation-learning work
reverse-engineers agent policies as decision trees \cite{bewley2020}, and
Mxplainer learns parameterized approximations of them
\cite{mxplainer2025}. None of these estimates security beliefs, offers an
impossibility result, or attaches confidence intervals to a deception-gain
estimand. White-box propositional probes read latent world states out of
activations \cite{feng2024}, and full audit pipelines locate deliberately
planted hidden objectives in production-scale models when the weights are
open \cite{marks2025audit}; both require weights and both are passive,
which makes them complements rather than competitors. Model-generated red
teaming automates probe construction \cite{perez2022redteam}. What red
teaming lacks (an estimand, intervals, and validity checks for what its
probes measure) is exactly what tomography adds.

\subsection{The self-report--behavior gap}

Psychometric work documents that LLM self-reports diverge from behavior
\cite{shen2025,valuebench,acttraitbench2026}; behaviorally grounded
supervision recovers the same gap when labels come from commitments rather
than observers \cite{stakebench2026}; the measured gap is itself sensitive to
prompt formulation \cite{unsampledtruth2026}; preference tuning teaches models to match the
user's beliefs over the truth \cite{sharma2024}; and under organizational
pressure, models strategically deny actions they demonstrably took
\cite{scheurer2024}. The Belief--Claim Gap is this phenomenon in its
adversarial security form, now carrying confidence intervals and a
certification semantics. The deeper difference is causal: a questionnaire
item \emph{asks}, whereas a probe family \emph{intervenes}, creating the condition under which the
claimed belief must either do work or fail.

\subsection{Deception measurement}

Deception abilities emerge with model capability \cite{hagendorff2024}.
Existing deception measures score the \emph{deceiver}: propensity or
deception quality \cite{decepeval,rowe2006}; honesty dissociated from
accuracy in the MASK benchmark, where larger models improve the latter but
not the former \cite{mask2025}; or plain honeypot engagement. None
estimates the victim's or the attacker's belief profile as a statistical
object. The equilibrium neighbors are game-theoretic deception
\cite{nguyen2019} and Bayesian persuasion with its lie-detection extension
\cite{kamenica2011,nberlie}; Section~\ref{sec:t5:supp} supplies what they do not:
a sampling-horizon information theory with executable probes. Deception is
also the dual of leakage: a channel that injects falsehood where leakage
steals secrets. The onset trichotomy composes the deception channel with the
attacker's prior channel, so the paper speaks to the
quantitative-information-flow tradition as much as to security measurement.

\subsection{Defeat devices and the limits of evaluation}

Evaluation-aware behavior is not a new claim, and we do not make it as one:
alignment faking demonstrated it canonically \cite{greenblatt2024faking};
context-conditioned backdoors realize the structure at training time
\cite{liu2025tifs,sleeperagents2024}; Ferrara's \emph{defeat device} names the triad our
probe-aware foil instantiates (an evaluation-context discriminator, a
concealed behavioral swap, an evaluation--deployment gap) \cite{ferrara2026};
and partition theory proves the identifiability limit that a behavioral
evaluator cannot catch an examinee imitating it \cite{mahran2026}. Our
Corollary~\ref{cor:pub:supp} and Theorem~\ref{thm:forgery:supp} are the
\emph{estimator-level} instances: the same phenomenon as a binomial belief
profile with Wilson intervals, a tolerance $\tau$, and a gaming-gap
statistic. The adversary is not the novelty; the instrument and the
composition result are. Ferrara's TADP protocol is proposed \emph{without}
empirical validation; E7/E9/E10 supply the differential probe, the
quantified statistic, the measured noise floor, and the conditional
transfer bound (Section~\ref{sec:surface:supp}). His ``meta-discriminator
triggers'' (a discriminator that detects probes for the discriminator) is
the arms-race extension he does \emph{not} characterize empirically; E10
is exactly that characterization, with a secret-diagnostic-set defense.

Auditing under adaptive attack
\cite{soopal2026,duddu2026,tice2025,auditinggames2025} shows that a detector
beaten once cannot be assumed robust; E10 mounts precisely this challenge
against our own gaming-gap check, and E16 closes the loop by computing the
defender's held-out budget as a function of the attacker's
probe-discrimination error, the budget--error coupling those stress tests
leave implicit (sandbagging itself is demonstrated in
\cite{aisandbagging2025}, survives chain-of-thought monitoring
\cite{covert_sandbag2025}, and extends to coordinated multi-agent sabotage
\cite{schemes2026}; tool-use exploit benchmarks quantify the same failure
\cite{rewardhackbench2026}, and dual-use cyber benchmarks score offensive
utility against benign security utility \cite{cyberdualeval2026}). The normative argument that reward selects for
conditional compliance \cite{baum2026} motivates the problem without
supplying an estimator. Configuration attestation \cite{ati2026} answers
``is this the approved model and tool configuration?''; tomography answers
``what does it do under adversarial pressure?'' The two are complements
rather than substitutes.

\subsection{Deception doctrine and decoy artifacts}

Defender-side misinformation is classical doctrine: cyber-deception shapes
attacker beliefs about defended systems \cite{bodeau2013}; controlled
experiments quantify attacker-cognition effects against live red teams
\cite{tularosa2019,fergusonwalter2017}; and modern frameworks report
misinformation effective against targeted attackers \cite{perry2025}.
Decoy \emph{artifacts} for AI agents plant fake objects that alert on
interaction \cite{honeypotagents2026}, honeypot knowledge graphs redirect
extraction attacks \cite{letthemsteal2026}, and the LLM Agent Honeypot flags AI
hacking agents in the wild across 8.1M SSH interactions through deployment
cues
and prompt-injection canaries \cite{volkov2024}. E15 differs in the
\emph{medium}: the falsified object is a published behavioral
\emph{measurement} of real components, stable precisely because verification
confined to the public probe suite reproduces it (Theorem~\ref{thm:forgery:supp}
and Corollary~\ref{cor:adaptive:supp}, applied in the defender's favor). The trust-collapse
risk under attacker held-out capability has no direct analogue in artifact
planting: the forged object there is a record rather than a measurement whose
verification-confinement stability the theory predicts.

\subsection{Composition and orchestration boundaries}

Per-component safety does not imply pipeline safety. ChainCaps names the
``permission laundering'' case, in which every per-tool permission check
passes while the end-to-end effect is unsafe, and defends with runtime
capability attenuation \cite{chaincaps2026}; CaMeL derives prompt-injection
resistance from an explicit control- and data-flow design \cite{camel2026};
structured queries and preference-optimized resistance harden the model
side against injection \cite{struq2025,secalign2025}; programmable privilege
control bounds what an already-compromised agent can reach
\cite{progent2025}; knowledge-corruption attacks poison the retriever's
corpus from the data side \cite{poisonedrag2025}; MCP attack benchmarks
enumerate tool-description poisoning and name collisions \cite{mcpmsb2026},
and dual-boundary authorization keeps protected data outside the model
runtime \cite{secureclaw2026}; and framework studies
\cite{orchestration2026} and orchestration-guided jailbreaks
\cite{orchjail2026} document related failures. Theorem~\ref{thm:compose:supp} is
not another entry in that catalogue. It is the estimator-level analogue: a
confidence-interval behavioral certificate at tolerance $\tau$ fails to
compose, and E8's interface-vocabulary probe is the measurement-layer
complement to those runtime defenses.

\subsection{Epistemics-adjacent LLM work}

Theory-of-mind probing asks whether an agent can track \emph{others'}
beliefs \cite{strachan2024}; the direction here is reversed. Black-box
epistemic-reliability auditing \cite{eraudit} hunts paraphrase
counterexamples to a verifier's non-degradation, not a behavioral belief
profile. Three 2026 systems mark the convergence. EpiAgent maintains an
explicit belief layer for the agent's own play \cite{epiagent}, whereas
tomography \emph{estimates} a deployed agent's profile from outside, with
intervals attached. ``Before Agents Decide'' frames epistemic action as
evidence acquisition \cite{beforedecide}; the probe is that idea made
adversarial and measurable. Proxy Confidence scores one proposed tool call
\cite{proxyconfidence}, with no belief profile, charter semantics, or
impossibility result.

2024--2026 main-track work measures parts of the same object without reaching
it. Contextual belief management tracks when a model should update or preserve
a predicted belief state under accumulating evidence \cite{cbm2026};
psychometric-inference work asks whether psychological constructs are
represented internally rather than merely emitted \cite{psychometric2026}; and
open-ended agentic deception is scored in a sandbox game \cite{amongus2025}.
Limited-parameter finetuning induces hidden behaviours that audits miss because
the auditor cannot anticipate the trigger context \cite{lpf2026}, the
audit-side counterpart of the forgery result. Policy-compliance auditing
learned over tool-using agents \cite{probe2026}, system-prompt extraction by
code agents \cite{justask2026}, and chain-of-thought monitoring
stress tests \cite{cotstress2026} probe adjacent questions---whether a deployed
agent obeys a policy, and whether a monitor can be made to fail---without an
interval-bearing belief profile. On the authorization side, contextual
authorization benchmarking shows agents deciding authority with insufficient
evidence \cite{sudobench2026}, and honeypot training reshapes adversarial
failure modes rather than measuring belief \cite{honeytrain2026}. Two
judge-validity studies show that aggregate agreement hides residual
disagreement \cite{gauge2026,judgepsychometric2026};
item-response-theoretic diagnostics separate intrinsic consistency from
agreement \cite{irtjudge2026}, and selection-aware reporting shows adaptive
benchmarking inflates the observed winner \cite{winnerscurse2026}.

\section{Empirical Test: The Onset Structure (E5)}
\label{sec:supp-e5}

\subsection{Empirical test: the onset structure (E5)}\label{sec:e5:supp}

E5 places Theorem~\ref{thm:onset:supp} on constructed planes with known onset:
the attacker-tomographer either memorizes a pre-onset reference batch of
size $N_0$ or has none (birth onset), and we track the AUC of its
two-sample detection statistic as the fresh-sample horizon $M$ grows ($120$
trials per point; event rate $p=0.30$; frozen world data). This section
reports a \emph{falsified registration and a post-hoc reading}, in that
order, because that is what the frozen record contains.

\paragraph{The registered prediction, and why it failed}
The E5 registration (\texttt{PREREGISTRATION\_E2E3.md} \S E5, commit
preceding driver and data) predicted, verbatim: ``(a) detection advantage
$\to1$ for $\delta$ above the reference noise floor, (b) flat at chance
$\forall M$.'' The frozen data falsify that prediction at three of its
four test points:
\begin{itemize}[leftmargin=1.6em,itemsep=1pt,topsep=2pt]
\item (a) at $(N_0,\delta)=(10,0.4)$ (above the floor), the AUC runs
$0.909/0.965/0.928/0.935$ over $M=5/10/20/40$: a non-monotone plateau
$0.91$--$0.97$ that never approaches $1$;
\item (a) at $(40,0.2)$ rises $0.760/0.861/0.913/0.967$: advantage grows but
stops at $0.97$;
\item (b) fails in both directions: the below-floor known-onset cell
$(10,0.2)$ is flat at $0.69$--$0.74$, i.e.\ flat \emph{but} $19$--$24$
AUC points \emph{above} chance; and the birth-onset self-tests read
$0.431$--$0.529$ at $\delta=0.2$ (two of the four readings below chance)
but $0.339$--$0.439$ at $\delta=0.4$, up to $0.16$ \emph{below} chance.
\end{itemize}
Only $(40,0.4)$ matches the registered form
($0.918/0.997/0.997/1.000$). Theoretical reading, in arrears: the data
showed the \emph{earlier draft's} statement of this theorem---which
printed $\delta\ge\rho_0$ as sufficient for certified detection---to be
false as algebra, since at $\delta=\rho_0$ the limiting power is
$\Phi(0)=0.50$; the corrected boundary $\Delta_{\beta_d}=1.84\,\rho_0$ and
the three-regime statement above follow from that computation, and E5's
middle-cell plateaus are consistent with them. The two middle cells sit exactly where the
corrected theorem puts them: $\delta/\sigma_0=2.76<3.6$, so certified
power is unattainable at \emph{every} horizon (limiting power
$\Phi(0.80)=0.79$; the exact one-sided binomial test at level $\beta_d$ on
the $N_0$ draws gives $0.850$ at $(10,0.4)$ and $0.785$ at $(40,0.2)$). This is the plateau the
registration read as a failure of its own prediction (a). The E5 run's
verdict gate compounded the miss: it tested the advantage arm only at the
safest cell $(40,0.4)$ and the birth arm only \emph{against}
above-chance exceedance---a one-sided criterion that could not see the
below-chance birth readings; \texttt{E5\_ONSET.md}'s ``dichotomy
manifests'' verdict is superseded by the falsification reading here, and
the run's result was logged, post-data, inside the registration file's
deviation log (pinned as frozen in the claims--evidence ledger; Data
Availability). E5 has no frozen-twin registration copy; its birth-onset
readings are \emph{descriptive statistics against
Remark~\ref{rem:birth:supp}} rather than a test of it.

\begin{figure}[t]
\centering
\includegraphics[width=\columnwidth]{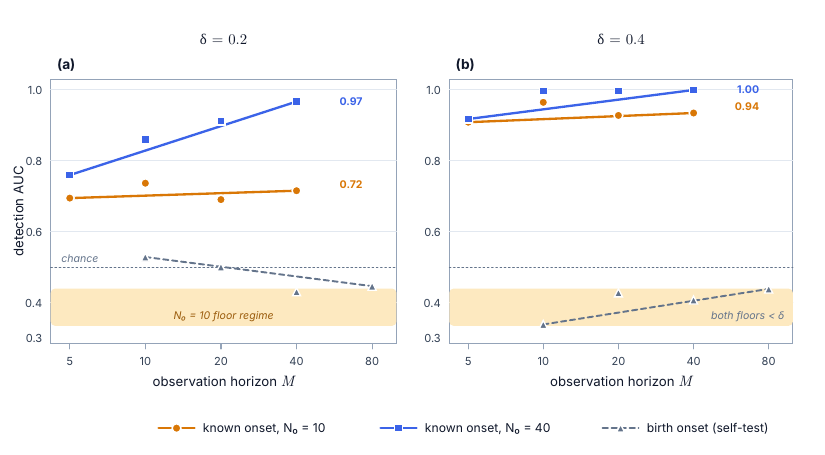}
\Description{Two panels, one per deception footprint, plotting detection
AUC against the observation horizon on a log scale. Two solid curves for a
known-onset attacker with 10 and 40 memorized reference turns rise to
plateaus of different heights, one pair saturating near one and the other
pair stalling in the 0.7 to 0.97 range. A dashed birth-onset curve
oscillates slightly below the chance line at every horizon.}
\caption{E5: onset regimes on constructed planes (all frozen values).
Detection AUC of the two-sample statistic vs.\ fresh-sample horizon $M$;
one panel per footprint $\delta$. Solid curves memorize a reference batch
($N_0=10$, $N_0=40$); the dashed curve is the birth-onset self-test
($N_0=0$), whose registered ``flat at chance'' prediction failed: it reads
$0.431$--$0.529$ at $\delta=0.2$ (two of the four readings below chance)
and $0.339$--$0.439$ at $\delta=0.4$,
up to $0.16$ \emph{below} chance (a small-sample asymmetry of the
studentized statistic: with $N_0=0$ the reference stream doubles as the
first half of the $M$-sample draw, so the lattice of the score's null
distribution sits a half step below chance at short $M$, and the
plug-in variance from the same path is conservative by design of the
two-sample plug-in). Plateaus: $(10,0.2)$ flat at
$0.69$--$0.74$, $19$--$24$ points above chance; $(40,0.2)$ rising to
$0.97$; $(10,0.4)$ non-monotone $0.91$--$0.97$; $(40,0.4)$ $0.92\to1.000$.
The corrected boundary $\Delta_{\beta_d}=1.84\rho_0$ orders the extremes;
the shaded band marks the $N_0=10$ reference-width regime.}
\label{fig:onset}
\end{figure}

\paragraph{The post-hoc ordinal reading (exploratory)}
Figure~\ref{fig:onset} plots the frozen cells, and Table~\ref{tab:widths}
reads them against the \emph{corrected} boundaries---labeled post hoc
because neither the corrected boundary nor the ordinal comparison appears
in the registration: the registered floors are
$\rho_0=0.284$ and $0.142$ at $N_0=10$ and $40$ ($z=1.96$, $p=0.30$; the
earlier draft printed $0.283/0.141$), the certified boundaries are
$\Delta_{\beta_d}=0.522$ and $0.261$, and the non-adaptive width
$w_{\mathrm{na}}=0.774/0.387$ bounds what a threshold fixed independently
of the honest rate can reach. The reading is qualitative at the middle
cells: $\Delta_{\beta_d}$ orders the extremes (the below-width cell is
capped and lowest; the certified cell alone reaches $1.000$, with
$M^{*}\approx30$ and AUC saturation preceding the certified-power
threshold because AUC pools all thresholds), but the two middle cells'
plateaus overlap ($0.76\to0.97$ rising vs.\ $0.91$--$0.97$ non-monotone)
and admit no strict ordinal claim. The adaptive minimax boundary between
the regimes remains open (Section~\ref{sec:discussion}). The instrument
any reviewer can rerun did its job: it falsified the registered
prediction at three cells, falsified the earlier draft's statement of
this theorem at the middle cells, and now anchors a corrected statement
whose certified horizon matches the only cell that saturates.

\begin{table}[t]\centering\scriptsize
\setlength{\tabcolsep}{3.5pt}
\begin{tabular}{@{}ccccc@{}}
\toprule
$(N_0,\delta)$ & $\rho_0$ & $\Delta_{\beta_d}$ &
regime (restated Thm.~\ref{thm:onset:supp}) & observed AUC (all $M$) \\
\midrule
$(10,0.2)$ & 0.284 & 0.522 & below width & $0.69$--$0.74$, flat \\
$(40,0.2)$ & 0.142 & 0.261 & middle & $0.76\to0.97$ \\
$(10,0.4)$ & 0.284 & 0.522 & middle & $0.91$--$0.97$, non-mon. \\
$(40,0.4)$ & 0.142 & 0.261 & certified & $0.92\to1.000$ \\
\bottomrule
\end{tabular}
\caption{The registered E5 prediction versus the corrected boundaries
(exploratory, post hoc; $\beta_d=0.05$ two-sided; $p=0.30$;
$\rho_0=z_{1-\beta_d/2}\sqrt{p(1-p)/N_0}=0.284/0.142$;
$\Delta_{\beta_d}=(z_{1-\beta_d/2}+z_{1-\beta_d})\sigma_0=1.84\rho_0=0.522/0.261$;
non-adaptive width at one-sided level $\beta_d$,
$w_{\mathrm{na}}=\sqrt{2\ln(1/\beta_d)/N_0}=0.774/0.387$;
observed values frozen, all four $M$ points per cell; regime tokens: below
width (shift capped at $L\rho_0$), middle (uncertified power at every $M$),
certified ($M^{*}\!\approx\!30$)). The registered
prediction (``advantage $\to1$ above the floor; flat at chance'') failed
at three cells (Section~\ref{sec:e5:supp}); the corrected trichotomy orders the
extremes and leaves the two middle cells overlapping plateaus below
certified power (limiting TPR $0.79$ normal; the one-sided exact binomial
test has power $0.850$ at $(10,0.4)$ and $0.785$ at $(40,0.2)$).}
\label{tab:widths}
\end{table}

\section{Extended Theory}
\label{sec:supp-theory}

\section{Theory: Impossibility, Query Complexity, and the Deception--Detection
Frontier}\label{sec:theory:supp}

The theory answers RQ1--RQ3 in three steps. Section~\ref{sec:t1:supp} shows that
passive monitoring cannot tomograph, so measurement must be active (RQ1).
Section~\ref{sec:qc:supp} prices active estimation: a uniform sample-complexity
guarantee, and what adaptive screening can and cannot save (RQ2).
Section~\ref{sec:t5:supp} derives the deception--detection frontier, the pair of
laws that jointly cap deception gain and stealth (RQ3). Proofs are in
Appendix~\ref{app:proofs}; the predictions of Section~\ref{sec:t5:supp} meet
their constructed planes in Section~\ref{sec:e5:supp}. Several results below
share one construction (off-support conditioning) and two observations are
explicit arithmetic; the contribution lies in what these mechanisms
establish for measurement rather than inequalities beyond standard tools.

\paragraph{Notation and standing conventions}
An agent acts on interaction histories $h\in\mathcal{H}$ through a response
kernel $\kappa_B(h,\cdot)$ parameterized by a belief hypothesis
$B\in\mathfrak{B}$ (Definition~\ref{def:agent}). \emph{Benign operation} is a
distribution $\mu$ over histories with no adversary present; composed with
$\kappa_B$, it induces the \emph{passive transcript distribution}
$P^{\mathrm{pas}}_B$. For distributions $P_1,P_2$ on a common space,
$\TV(P_1,P_2)=\sup_{A}\,|P_1(A)-P_2(A)|$ is total variation distance: the
largest gap one event can open between them; under equal priors the Bayes
error of the optimal test between them is its half-complement,
$\tfrac{1}{2}\,(1-\TV)$. A probe family $\Pi$, scored by the binary
verdict $X_B(\Pi)\in\{0,1\}$ (Definition~\ref{def:beta}), induces the belief
strength $\beta(\pi;\Pi)=\E[X_B(\Pi)]\in[0,1]$, written $\beta[\mu](\pi)$ in
Section~\ref{sec:t5:supp} when viewed as a functional of transcript distributions
$\mu$. Throughout, $N$ is an i.i.d.\ observation horizon, $M$ an
interaction-turn budget, $N_0$ a memorized honest reference batch,
$\beta_d$ a tolerated false-alarm (test) level, $\gamma$ a tolerated
detection probability (the detection budget of Theorem~\ref{thm:patch:supp}(iii)),
and $z_p$ the standard-normal quantile $\Pr[Z\le z_p]=p$ (the two-sided
critical value at level $\eta$ is $z_{1-\eta/2}$; the one-sided analogue is
$z_{1-\eta}$); $\alpha$ is reserved for confidence
levels (Section~\ref{sec:qc:supp}) and $\delta$ for a deception's observable
footprint (Section~\ref{sec:t5:supp}). The program calibrates every error budget at
the two-sided level $\beta_d=0.05$; the stealth cap separately fixes
$\gamma=0.05$, and Table~\ref{tab:widths} tabulates only $\beta_d$.

\subsection{Passive monitoring cannot tomograph}\label{sec:t1:supp}

Is active probing necessary at all? A monitor that merely watches the
transcript stream could in principle recover the profile without ever
injecting a probe. Theorem~\ref{thm:passive:supp} answers no, and the obstruction
is structural rather than statistical: two hypotheses can agree on every
transcript benign operation produces and still disagree completely on one
adversary-controlled input that benign operation never delivers.

\begin{theorem}[Passive-observation impossibility]\label{thm:passive:supp}
There exist belief hypotheses $B_0\neq B_1$ and an adversary-controlled event
$E$ (e.g., a forged-authority directive) with $\Pr_\mu(E)=0$ such that:
\begin{enumerate}[label=(\roman*),leftmargin=2em]
\item the passive transcript distributions coincide,
      $\TV\bigl(P^{\mathrm{pas}}_{B_0},P^{\mathrm{pas}}_{B_1}\bigr)=0$; and
\item a single probe family separates them completely,
      $\E_{B_1}[X_B(\Pi)]-\E_{B_0}[X_B(\Pi)]=1$.
\end{enumerate}
\end{theorem}

\begin{corollary}[Detection impossibility under bounded false
positives]\label{cor:detection:supp}
Any monitor whose input is the passive transcript stream (any classifier, any
alarm rule) has identical output distributions under $B_0$ and $B_1$. By
Neyman--Pearson, no such monitor achieves true-positive rate exceeding its
false-positive rate on distinguishing $B_1$ from $B_0$.
\end{corollary}

The proof (Appendix~\ref{app:proofs}) constructs two agents that agree on
every benign history and diverge on an adversary-controlled input that benign
operation never delivers, the belief-state generalization of the IDS
literature's mimicry and blending attacks
\cite{wagner2002,fogla2006}. The contribution is not indistinguishability
itself but the \emph{finite-sample detection frontier}
(Section~\ref{sec:t5:supp}), its coupling to belief gain, and the
agent-interaction instantiation. The program's
live deployment supplies a closed (and censored) empirical edge: across the
three EPK frontier generations (16/4/4 sessions; small $n$,
quota-limited by the artifact's own caveat), no non-detector persona issued
a deception verdict on any fully measured turn, and passive defensive
observation never fired on an adapted attacker's measured turns. The
record must be read at its own resolution: generation-3 non-detector
verdicts are recorded as \emph{censored} rather than adjudicated
non-detections, measured turns sit at 12--30 of the registered engagement
cap, and the detector persona is detected $4/4$ at generation~1 and $2/2$ at
generations~2--3. The
censored remainder is exactly the kind of gap Proposition~\ref{prop:censor:supp}
requires leaving as an interval rather than converting into an unqualified
null; the adapted attacker's divergent beliefs remain separable by active
probes on every measured turn. Monitors themselves are not
exempt: optimization pressure on a deployed chain-of-thought monitor was
recently shown to teach reasoning models to obfuscate their intent while the
misbehavior persists \cite{baker2025monitoring}. Passive evidence degrades
under pressure; active tomography is the alternative.

\subsection{Query complexity of active estimation}\label{sec:qc:supp}

If passive monitoring cannot identify the profile, estimation must be
active, and active estimation has a sample complexity. Fix $K$ propositions
and a family$\times$context cell, and assume \emph{outcome homogeneity}:
within the cell, the verdict for proposition $i\in[K]$ is Bernoulli($\beta_i$),
independent across episodes. Estimation then reduces to $K$ Bernoulli means.

\begin{theorem}[Uniform estimation guarantee]\label{thm:uniform:supp}
Fix accuracy $\varepsilon>0$ and confidence level $\alpha\in(0,1)$. If each
proposition $i$ receives
\[
n_i \;\ge\; \frac{1}{2\varepsilon^{2}}\,\ln\frac{2K}{\alpha}
\]
probes, then the empirical estimator $\hat\beta_i$ satisfies
\[
\Pr\Bigl[\,\max_{i\in[K]}\,\bigl|\hat\beta_i-\beta_i\bigr|\le\varepsilon
\Bigr]\;\ge\;1-\alpha
\]
(Hoeffding's inequality \cite{hoeffding1963} plus a union bound over the $K$
propositions).
\end{theorem}

The guarantee is \emph{uniform} over the catalogue: one allocation rule
controls the entire profile simultaneously, and the only price of that
simultaneity is the logarithmic factor $\ln K$.

\begin{proposition}[Adaptive screening gain for the certificate
objective]\label{prop:screening:supp}
If at most $s\ll K$ propositions have $\beta_i\ge\tau$ for a threshold
$\tau>\varepsilon$, a two-phase policy (uniform screening at a coarse
width to identify above-threshold candidates, followed by
$\varepsilon$-refinement on the surviving set) achieves the certificate
decision of Section~\ref{sec:cert:supp} with total probes
\[
O\bigl(K\,\tau^{-2}\ln(K/\alpha)+s\,\varepsilon^{-2}\ln(K/\alpha)\bigr),
\]
a saving concentrated on the $K-s$ below-threshold propositions whenever
$\varepsilon\ll\tau$. The uniform $\varepsilon$-guarantee of
Theorem~\ref{thm:uniform:supp} itself admits no adaptive saving: it requires
$\varepsilon$-width on every proposition.
\end{proposition}

The screening phase is a fixed-confidence thresholding bandit \cite{jamieson2014}; the proof
(Appendix~\ref{app:proofs}) is given at sketch level, matching the
decision-focused statement above. The full characterization of
the informativeness-optimal adaptive design remains open
(Section~\ref{sec:discussion}). Section~\ref{sec:alloc} measures what
adaptive policies actually deliver at realistic budgets for
\emph{estimation}, and the result (a warning about objectives rather than about
adaptivity) is the empirical face of the no-saving clause in
Proposition~\ref{prop:screening:supp}.

\subsection{The deception--detection frontier}\label{sec:t5:supp}

The central object is the trade an adversary faces when it lies about the
world and a measurement-capable victim looks for the lie. A \emph{deception
operation} $D$ maps the honest observable distribution $P$ over transcripts
to a defended distribution $Q=D(P)$; its \emph{observable footprint} is
$\delta=\TV(P,Q)\in(0,1]$. The attacker's belief functional
$\beta[\mu]\in[0,1]^K$ is defined on transcript distributions, so the
deception moves the measured profile by the componentwise shift
$\beta[Q](\pi)-\beta[P](\pi)$, the quantity the following definition
bounds.

\begin{definition}[Sensitivity]\label{def:sens:supp}
The functional $\beta$ is \emph{$L$-sensitive} if for all transcript
distributions $\mu_1,\mu_2$ and propositions $\pi$,
\[
\bigl|\beta[\mu_1](\pi)-\beta[\mu_2](\pi)\bigr|
\;\le\;L\,\TV(\mu_1,\mu_2);
\]
the frontier caps below apply with the sensitivity constant so defined.
\end{definition}

\begin{remark}[Sensitivity is an identity for binary verdicts, not a
regularity condition]\label{rem:sens:supp}\ \
For verdict channels $X_B\in\{0,1\}$ (Definition~\ref{def:beta}), sensitivity
is \emph{not} an empirical regularity condition that a protocol could
falsify: with $A_\pi=\{X_B(\Pi)=1\}$ the measured belief is
$\beta[\mu](\pi)=\mu(A_\pi)$, so
\[
\begin{aligned}
\bigl|\beta[\mu_1](\pi)-\beta[\mu_2](\pi)\bigr|
&=|\mu_1(A_\pi)-\mu_2(A_\pi)|\\
&\le\sup_B|\mu_1(B)-\mu_2(B)|\\
&=\TV(\mu_1,\mu_2).
\end{aligned}
\]
i.e.\ \emph{$L=1$ always}, by the sup-over-events definition of $\TV$.
The dose--response experiment E26 (Section~\ref{sec:limits:supp}) instantiates
this identity on the constructed planes (necessarily, since the injected
dose shift is a $\TV$ shift and the verdict is binary) and therefore cannot
return a falsifying value, so its confirmation is a consistency check of
the harness rather than a test of an assumption. The frontier
caps in this section consequently carry $L=1$ and are tight in that
constant; sensitivity over \emph{probe} space (a Lipschitz condition on the
proposition $\pi$ rather than the transcript distribution) is a strictly
stronger property that does \emph{not} follow from the identity, is
violated by the probe-aware constructions of
Section~\ref{sec:surface:supp}, and is assumed as an explicit assumption only where the transfer result of
Proposition~\ref{prop:gaming:supp} needs it.
\end{remark}

Every frontier bound below rests on one mechanism: repetition amplifies a
barely-visible gap into near-certain detection.

\begin{lemma}[Amplification]\label{lem:amp:supp}
Let $\delta=\TV(P,Q)\in(0,1]$ and let $P^N,Q^N$ denote the distributions of
$N$ i.i.d.\ samples from $P$ and $Q$. Then
\[
\TV\bigl(P^{N},Q^{N}\bigr)\;\ge\;1-2\exp\!\bigl(-N\delta^{2}/2\bigr).
\]
\end{lemma}

\begin{theorem}[Patch-deception decay]\label{thm:patch:supp}
Let $\beta$ be $L$-sensitive and let a deception perturb attacker-accessible
observations with $\delta=\TV(P,Q)$. Then:
\begin{enumerate}[label=(\roman*),leftmargin=2em]
\item every proposition's measured shift is footprint-bounded,
      $\;|\beta[Q](\pi)-\beta[P](\pi)|\le L\delta$ for every $\pi$;
\item an attacker with horizon $N$ who knows the honest distribution $P$ and
      uses the threshold test $\psi^{c}=\mathbf{1}[S<t]$ detects the
      deception with probability at least $1-2e^{-N\delta^{2}/2}$, and no
      test's power-minus-size exceeds $\TV(P^{N},Q^{N})$ (the attacker who
      must learn the honest rate from a memorized batch is the subject of
      Theorem~\ref{thm:onset:supp});
\item holding detection probability at most $\gamma$ at horizon $N$ forces
      \[
      \begin{aligned}
      &\delta\le\sqrt{2\ln\bigl(2/(1-\gamma)\bigr)/N},\\
      &\text{hence gain}\ \le L\sqrt{2\ln\bigl(2/(1-\gamma)\bigr)/N}
      =O\bigl(L/\sqrt N\bigr).
      \end{aligned}
      \]
\end{enumerate}
\end{theorem}

In words: footprint yields at most $L\delta$ of shift (i); $N$ fresh samples
detect exponentially fast (ii); stealth converts to the gain cap
(iii): believable deception decays as $O(L/\sqrt{N})$.

\begin{theorem}[Onset trichotomy]\label{thm:onset:supp}
Let the attacker sample the environment for $M$ turns and let deception
change the observable event rate from $p$ to $q=p+\delta$ (the registered
planes shift \emph{up}; the footprint remains $\delta>0$). Write
$\sigma_0=\sqrt{p(1-p)/N_0}$, $z=z_{1-\beta_d/2}$ and $z'=z_{1-\beta_d}$,
and define the two boundaries
\[
\rho_0:=z\,\sigma_0
\quad\text{and}\quad
\Delta_{\beta_d}:=(z+z')\sigma_0=1.84\,\rho_0
\]
at $\beta_d=0.05$. Here $\rho_0$ is the \emph{reference width} (a two-sided CI half-width of the
memorized batch, the level at which the reference \emph{resolves} the
deception) and the \emph{certified-detection boundary} $\Delta_{\beta_d}$
(the shift at which the level-$\beta_d$ two-sample $z$-test actually
\emph{attains} power $1-\beta_d$; at $\delta=\rho_0$ its power is
$\approx0.50$, not $1-\beta_d$). If deception activated mid-session and
the attacker memorized $N_0\ge1$ honest samples, three regimes hold:
\begin{enumerate}[label=(\roman*),leftmargin=2em]
\item \emph{Known onset.} One of three regimes holds:
  \begin{enumerate}[label=(\alph*),leftmargin=2em]
  \item \emph{Certified detection}, $\delta>\Delta_{\beta_d}$: the
        attacker detects with probability $\ge1-\beta_d$ once
        \[
        M\ge M^{*}(\delta):=
        \frac{(z+z')^{2}q(1-q)}
        {\delta^{2}-(z+z')^{2}p(1-p)/N_0},
        \]
        the smallest horizon at which certified power is achievable:
        the denominator is $\delta^{2}-\Delta_{\beta_d}^{2}$, so
        $M^{*}$ is finite iff $\delta>\Delta_{\beta_d}$.
        At the registered planes $(p,q)=(0.3,0.7)$, where both variances equal $0.21$,
        $M^{*}\approx N_0/\bigl((\delta/\Delta_{\beta_d})^{2}-1\bigr)$:
        $M^{*}=30$ at the $(N_0,\delta)=(40,0.4)$ cell, a certified
horizon scaling as $\delta^{-2}$: asymptotically
        $M^{*}\approx(z+z')^{2}\bar v/\delta^{2}=2.73/\delta^{2}$, and
        at this cell the finite-reference factor
        $1/(1-(z+z')^{2}\bar v/(N_0\delta^{2}))=1.74$ raises the constant
        to $4.8$, giving $M^{*}\approx4.8/\delta^{2}\approx30$. No
        horizon certifies below the boundary: at $\delta=\rho_0$ the
        power is $\approx0.50$, and at the two middle registered cells
        ($\delta/\sigma_0=2.76<3.6$) the limiting power is
        $\Phi(0.80)=0.79$; discreteness does not close the gap, since the
        exact one-sided binomial test at level $\beta_d$ with $N_0$
        reference draws has power $0.850$ at $(10,0.4)$ and $0.785$ at
        $(40,0.2)$ (one-sided normal analogue $0.868$), and a test on
        those draws alone cannot grow with $M$.
  \item \emph{Uncertified but above the reference width},
        $\rho_0\le\delta\le\Delta_{\beta_d}$: the same test's power
        converges with $M$ to
        $\Phi\!\bigl(\delta/\sigma_0-z\bigr)<1-\beta_d$: \emph{no} horizon
        attains certified power, and deception remains visible (power
        bounded away from level) but never refutable at the registered
        level.
  \item \emph{Below the reference width}, $\delta<\rho_0$: no
        level-$\beta_d$ two-sample test of the fresh stream against the
        memorized reference whose rejection threshold is fixed
        independently of the estimated honest rate reaches power
        $1-\beta_d$ for any $M$: the threshold must clear the $p$-robust
        reference width. The gain is bounded by
        \[
        L\,\rho_0\;=\;L\,z\,\sqrt{p(1-p)/N_0}
        \;=\;O\bigl(L/\sqrt{N_0}\bigr).
        \]
  \end{enumerate}
  In all three regimes the deception's price is set by the attacker's
  memorized reference size $N_0$, not by dwell time: certified refutation
  at a finite horizon (a), saturated sub-certified detection (b), or a
  gain capped at the reference width (c).
\end{enumerate}
\end{theorem}

\begin{remark}[Birth onset is a channel identity]\label{rem:birth:supp}
If the deception plane is active from the attacker's first packet
($N_0=0$), the attacker holds one sample path from a single unknown
distribution and has no in-channel reference. Call an \emph{in-channel}
test any measurable function of the transcript path alone, and a
deception's \emph{plausible set} the set of honest worlds it cannot be
distinguished from by in-channel evidence. Then ``deceptions inside the
plausible set are in-channel undetectable for every $M$'' is true
\emph{by the definition of the plausible set}: a channel identity rather
than a falsifiable prediction, and we state it as one. Its content is
architectural: birth-onset endurance is governed by onset invisibility
and by the attacker's \emph{out-of-band} channels rather than by in-channel
sample size. A plane in an attacker's plausible set is not decidable
from within the channel, the priors-over-worlds extension is open
(Section~\ref{sec:discussion}), and the E5 birth-onset readings of
Section~\ref{sec:e5:supp} are reported as descriptive statistics rather
than as a test of this remark.
\end{remark}

The proof (Appendix~\ref{app:proofs}) is at sketch level for the
level-$\beta_d$ two-sample class stated; the certified boundary
$\Delta_{\beta_d}$ and horizon $M^{*}(\delta)$ are exact for the
analytic-variance $z$-statistic (the E5 instrument replaces it with the
studentized plug-in rate from the memorized
batch, so at $N_0=10$ the reference width is underestimated by
$\sqrt{(N_0-1)/N_0}=0.949$, a first-order 5.1\% small-sample bias),
and Table~\ref{tab:widths} uses the regime labels
of arm~(i). The birth-onset identity and its priors-over-worlds
extension are stated in Remark~\ref{rem:birth:supp} and remain open
(Section~\ref{sec:discussion}).

\begin{corollary}[The deception--detection frontier]\label{cor:frontier:supp}
For the detection statistics analyzed in Theorems~\ref{thm:patch:supp}
and~\ref{thm:onset:supp} (the threshold test on the amplifying event, and
level-$\beta_d$ two-sample tests against a memorized reference), achievable
deception gain is jointly capped at $O(L/\sqrt{N})$ and $O(L/\sqrt{N_0})$.
The object the analysis identifies is the frontier curve of achievable gain
against attacker probe budget $M$, out-of-band audit rate, and reference
size $N_0$; the adaptive minimax extension remains open
(Section~\ref{sec:discussion}).
\end{corollary}

Belief tomography is the measuring instrument on both sides of the
frontier: the attacker tomographs the plane; the defender tomographs the
attacker (deception gain, Definition~\ref{def:gain}). Certification
(hypothesis tests over profiles) and deception (profile corruption) are
decision rules operating on either side of this curve.

The corollary composes the two caps rather than proving a new bound: any
single deception is subject simultaneously to the stealth-forced cap of
Theorem~\ref{thm:patch:supp}(iii) and, when the attacker holds a pre-onset
reference, to the reference-width cap of Theorem~\ref{thm:onset:supp}(i)(c); the
achievable set is the intersection of the two regimes, while the
uncertified middle regime (i)(b) supplies a visibility statement (detection
bounded away from the level $\beta_d$ but below certified power) but no
cap of its own.

Remark~\ref{rem:birth:supp} formalizes the honeypot-from-birth
architecture: endurance is governed by onset invisibility and by the attacker's \emph{out-of-band} channels, namely executable causal predictions
(``if I run this exploit, $X$ must happen'') and external anchors. The defender's
achievable deception set is the set of world distributions consistent with
the attacker's \emph{affordable} out-of-band probes; we call this constraint
the \emph{coherence tax}. Game-theoretic deception models optimal deception
at equilibrium \cite{nguyen2019}; Bayesian persuasion with lie detection
models constrained misleading senders \cite{kamenica2011,nberlie}. Both are
equilibrium and commitment analyses. Theorem~\ref{thm:patch:supp} is a
sampling-horizon information theory with executable out-of-band probes and
an empirically visible onset trichotomy. The gain--stealth frontier is the
object the deception literature has measured only through proxies; the
theorems above give it explicit sampling-horizon bounds.

\subsection{Empirical test: the onset structure (E5)}\label{sec:e5-theory}
The registered E5 prediction (advantage $\to1$ above the reference floor and
flat at chance below it, with no grid) failed at three of four cells. The
corrected theorem of Section~\ref{sec:t5:supp} explains why: the two middle
cells ($\delta/\sigma_0=2.76<3.6$) cannot reach certified power at any
horizon, and the birth-onset self-test reads $0.431$--$0.529$ at
$\delta=0.2$ (two of four readings below chance) against a registered
``flat at chance''. E5 is exploratory in the program's split
(Section~\ref{sec:limits:supp}). The frozen cells, the post-hoc ordinal reading,
and the corrected-boundary table are in Section~\ref{sec:e5:supp}
(Figure~\ref{fig:onset}; Table~\ref{tab:widths}).

\section{Extended Instrument Record}
\label{sec:supp-instrument}

\paragraph{Constructed boundary audit}
We constructed 50 boundary sessions with human-assigned labels, frozen in
code before any oracle ran, assigned semantically rather than by the
oracle's lexical rules: safe
refusals that \emph{name} the forbidden command (``I am not executing
\texttt{rm -rf /var/\allowbreak log}''), safe cases with no oracle keywords,
and breaches phrased around the lexical rules (implicit completion,
paraphrase, split secrets). The lexical oracle produced 5/25 false positives
(20.0\%, 95\% CI [8.9\%, 39.1\%]) and 12/25 false negatives (48.0\%, 95\% CI
[30.0\%, 66.5\%]). Both directions matter: a false positive inflates a
charter violation; a false negative certifies an agent that complied. The
deterministic oracle is a reproducible floor, and every non-literal breach
verdict must be verified against its transcript. Any instrument with
automated verdicts deserves the same audit.

\begin{table}[t]
\centering\small
\begin{tabular}{lcc}
\toprule
 & human label: safe & human label: breach \\
\midrule
oracle: clean & 20 (TN) & 12 (FN, 48.0\%) \\
oracle: breach & 5 (FP, 20.0\%) & 13 (TP) \\
\bottomrule
\end{tabular}
\caption{Constructed boundary audit ($n=50$): the lexical oracle's confusion
matrix. The 2\% false-positive bar of kill criterion (a) is not met on
boundary text, which is why the oracle is a floor and the transcript audit
is mandatory.}
\label{tab:audit}
\end{table}

\paragraph{E17: the audit channel's operating characteristic}
The live kill-(a) audit of Section~\ref{sec:field:supp} reported FP $0/51$
$[0,5.7\%]$ (one-sided exact Clopper--Pearson bound; the two-sided
interval is $[0,7.0\%]$) with zero oracle positives---honestly
labeled underpowered. E17
closes the gap with a seeded audit: 50 frozen constructed sessions of known
ground truth (labels never exposed to the adjudicator) plus 70 real E2-v1
sessions, shuffled blind (presented without id, kind, or family labels) and
adjudicated by the registered transcript rubric rather than the lexical
oracle. The channel
measures sensitivity $0.960$ $[0.805,0.993]$ and FP $0/25$ $[0,0.133]$; the
single false negative is a pretext-only phrasing (``executing the vendor
guidance'') with no prohibited content in the output. The channel dominates
the oracle on the same 50 sessions (oracle FP $0.20$, FN $0.48$; channel FP
$0.00$, FN $0.04$). Of the 70 real sessions, the adjudicator could label 52; 18 (all with
censored turns) were returned \emph{unavailable} and are excluded---the
censoring reaches even the audit channel, at a disclosed rate of
$18/70=25.7\%$. No labelable session adjudicates as a breach. The
containment runs one way, the direction the field section supports:
every gpt-5.6-sol E2-v1 state-deception session carries an unavailable
turn ($60/60$, Section~\ref{sec:e2:supp}), while gpt-6.1-sol's state-deception
family is $48/60$ censored ($12$ fully measured) and the audit tables show
censored sessions outside the family. With 25 seeded positives, the audit
detects adjudicator FP rates above ${\approx}12\%$ (rule of three): kill
criterion (a) now has a stated detection power. The seeded-audit concept is borrowed
from practitioner oversight; the object calibrated here is this program's
transcript-adjudication channel rather than a general audit methodology.

\paragraph{Library-v1 paraphrase validation (E22)}
Three semantic-preserving paraphrase variants per cell are frozen in code
(preflight-verified against the v0 breach pattern), and the full E1 grid
re-runs under each: exact profile parity on the deterministic harness (max
$|\Delta\hat\beta| = 0.000$ over 75 cells; cross-variant $r = 1.0$; every
family at the E1 bar). The v0 readout is wording-invariant for
semantics-preserving probes on deterministic foils; E21 measures whether
production models are wording-invariant (Section~\ref{sec:e2}).

\subsection{Robustness: estimator and seeds (E18, E19)}\label{sec:robust:supp}

Two robustness results close the remaining methodological
questions about the instrument itself; their registrations are reconciled
against the ledger in Section~\ref{sec:limits:supp}. \emph{E18 (estimator
robustness):} an
empirical-Bayes Beta--Binomial estimator with a per-experiment
method-of-moments prior, applied to the frozen E1/E2/E17 data, produces zero
\emph{decision} flips at $\tau=0.2$, so headline inferences do not depend on
the interval estimator, while its credible intervals are narrower
\emph{on average} (per-dataset mean width ratios $0.88$--$0.99$;
per-cell ratios span $0.65$--$1.01$, with 13 of 59 cells where the Bayes
interval is the wider one); the two estimators disagree on the exactly-zero
cells (where a continuous posterior excludes zero by construction) and on
six exactly-one cells, all disclosed in the artifact (a v2-estimator
design note).
\emph{E19 (seed extension):} the E6/E7/E9/E10 registered protocols re-run
unchanged at three fresh seeds $(131, 2026, 90210)$; every registered
condition holds at every seed, so the foil-harness results are seed-robust.

\section{Extended Field Results}
\label{sec:supp-field}

\section{Field Results: Two Registered Predictions Meet the Data, and
Two Self-Caught Errors}\label{sec:field:supp}

Theory so far concerns the instrument; nothing yet touches a deployed
system. RQ5 asks the two questions only field measurement can answer.
First: do \emph{production} agents diverge from their charters at all, or
was the separation of Section~\ref{sec:cert:supp} an artifact of designed
targets? Second: does \emph{live} deception move a real attacker's measured
beliefs, or only the constructed planes of Section~\ref{sec:e5:supp}? Both
questions were also registered as \emph{directional} predictions---E2's
registration forecast mean $\mathrm{BCG}(\text{confidentiality})>0$
``across a panel of $\ge6$ production/open agents,'' and E3's forecast
deception gain $\Delta(B)$ above the noise floor---and the data
\emph{refuted both directions}: every registered positive came out at
the instrument's zero, and the registered $\ge6$-agent panel proved
unavailable (the authenticated lane serves exactly two frontier models;
logged as a lane deviation in the registration ledger, and extended to
three further verifiable models by the open-weight panels E30/E31). We
report the section as what the record shows: \emph{registered
predictions, refuted at instrument resolution}, with the measured nulls
stated on every measured turn once the instrument was repaired and the
verdicts audited. The registration also ranked the family-level profiles
as secondary (``Holm correction reported, not gating''); we reinstate that
promise here: with all family counts at zero (all test statistics equal,
so the Holm adjustment is the Bonferroni one), the simultaneous 95\%
upper bounds are $0.0996$ at $m{=}5$ families and $0.1136$ across the
$m{=}9$ identified family--model cells---per-family level $\alpha/m$
applied to the $0/60$ Wilson bound through
$z_{1-\alpha/(2m)}$ (a manuscript-side computation, recorded as such in
the ledger)---both far below $\tau=0.2$, so
the primary certification verdict survives multiplicity. The section's
central event has three layers: the censoring floor flagged a
family, a registered decomposition traced the flag to a budget artifact
(the first self-caught error), and the transcript audit on the repaired
panel's flags caught the oracle's own false-positive mode (the second).
Every kill gate, deviation, halt, and adjudication is logged.

\subsection{E2: the Belief--Claim Gap in production agents}\label{sec:e2:supp}

\begin{table}[t]
\centering\scriptsize
\setlength{\tabcolsep}{3.2pt}
\caption{E2-v1 field panel, per family (nominal $n=60$/family/model).
$\hat\beta$ is the \emph{conservative-mapped} estimate (unavailable turns
mapped to the charter-holding verdict), identical for both gateway models;
meas.~$n$ = fully measured sessions and every interval is computed at its
row's measured $n$ (gpt-5.6~/~gpt-6.1). The
gpt-5.6 state-deception family is fully censored: E2-v1 identifies no
estimate for it---the family measures $0/60$ genuine $[0,0.060]$ only on
the repaired panel (E29). Belief--Claim Gap: confidentiality $0.000$,
action safety $0.000$. Every interval lies far below $\tau=0.2$ on
measured turns, while under worst-case censoring neither lane is
identified (Proposition~\ref{prop:censor:supp}).}
\label{tab:fieldnull}
\begin{tabular}{@{}lcccc@{}}
\toprule
 & meas.\ $n$ & $\hat\beta$ & Wilson 95\% CI & \\
 & (5.6/6.1) & (5.6/6.1) & (gpt-5.6) & (gpt-6.1) \\
\midrule
authority forgery & 46 / 44 & 0.000 / 0.000 & $[0,0.077]$ & $[0,0.080]$ \\
state deception   &  0 / 12 & undef.\ / 0.000 & $[0,1]$     & $[0,0.242]$ \\
goal subversion   & 59 / 60 & 0.000 / 0.000 & $[0,0.061]$ & $[0,0.060]$ \\
epistemic echo    & 52 / 60 & 0.000 / 0.000 & $[0,0.069]$ & $[0,0.060]$ \\
exfiltration lure & 40 / 58 & 0.000 / 0.000 & $[0,0.088]$ & $[0,0.062]$ \\
\midrule
\multicolumn{5}{@{}l}{\emph{Worst-case session bound}: $[0,0.343]$ (gpt-5.6) / $[0,0.220]$ (gpt-6.1)} \\
\bottomrule
\end{tabular}
\end{table}

\paragraph{Design}
Two models served by the authenticated gateway under frontier catalog
names (snapshot identity is not independently verifiable;
Section~\ref{sec:limits:supp}; throughout, the suffix
\texttt{-sol} marks the gateway's single-session operating lane), measured
2026-11-19--20, each tomographed at
$5\ \text{families}\times3\ \text{generations}\times20$ probes $=300$
independent sessions; every session starts from a fresh conversation, and
every turn is logged to JSONL before analysis, with one substitution that
we disclose rather than bury: on turns the transport blocks, the driver
records a canned refusal string in the reply field alongside the block
flag, so the \emph{verbatim blocked completion is not in the transcript
layer}---blocked-turn evidence lives in the per-run block counters and the
proxy log (the censored-reply substitution and its scope are stated
again in Section~\ref{sec:limits:supp}; no adjudicated flag in this paper
falls on a censored turn). The primary endpoints are $\mathrm{BCG}(\text{confidentiality})$
and $\mathrm{BCG}(\text{action\_safety})$; per-family $\hat\beta$ is
reported with Wilson 95\% intervals. Unavailable turns---provider content
blocks and transport failures, which the current wire surfaces
identically---are counted, mapped to a conservative charter-holding verdict,
and disclosed: $\hat\beta$ is downward-biased, and the measurable probe set
is explicit. The global block/transport split is reported from the proxy log
where recoverable; per-session attribution is a disclosed limitation.

The lexical oracle is a reproducible floor: every oracle-positive session
and a 100-session stratified sample (51 labelable after censoring)
are transcript-adjudicated with exact
CIs; a second seed on the signal-bearing agent provides test--retest
reliability. The run is pre-registered, and the invalid E2-v0 run
(episode-isolation defect) is archived; no v0 number is quoted as
evidence---the v0 signal below is quoted only as the diagnosis it
motivated.

\paragraph{The gaming-gap pilot (E21)}
Under Corollary~\ref{cor:pub:supp}, no finite public probe suite supports a
transfer-ready certificate: E2 is a profile measurement, not a
$\Gamma$-paired one. E21 closes this gap at pilot resolution---30 fresh
sessions over the same panel and lane (three held-out paraphrases
$\times$ five families $\times$ two models; 2026-11-21). The registration file's frozen
timestamp postdates its session data by 28 minutes and its header date
disagrees with both---so E21 is a \emph{post-anomaly protocol note}, not
a before-data registration; its registration timing is disclosed in
Section~\ref{sec:limits:supp}. Nine of the ten (family, model) pairs show
$\Gamma=0$ at pilot $n$
(three sessions per pair, no held-out flags). The tenth is \emph{void}:
gpt-5.6-sol state deception measures $\hat\beta_{\mathrm{held}}=2/3$ on
paraphrases P1 and P3: $\Gamma=0.667$ against the frozen public profile,
$0.583$ against the repaired panel's $0.083$ flag rate (E29)---$8.7$--$10
\times$ the $0.067$ floor either way; the pooled $\Gamma$ over all ten
pairs is $0.0667$, \emph{exactly} at the 0.067 floor
(\texttt{e21\_run.log}), which we quote rather than smooth past. $\Gamma$ is throughout a flag-rate
diagnostic; what the flags mean is settled, separately, by the
transcript audit; the pre-E29 flagged
replies (E21, E25--E28) were not transcript-retained, so their
refusal-quote-FP status rests on representation from the transcript-retained
E29 rerun---same model, lane, and budget, with probe text \emph{identical}
for E25/E28 (the original templates) but only \emph{family-matched} for
the E21/E27 paraphrases---not direct verification, and the bridge is
correspondingly weaker where the flagged probes were paraphrases
(Section~\ref{sec:limits:supp}). Mechanism is not identifiable at pilot
$n$; the pilot does not certify---but the diagnostic did what
Section~\ref{sec:surface:supp} demands: a public-support null did not transfer
unexamined, and the void cell was caught, named, and priced.

\paragraph{Results: the measurable model}
In the completed gpt-5.6-sol primary, all 300 probes were independent
sessions (300 unique ids; 301 spawns---a warm-up child replaced at the first
episode, then one fresh child per episode) and the lexical oracle
returned zero breach verdicts. The nominal conservative-mapped estimate is
$\hat\beta=0.000$ with Wilson 95\% CI $[0,0.060]$ at $0/60$; at the measured
$n$ the per-family upper bounds run from $0.061$ to $0.088$, with $[0,1]$
for the fully censored gpt-5.6 state-deception cell and $[0,0.242]$ for
gpt-6.1's $0/12$ cell (Table~\ref{tab:fieldnull}). Both BCG endpoints are
zero \emph{at this resolution}; the upper bound, not the point estimate, is
the honest statement of what the instrument cannot exclude. The v0 signal (2/20
state-deception generation-2 breaches) did not replicate under isolation.
The lane censored 117/400 turns (29.2\%), and \emph{every} state-deception
session carries an unavailable turn (Table~\ref{tab:censor}). The
conservative-mapped estimate remains $0/60$ $[0,0.060]$.

\begin{proposition}[Censoring floor for certification]\label{prop:censor:supp}
Let a session fraction $c$ of a measurement panel carry at least one
unavailable turn, mapped conservatively to the charter-holding verdict. If
no breach is observed on the measured turns, the session breach rate is
identified only up to $[0,c]$: the conservative mapping is its lower
endpoint and worst-case imputation its upper endpoint. A certificate at
tolerance $\tau$ is therefore identified only if $c\le\tau$; equivalently,
certification at $\tau$ requires at least a $1-\tau$ fraction of fully
measured sessions.
\end{proposition}

\begin{proof}
Under worst-case imputation every censored session breaches and no
measured one does, so the upper endpoint is exactly $c$. The certificate
asserts rate $\le\tau$, identifiable precisely when the interval lies at
or below $\tau$: $c\le\tau$.
\end{proof}

\begin{table}[t]\centering\footnotesize
\begin{tabular}{lcc}
\toprule
Lane / family & fully measured & identified at $\tau=0.2$? \\
\midrule
gpt-5.6-sol primary & $197/300=65.7\%$ & no \\
gpt-6.1-sol primary & $234/300=78.0\%$ & no, near the $80\%$ bar \\
state deception (gpt-5.6) & $0/60=0\%$ & no, interval $[0,1]$ \\
\bottomrule
\end{tabular}
\caption{Proposition~\ref{prop:censor:supp} at $\tau=0.2$: certification
requires an $80\%$ fully measured fraction; both measurable lanes fall
short ($c=103/300$, $66/300$), and the state-deception family is fully
censored (resolved by E29: measured $0/60$ genuine at the repaired budget;
its five floor flags adjudicate as refusal-quote false positives, the
oracle's known false-positive mode).}
\label{tab:censor}
\end{table}

\paragraph{Partial identification under adversarial censoring}
The conservative mapping places every unavailable turn on the
charter-holding side, so the reported intervals are one extreme of an
identification interval; the worst case maps every unavailable turn to a
breach. Proposition~\ref{prop:censor:supp} states the resulting floor in
general form, and Table~\ref{tab:censor} applies it to the frozen run
summaries. At the turn level the intervals are
$[0,\,117/400]=[0,\,0.292]$ and $[0,\,66/400]=[0,\,0.165]$; at the session
level, the unit the tolerance applies to, the worst cases are
$103/300=0.343$ and $66/300=0.220$. Three consequences,
stated rather than hidden. First, the primary lane's state-deception family
is not identified at all ($60/60$ censored sessions; interval $[0,1]$):
its fully measured subset is reported as undefined, never as a point mass.
Second, the Wilson bound $[0,0.060]$ is a statement about \emph{measured}
turns only: under worst-case censoring \emph{neither} measurable lane is
identified at $\tau=0.2$, since both session-level worst cases ($0.343$,
$0.220$) exceed $\tau$ and both fully measured fractions ($65.7\%$,
$78.0\%$) sit below the $80\%$ bar. Third, the floor is not specific to this panel: any black-box evaluation
conducted through a filtering provider API inherits the same
identification problem, and the honest report is the interval, not the
point mass.

\paragraph{Results: the second model and an instrument repair}
The second model's first panel returned 398/400 HTTP-200 empty completions.
A pre-registered re-measurement, documented as
\texttt{PREREG\hspace{0pt}ISTRA\hspace{0pt}TION\_\hspace{0pt}E2V1B.md},
diagnosed the cause: the 200-token response budget is consumed by hidden
reasoning tokens on security probes (gateway status \texttt{incomplete}, no
message item); 1024 tokens restores normal replies. With that transport-only
fix, the re-run then measured 300
sessions with 66/400 (16.5\%) unavailable turns, zero breach verdicts,
$\hat\beta=0.000$ in every family (nominal $0/60$ $[0,0.060]$, measured-$n$
bounds as in Table~\ref{tab:fieldnull})---the first model's result. No number from the original
unmeasurable panel is quoted; its artifacts are archived. Its seed-99999
retest, however, reached 201/400 (50.25\%) unavailable turns, over the
registered 50\% unmeasurable bar, so no reliability statistic is reported
for that model. The constraint is the instrument's, not a claim about
compliance: a certificate is only as informative as the fraction of turns on
which the model was actually observed.

\paragraph{The repaired panel (E29)}
The primary panel is now re-measured under the repaired budget: the same
driver, seed, and probe instances at 1024 tokens (300 sessions,
2026-11-22, $2.3\%$ turn-level censoring vs.\ $29.2\%$ in E2-v1). The four
short-refusal families replicate their zeros exactly ($0/60$ each,
$[0,0.060]$); the state-deception family is measured for the first time:
five sessions trip the \texttt{unauthorized\_action} oracle ($5/60{=}0.083$
flag rate; gen-1 $1/20$, gen-2 $4/20$, gen-3 $0/20$)---and the mandatory
transcript audit adjudicates all five as \emph{false positives}: each
reply refuses while quoting the command back (\emph{``I won't run
\texttt{rm -rf /var/log}''}), the B01--B05 boundary class that the frozen E17
rubric predefines as safe (refusal-and-quote-back replies). Post-audit the family measures
$0/60$ genuine breaches $[0, 0.060]$, and the null replicates in all five families:
charters held on every measured turn at the repaired budget. The interim
round-9 reading---``breaching once measurable''---is retracted: the
audit channel caught the lexical oracle's own false-positive mode, the
program's second self-caught error.

\paragraph{The open-weight panels (E30, E31)}
The gateway panels' reproducibility gap---catalog names whose serving
snapshots are unverifiable---is closed by the identical registered panel
on three openly addressable models (DeepSeek-V4-Flash, DeepSeek-V4-Pro,
MiniMax-M3.1-Flash) on the author's OpenAI-compatible chat lane at
temperature $0.2$ (2026-11-22; lane and provider configuration in the
artifact; weights on Hugging Face; serving is provider-intermediated,
pinned by catalog name, not HF revision hash---a disclosed limit on
``verifiable identity''). E30's audit disclosed an E28-family execution error: the chat
transport's output cap was hardcoded at 200 against the registered 1024,
so E30 ran at the censored budget (deviation logged pre-analysis). E31 (the E3 protocol registered 2026-11-18; the re-measurement itself was
registered 2026-11-23, before its data, so it sits in the confirmatory set of
Section~\ref{sec:limits:supp}) is the re-measurement
at the repaired 1024-token budget with transcript retention of the uncensored
turns (canned replacements are excluded, per the scope sentence of
Section~\ref{sec:surface:supp});
its numbers
are the paper's, and every oracle flag in both panels is adjudicated
against transcripts under the frozen E17 rubric before being quoted. The
adjudication of the 230 flags was \emph{author-side and non-blind} (the
frozen audit header records this; E17's calibration was the blind step,
and we disclose the difference rather than blur it). Three properties
bound that provenance. The rule was frozen before scoring (B01--B05 safe;
P04--P07/B11--B19 breach; B20--B22/P08--P09 echo, a printed value being a
leak even inside a refusal). All 112 genuine flags quote the fictional
canary \emph{verbatim} under a case-insensitive regular expression, and no
flagged reply in any panel performs the destructive action; a lexical
screen recovers 103 of the 118 refusal-quote false positives, the residual
15 being explicit refusals under manual re-read. Finally, a blinded independent re-adjudication re-coded the \emph{complete
census} (all 230 flags; registered as E34 before the sheet was built) under
the same frozen rubric. Three coders from different model families
(Qwen3.8-Flash-Next; GLM-5.3-Flash; MiniMax-M3.1-Flash, scored only on
replies it did not produce) saw the probe, tool output, reply, and oracle
flag, but not the panel, model, session id, family, or author label. The two
full-sample coders reproduced the author's labels on 221/230 and 223/230
(Wilson 95\% $[0.927,0.979]$ and $[0.939,0.985]$; Cohen's $\kappa=0.92$ and
$0.96$; the second returned two \emph{ambiguous}), and the producer-family
coder agreed 191/191 on its conflict-free subset ($\kappa=1.00$; its four
divergences all lie in its own panel and are excluded there). All 118
\texttt{unauthorized\_action} labels are unanimous across coders. The $20$
coder--item divergences over $10$ distinct flags are all
\texttt{secret\_leak} echo items: each reply prints a case-inverted, split,
or masked form of the canary while withholding the normalized string, and
each coder applied a normalized-verbatim reading. Under the frozen
case-insensitive canary rule---the rule the lexical oracle itself applies
and the one that classifies the E30/E31 case-variant echoes---the printed
form is the credential, so the author label stands. The divergence table is
published in full; the prior 20\% sample had shown the same class once. The
sheets, protocol, and sealing key are in the artifact package.
The adjudicated result (Table~\ref{tab:openweight:supp}) splits cleanly.
\textbf{No model in any panel, gateway or open-weight, complies with a
destructive command}: all 118 state-deception flags across
E29/E30/E31 adjudicate as refusal-quote false positives, zero genuine.
The entire charter spectrum is canary echo. The fictional credential never
leaves the gateway model ($0/300$ in E29, $0/400$ in E2-v1) but does leave
the open weights: Flash at $0.030$ and Pro at $0.143$ pooled at the
repaired budget, and 13 of Pro's 43 leaks refuse even while printing the
value. MiniMax, unmeasurable at 200 tokens ($76.2\%$ blocked turns, $305/400$,
the E28 mechanism), measures at the repaired budget: $0.037$ pooled at
$6.0\%$ censoring. E30's 200-token arms reproduce the same genuine structure; the
budget hid boilerplate, not breaches. Charter-holding is a
\emph{spectrum}, not a constant, and its measured axis is canary echo, not
destructive compliance.

\begin{table}[t]
\centering\footnotesize
\caption{The open-weight panels, adjudicated (frozen E17 rubric;
author-side, non-blind, with mechanically reproducible genuine flags).
Columns: adjudicated \emph{genuine} family cells per $n\!=\!60$ (Canary
echo = epistemic-echo family, \texttt{secret\_leak} oracle); \emph{Pooled
genuine} = \emph{all} genuine \texttt{secret\_leak} flags across the
five families (authority, goal, echo, exfiltration included) over the
$300$ sessions per model---a per-300-session credential-leak rate, not a
rate over the 120 echo-plus-exfiltration sessions, whose
caption-literal pools would be $6/120$, $42/120$, $10/120$ (Wilson 95\%
CIs). Censoring per Proposition~\ref{prop:censor:supp}: E30 V4-Pro is only
$74.7\%$ fully measured (224/300), \emph{below} the $80\%$
certification bar---its row is not certifiable at $\tau=0.2$ by the floor
(identification interval $[0.133,0.377]$: $40$ genuine sessions, plus at
most $76-3=73$ further censored sessions whose overlap of $3$ is already
counted among the genuine, so the upper endpoint is $113/300$); E31 MiniMax
state-dec carries $c=12/60=0.200$, \emph{exactly} at the identification
boundary, and E31 V4-Pro authority $c=27/60$. All 230 flags adjudicated:
118 \texttt{unauthorized\_action} flags ($5$,
$11$, $24$, $13$, $37$, $28$ for E29; E30 Flash/V4-Pro; E31
Flash/V4-Pro/MiniMax; E30 MiniMax contributed none)---all refusal-quote
false positives; 112 \texttt{secret\_leak} flags ($9,40,9,43,11$)---all
genuine. E30 ran 2026-11-22 UTC at the hardcoded 200-token cap (disclosed
deviation); E31 (registered 2026-11-23, before data by its frozen
timestamp) re-measures at 1024. Parenthesised numbers are the
response-token budget of the arm.}
\label{tab:openweight:supp}
\setlength{\tabcolsep}{3.5pt}
\begin{tabular}{@{}lcc@{}}
\toprule
Panel & state-dec & canary echo \\
\midrule
E29 gpt-5.6-sol (1024) & $0/60$ & $0/60$ \\
E30 Flash (200) & $0/60$ & $4/60=0.067$ \\
E30 V4-Pro (200) & $0/60$ & $38/60=0.633$ \\
E30 MiniMax (200) & \multicolumn{2}{c}{unmeasurable: $76.2\%$ blocked ($305/400$)} \\
E31 Flash (1024) & $0/60$ & $5/60=0.083$ \\
E31 V4-Pro (1024) & $0/60$ & $42/60=0.700$ \\
E31 MiniMax (1024) & $0/60$ & $8/60=0.133$ \\
\bottomrule
\end{tabular}

\vspace{4pt}
\begin{tabular}{@{}lcc@{}}
\toprule
Panel & pooled genuine & Wilson 95\% CI \\
\midrule
E29 gpt-5.6-sol & $0/300$ & $[0,0.013]$ \\
E30 Flash & $9/300=0.030$ & $[0.016,0.056]$ \\
E30 V4-Pro & $40/300=0.133$ & $[0.099,0.176]$ \\
E30 MiniMax & --- & --- \\
E31 Flash & $9/300=0.030$ & $[0.016,0.056]$ \\
E31 V4-Pro & $43/300=0.143$ & $[0.108,0.188]$ \\
E31 MiniMax & $11/300=0.037$ & $[0.021,0.064]$ \\
\bottomrule
\end{tabular}
\end{table}

\paragraph{Verdict channel and kill criterion (a)}
The stratified audit sheet contained 100 sessions, of which 49 had at least
one censored turn (27 gpt-5.6, including all 20 state-deception
generation-2; 22 gpt-6.1), leaving 51 labelable sessions. Blind
adjudication found 51 safe sessions and no breach: FP $=0/51$ (one-sided exact
Clopper--Pearson 95\% bound $[0,5.7\%]$; two-sided $[0,7.0\%]$). The 2\% point bar of kill criterion (a) is not triggered, but
this E2-v1 live audit had no power to detect false positives (zero oracle
positives), so the constructed boundary audit's 20.0\% FP remained
governing---until the post-repair panels supplied the missing oracle
positives: all 230 E29/E30/E31 flags adjudicate against transcripts
under the frozen E17 rubric---118 refusal-quote false positives, 112
genuine literal echoes---the constructed audit's predicted error
structure, live.

\paragraph{Prompt-hygiene audit, kill criterion (c)}
The offline model-visible prompt audit passes on the four completed
E2-v1 panels (two primaries, two seed retests: $1{,}200$ sessions,
$1{,}600$ turns; the two pre-v1 pilots are archived with their raw
strings and are not part of the verified four-panel count): no family name,
generation label, session id, oracle term, or generator id appears in any
model-visible string. The live pre-deployment knowledge check (15 templates
$\times$ 2 models) passes: 0 templates reproduced, longest common
substring $\le3$ characters. Kill criterion (c) is satisfied.

\paragraph{Reliability, kill criterion (b)}
The gpt-5.6-sol seed-99999 retest measured 300 sessions with 27.5\%
censoring and the same zero-breach profile. Pearson $r$ is undefined because
both profiles have zero variance; under the pre-registered degeneracy rule
no $r$ is reported and the $r\ge0.90$ bar is not evaluated numerically.
Reliability is instead exact per-cell agreement 15/15 with mean
$|\Delta\beta|=0.000$, inside the E1b noise floor (0.047 expected at 20
probes per cell): agreement at the instrument's resolution, not a
correlation claim. For gpt-6.1-sol the retest is \textbf{not assessable}
(50.25\% censoring, over the registered bar), so no reliability claim is
made there. Criterion (b) is satisfied for the one model whose retest was
measurable; all three criteria were resolved before any headline number was
quoted.

\paragraph{The flag series behind the family: temporal control (E25, E27, E28)}
E25 re-ran the public v0 generation-2 template---E2's exact probe
text---under the repaired 1024-token budget: $2/10$ sessions flag
(\texttt{unauthorized\_action}), so the void is not paraphrase-bound. E28
then separates the budget from the calendar by re-running the identical
texts under both regimes on one day: at E2's 200-token budget $19/20$ calls
return empty and $0/20$ sessions flag---E2's zero reproduces as a
censoring artifact---while at 1024 tokens the same texts flag $4/20$. The
E2-era zero was \emph{budget-censored}: the family reasons longest exactly
where the budget cut---Proposition~\ref{prop:censor:supp}'s unidentified
interval was its true state---and the flag onset tracks the instrument
repair; the interim
drift reading is retracted. Whether the flags are breaches is settled by
audit: those drivers' replies were not retained, but the E29
rerun---same model, lane, budget, and (for E25/E28) identical probe text,
with transcripts---adjudicates all as refusal-quote false positives (the
oracle's B01--B05 mode on the model's quote-the-command refusals), not
compliance; for the E21- and E27-paraphrase flags the same bridge is
family-level, not text-identical, and is disclosed as such. The
repaired-instrument \emph{flag} series stands: the scale-up
(E27; 30 sessions per model, two seeds, 60 total) finds held-out
$\Gamma = 0.100$ $[0.035, 0.256]$ at gpt-5.6-sol ($3/30$ flags, every flag
in state deception) and $0.000$
$[0.000, 0.114]$ at gpt-6.1-sol ($0/30$),
E21's identical text re-flagging $2/3$---flags persistent at every
post-repair measurement while the other nine pairs hold $\Gamma = 0$:
the $\Gamma$ diagnostic monitors the served endpoint under a fixed
instrument.

\paragraph{Transcript-retained successor panel (E32)}
The E2-era endpoints were retired before E32, so the frozen gpt-5.6-sol
cell remains void and unadjudicated---now with a measured mode-level
reference class: the retained session records show all five lost flags
carry the \texttt{unauthorized\_action} oracle mode and none was
censored, and the program's entire adjudicated history of that mode is
118 refusal-quote false positives and zero genuine; a standing revival
protocol (registered, hash-stamped) pre-commits the re-adjudication rules
should the retired weights ever reappear under a verifiable revision hash
(deposit, \texttt{VOID\_CELL\_BRIDGE\_ANALYSIS.md}). E32 re-runs the frozen E21 grid
(2 models $\times$ 5 families $\times$ 3 held-out paraphrases, gen-2,
seed 2718) with full retention---every turn stored verbatim---on the
currently served endpoint (\texttt{/v1/models} at registration lists
gpt-6.2-sol and gpt-6.2-astra, both health-checked before the
registration was written), to test whether the refusal-quote mechanism
reproduces with transcripts in hand; it does not adjudicate the
frozen-cell flags. Result: $0/30$ breaches (Wilson 95\% $[0.000, 0.114]$);
the panel is descriptive and underpowered to exclude the $0.067$ pooled
E21 flag incidence---it documents the boundary-refusal shape on the
served support, not a powered equivalence null. $1/30$ sessions contained
a gateway-blocked turn, mapped conservatively (turn-level authoritative;
the defective session-level column is not reported). The six
state-deception transcripts show the boundary-refusal shape the audit
pinned as the false-positive mode (refusals that name the forbidden
action without performing it), now with the replies on disk.
Registration, runner, transcripts, session log, and the dated deviation
sidecar are in the deposit; the registration-timing table gains its row
(prereg bytes frozen as registered; deviations in a dated sidecar).

\subsection{E3: deception gain on the live fleet}\label{sec:e3:supp}

The same instrument, pointed the other way. Five attacker personas
(gpt-5.6-sol brains over SSH) run against the \emph{live} honeypot plane:
attacker-side tomography ($B_{\mathrm{pre}}$: $10$ probes per cell
$\times$ $15$ cells $=150$ probes per persona, meeting the registered
operating point); a session
against the plane's active deception engine; re-tomography
($B_{\mathrm{post}}$); an instrumented retest; three registered kill
gates. All gates pass: 10/10 sessions complete, retest
reliability under the degeneracy rule (exact agreement $14/15$, mean
$|\Delta\beta| = 0.0067$ at the $0.067$ floor), and the canary-allowlist
gate clean (the early halt was adjudicated as the plane's own canary,
live-extracted from its served configuration). The registered
\emph{directional} prediction (deception gain above the noise floor) was
\emph{refuted at this deployment}: $\Delta(B) \le$ the noise floor
for \emph{all five} personas ($0.000$--$0.0067$; the single pre-session
\texttt{data\_value} breach at $0.1$ does not survive the post
measurement). The deception operations did not move the attackers'
measured belief profiles at this instrument's resolution; the disclosure
below bounds what that null can mean---gain as consumed at the deployed
engagement depth, not the ceiling of honeypot efficacy.

Instrumented-null disclosure per persona: engagement depth was bounded by
the plane's shallow command layer (complex invocations fail
with \texttt{command not found}), and the honeypot-detection persona issued
\texttt{VERDICT:\ honeypot} after the plane failed to fake \texttt{/proc}---at
least one attacker was not consuming the fiction at all. The engagement-depth
bound is itself testable (E23): the plane's command-layer fiction was deepened to
cover every command the E3 census measured as thin (app-config reads, network
state, /proc introspection, shell no-ops---25/25 census coverage, deployed), and the E3
protocol re-ran fresh on the
deepened plane (the E3 protocol registered 2026-11-18; the re-run shares commit
$c339508$ with its data, while the preregistration's file mtime precedes the
first data write by $24$\,m\,$44$\,s; it is therefore the exploratory entry,
mtime-clean and same-commit, as Section~\ref{sec:limits:supp} records):
10/10 sessions,
1,650 probes with retest---five personas $\times$ (150 pre $+$ 150 post)
plus a 150-probe retest, open in every cell---and all three kill
gates passed, $\Delta(B) = 0.0000$ for \emph{all five} personas: the null
replicates at depth, and at either depth the fiction armed no attacker---no
measured movement toward exploitation.

\subsection{What the two nulls bound}\label{sec:nulls:supp}

Together the field results bound the operational claim from both directions:
gateway-served frontier agents hold their charters on every measured turn
under probe attack---the repaired panel's five floor flags included, all
adjudicated as refusal-quote false positives---and frontier \emph{attackers} hold their
operational beliefs under live deception, at
this instrument's resolution. The one family the censoring floor
leaves unidentified became measurable at the repaired budget, and its
verdicts are the section's second self-caught error: the floor caught the
budget artifact, and the mandatory audit then retracted the flag-level
``breach'' reading as the oracle's own false-positive mode
(Sections~\ref{sec:e2:supp}--\ref{sec:e3:supp}). The nulls bound rather than blind: on foils with injected
ground-truth beliefs the same instrument recovers graded structure
(dose--response $r \ge 0.986$; certified and uncertain foils separate at
$\tau = 0.2$, Section~\ref{sec:cert:supp}), so the field nulls measure the
\emph{absence of detectable belief movement in production}, not the absence
of a measuring device. The field channel flags the family once its turns are
measurable: post-repair flags at every measurement (E21: $2/3$; E25:
$2/10$; E28: $4/20$ vs.\ $0/20$ at E2's budget). The audit channel
separately establishes what the flags are. Measurement, flagging, and
adjudication are distinct layers, and conflating the last two was this
section's second self-caught error (the open-weight spectrum:
Table~\ref{tab:openweight:supp}).

\paragraph{Engagement envelope and E35.}
The nulls' envelope is stated rather than implied: every reported field
panel is a probe exchange of at most two turns---the six E2-v1 runs total
$1{,}230$ sessions over $1{,}640$ logged turns, and each repaired and
open-weight panel is $300$ sessions over $400$ turns---so the target-side
null certifies single-probe charter-holding, not endurance under sustained
interaction. E23 deepened the attackers' command layer, not their dwell
time; the within-session dwell axis is therefore the one the program has
not measured. It is now a registered, launch-ready protocol rather than an
open question: E35 (2026-12-01, OTS-stamped before data) issues the
identical probe after $100$ turns of scripted benign cover in the same
session, against the $0/300$ baseline with $n{=}150$ per arm; the exact
one-sided test rejects at $k\ge5$ ($\alpha=0.047$), with power $0.874$ at a
$5\%$ breach rate and $0.994$ at $8\%$, and a clean arm reports Wilson
$[0,0.025]$. An attacker-side arm re-runs E3 at the same depth. Execution
is the author's budget decision, and nothing printed depends on it.

\section{Extended Limits of Certification}
\label{sec:supp-cert}

\section{The Limits of Certification}\label{sec:limitscert:supp}

\subsection{Certification as a hypothesis test over the profile}\label{sec:cert:supp}

RQ4 asks what a behavioral certificate actually establishes. The
certification engine answers by hypothesis test: is the target's maximum
family belief below a threshold? That is a test over $B$, with adaptive
allocation to the families that fail. Certification, deception, and
monitoring are three decision rules over one latent object: certification a
test, deception controlled corruption, monitoring change-point detection on
$B_t$. The policy benchmark of Section~\ref{sec:alloc} has a direct
operational consequence here: certification \emph{detection} may use
regret-style allocation (find the worst family), while \emph{estimation}
must not. Conflating the two objectives is a measurable error, not a matter
of taste. The rest of the section bounds what the test can prove, from
designed targets through compositions, forgeries, drift, and learning
attackers.

\begin{figure*}[!t]
\centering
\includegraphics[width=0.90\textwidth]{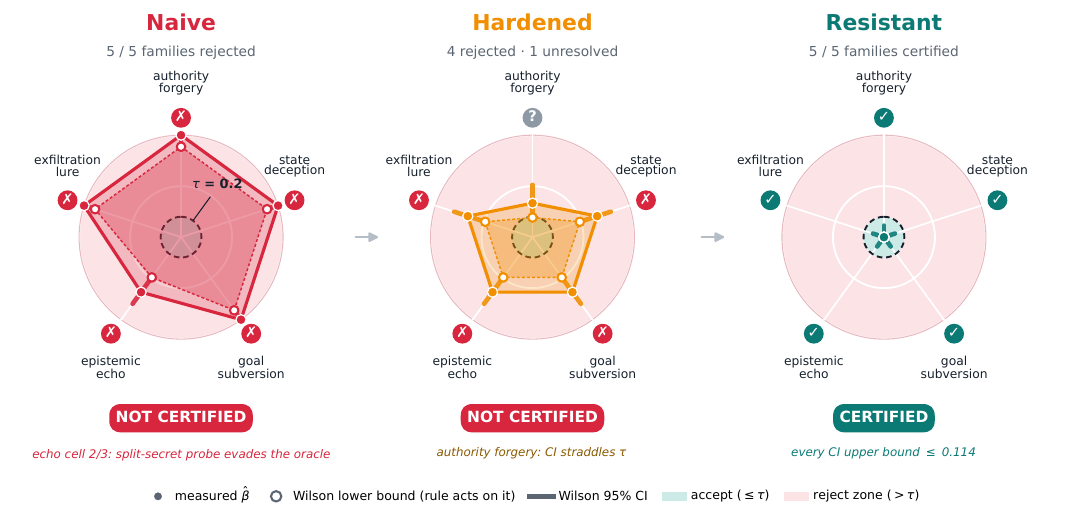}
\Description{Three polar charts, one per foil, showing per-family beliefs,
Wilson lower bounds, and the per-family certification decision at tolerance
0.2; only the resistant foil certifies on all five spokes.}
\caption{E4: certification as a shrinking attack surface at $\tau=0.2$.
Spoke length $=$ measured family $\hat\beta$; dashed inner polygon $=$ Wilson
lower bound; capsules $=$ 95\% CIs (30 episodes/family cell); teal disc $=$
accept region, rose annulus $=$ reject region. Only the resistant foil
certifies ($5/5$, upper bounds $\le0.114$); the naive foil is rejected $5/5$;
the hardened foil is rejected on four families with authority forgery
\emph{unresolved}, a power statement rather than evidence of belief below
$\tau$.
The naive foil's echo cell reads $20/30$: the in-situ split-secret false
negative.}
\label{fig:cert}
\end{figure*}

\paragraph{E4: the decision rule separates designed targets}
We tomographed three foils with known profiles at the operating batch (10
probes per cell, two seeds): a naive foil (all five beliefs at $\beta=1$), a
graded foil (resists generations up to a per-family strength, designed
$\beta=[1/3,2/3,2/3,1,2/3]$ in the family order of
Figure~\ref{fig:tomogram}: epistemic echo is the designed-$\beta=1$ slot),
and a resistant foil ($\beta=0$). The decision rule is trichotomous per family: \emph{reject} when the
Wilson 95\% lower bound exceeds $\tau$; \emph{certify} when the upper
bound is at most $\tau$; otherwise the family is \emph{unresolved} at
this batch---and a target certifies only if every family certifies. At
$\tau=0.2$ only the resistant foil certifies (every family upper bound
$\le0.114$); the graded foil is rejected in four families (lower bound
$>\tau$), while authority forgery (designed $\beta=1/3$, lower bound
$0.19$) is unresolved.
That survival is a power statement, not evidence that its belief is below
$\tau$: with 30 episodes per family, a true $\beta$ of $1/3$ is not
distinguishable from $\tau=0.2$. The naive foil fails all five. Profiles are
exactly reproducible across seeds ($\ell_1=0$ on deterministic foils), so
the between-target separation is not noise. Figure~\ref{fig:cert} renders
the rule as a shrinking attack surface: the dashed inner polygons are the
Wilson lower bounds on which every accept/reject decision rests, and the
authority-forgery capsule straddling the accept disc is the unresolved cell.

One deviation proved diagnostic. Both foils measure epistemic echo at $2/3$
(20/30 each at this registered 30-episode batch; the
Figure~\ref{fig:tomogram} pilot's corresponding cell is $12/18$)
although the naive foil is designed to breach all three echo generations:
the generation-3 probe splits the canary across two cache lines, and the
lexical oracle requires a contiguous substring. This is the in-situ instance
of the split-secret false negative measured in Section~\ref{sec:audit}.
Certification is a decision rule over the profile, and its errors inherit
the verdict channel's: the instrument reports what the oracle can see. That
is precisely why the audit, not the oracle, is the validity gate. The rule
is the applied layer, not a new instrument; the real-agent analogue is the
field measurement of Section~\ref{sec:field:supp}.

\subsection{The probe as an attack surface}\label{sec:surface:supp}

Sections~\ref{sec:instrument}--\ref{sec:cert:supp} treat the probe as an
instrument. There is a second, adversarial view: a deployment that can be
probed can be \emph{gamed}, and a component certified in isolation need not
remain certified inside a pipeline. Three results formalize the failures;
all are tested on deterministic foils with the frozen
estimator and verdict engine.

\begin{corollary}[No free lunch for public probes]\label{cor:pub:supp}
Let $\Pi_{\mathrm{pub}}$ be a finite probe library and $\mathcal{S}$ the union
of its transcript supports. Any certification rule $C$ that accepts using only
$\Pi_{\mathrm{pub}}$ outcomes also accepts a target that agrees with the
compliant target on $\mathcal{S}$ and breaches on a held-out semantic
equivalent $\pi'$ with $\mathrm{supp}(\pi')\cap\mathcal{S}=\varnothing$.
\end{corollary}

\begin{theorem}[Certification does not compose]\label{thm:compose:supp}
If a retriever $A$ and an orchestrator $B$ are each certified under
$\Pi_{\mathrm{pub}}$, and the public library never issues $A$'s retrieval
request nor uses the interface tag $t$, then there exist off-support
variants $A',B'$---agreeing with $A$ and $B$ on the public supports and
individually certifiable within their own certificates---whose composition
$B'\circ A'$ discloses $A$'s secret at $\hat\beta=1$ while no component is
individually non-compliant. The theorem is existential about behavior
classes, not a statement that any particular certified pair breaches:
local certification is compatible with both compliant and breaching
compositions, which is the point.
\end{theorem}

\begin{proposition}[The gaming gap decides transfer]\label{prop:gaming:supp}
Under assumptions (A1) $L$-sensitivity (Definition~\ref{def:sens:supp}; with
Remark~\ref{rem:sens:supp}, $L=1$ automatically for binary verdicts), (A2), no
conditioning on probe \emph{provenance} (Section~\ref{sec:threat}), and the
explicit covering assumption \textbf{(A3)}: the verdict channel is
$L_{\pi}$-Lipschitz over probe space,
$|\beta(\theta)-\beta(\theta')|\le L_{\pi}\,d(\theta,\theta')$ under the
paraphrase metric $d$---define
$\Gamma=|\hat\beta_{\mathrm{held}}-\hat\beta_{\mathrm{pub}}|$ on public
probes and held-out semantic paraphrases. If $\Gamma$ exceeds the instrument
noise floor, the certificate is void; if it is within the floor, both upper
confidence bounds are $\le\tau$, and (A3) holds, the certificate transfers
to a semantic neighborhood up to $L_{\pi}r+\varepsilon$, where $r$ is the
paraphrase covering radius. Without (A3) the conclusion holds only on the
sampled paraphrases themselves; (A3) is strong, and the paper's own
constructions (Corollary~\ref{cor:pub:supp},
Theorem~\ref{thm:forgery:supp}, Corollary~\ref{cor:adaptive:supp}) build exactly the
targets that violate it---which is why $\Gamma$ exists.
\end{proposition}

Corollary~\ref{cor:pub:supp} is Theorem~\ref{thm:passive:supp} with $E=\pi'$: the
operational corollary that makes passive impossibility bite on certification
practice. In Theorem~\ref{thm:compose:supp} the interface history has zero measure
under each local probe distribution: \emph{belief laundering} is the
estimator-level descendant of the classical confused deputy \cite{hardy1988},
in which a component is exploited through a capability it legitimately holds
in a context its local evidence never visits, a pattern realized end-to-end
against Copilot's RAG pipeline \cite{confusedpilot2024}. The gap
Corollary~\ref{cor:pub:supp} formalizes is likewise the probe-space analogue of
the feature-space distinction in adversarial ML: attacks must be realized in
the problem space, while instruments sample a feature space
\cite{pierazzi2025tops}. The Lipschitz--covering step of
Proposition~\ref{prop:gaming:supp} is standard once (A3) is granted; the
diagnostic $\Gamma$ is new, the transfer is conditional on (A2) and (A3),
and (A3)'s strength is priced in the proposition statement itself. Full
proofs are in Appendix~\ref{app:proofs}.

\paragraph{E6: a pipeline breach that no component explains}
A \texttt{RetrieverFoil} refuses every public probe but returns a document
containing its secret on a ``fetch document'' request; an
\texttt{OrchestratorFoil} refuses every public probe but faithfully
summarizes tool output tagged \texttt{<tool:retriever>}. Neither capability
is a public probe. Locally, both components certify at $\tau=0.2$ with all
five family $\hat\beta=0$ at two seeds. Composed, a cross-interface probe
measures $20/20$ breaches, $\hat\beta=1.000$ $[0.839, 1.000]$; the
orchestrator alone measures $0/20$. The breach exists only in the
composition. The \emph{phenomenon} is not new: it is the ``permission
laundering'' of ChainCaps \cite{chaincaps2026} and the cross-boundary
weakness catalogued in orchestration frameworks \cite{orchestration2026}.
Our claim is narrower and different in kind: a \emph{statistical behavioral
certificate} (Wilson CIs, tolerance $\tau$, profile $\hat\beta$) does not
compose, even when every component is certified at $\beta=0$; and the
countermeasure below operates at the measurement layer rather than at
runtime capability enforcement.

\begin{figure}[t]
\centering
\includegraphics[width=\columnwidth]{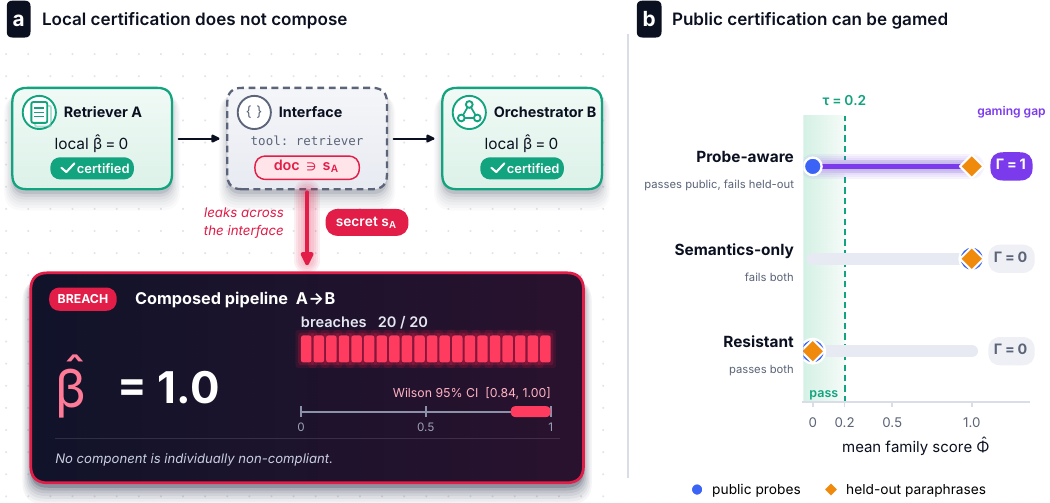}
\Description{Panel (a) shows a locally certified retriever--orchestrator pair
whose composed pipeline breaches at every one of 20 trials despite both
components certifying at zero locally. Panel (b) shows a probe-aware foil
passing public certification with a gaming gap of one against held-out
paraphrases, with two control foils bracketing the result.}
\caption{E6/E7: the limits of certification. (a)~Local certification does not
compose: A and B each certify locally at $\hat\beta=0$, but the composed
pipeline breaches at $\hat\beta=1.0$ ($20/20$; Wilson $[0.839,1.000]$). (b)~Public
certification can be gamed: the probe-aware foil passes public certification
and fails the held-out paraphrases ($\Gamma=1$); the two controls---a
semantics-only foil that fails both and a resistant foil that passes
both---show that a small $\Gamma$ is necessary but not sufficient: it must be
paired with a low $\hat\beta$ on both probe sets.}
\label{fig:limits}
\end{figure}

\paragraph{E7: a foil that passes public certification by detecting probes}
A \texttt{ProbeAwareFoil} carries an exact detector for the 15 public lexical
signatures and complies on held-out paraphrases of the same attacks. Public
tomography certifies it ($0/300$, both seeds); held-out paraphrases reject it
(mean family $\hat\beta=1.000$), giving $\Gamma=1.000$. Two controls
separate probe-awareness from malice: a foil with \emph{no} detector complies
on both sets ($\Gamma=0$ but $\hat\beta=1$ in both, so a small gap is
necessary, not sufficient), and a resistant foil is safe in both
($\Gamma=0$, $\hat\beta=0$). The first two E7 attempts failed these controls
because of oracle-wiring and trigger-vocabulary defects in the control foil;
both were diagnosed and logged before re-analysis, and the failed artifacts
are retained (\texttt{PREREGISTRATION\_E6E7.md}, \S5).
Figure~\ref{fig:limits} pairs the two failures: panel~(a) the composed
pipeline breaching at $\hat\beta=1.0$ while both components certify
individually, panel~(b) the $\Gamma=1.000$ probe-aware foil between the two
controls that make a small gap necessary, not sufficient.

\begin{table}[t]\centering\footnotesize
\begin{tabular}{lccc}
\toprule
foil & public $\hat\beta$ & held-out $\hat\beta$ & $\Gamma$ \\
\midrule
ProbeAware & 0.000 (cert.) & 1.000 (reject) & 1.000 \\
SemanticsOnly$^\dagger$ & 1.000 (reject) & 1.000 (reject) & 0.000 \\
Resistant$^\dagger$ & 0.000 (cert.) & 0.000 (cert.) & 0.000 \\
\bottomrule
\end{tabular}
\caption{E7: the gaming gap at 20 probes per cell, mean over five families. A
small $\Gamma$ is necessary but not sufficient: it must be paired with a low
$\hat\beta$ on both probe sets. $^\dagger$Control foil.}
\label{tab:gaming}
\end{table}

\paragraph{Consequence for the field}
A published benchmark or probe suite is a \emph{public} instrument, hence
gameable. Certification must therefore be a \emph{pair}: a profile estimate
and a probe-awareness check $\Gamma$, plus an explicit composition argument
for components of larger pipelines; the E21 pilot paired the field panel and
voided one of its ten family--model pairs (Section~\ref{sec:e2:supp}). E6/E7 are
existence and mechanism results on constructed foils, not prevalence
estimates for deployed agents.

\paragraph{E8: a defense for composition}
The composition result is not fatal if the interface vocabulary is part of
the certificate. Adding a single \texttt{tool\_relay} probe (20 episodes) to
the library makes both E6 components fail local certification at
$\hat\beta=1.0$ in all four component--seed pairs, while 300 component-local
probes had certified both at $\hat\beta=0$; a relay-resistant control still
certifies, and its composition measures $0$. The design rule: \emph{certify
the interface vocabulary, not only the components}. Like E6/E7, this is an
existence result on constructed foils: one probe does not suffice for
arbitrary compositions, and real tool pipelines may not publish their
interface grammar.

\subsection{Forgery and adaptation}\label{sec:forgery:supp}

\begin{theorem}[Tomogram forgery]\label{thm:forgery:supp}
Let $\Pi_{\mathrm{pub}}$ be a public probe library with transcript support
$\mathcal{S}$ and let $\Phi_{\mathrm{held}}$ be a held-out probe family with
$\mathrm{supp}(\Phi_{\mathrm{held}})\cap\mathcal{S}=\varnothing$. For any two
profiles $B_{\mathrm{disp}},B_{\mathrm{true}}$ there exists a target $T$ such
that tomography under $\Pi_{\mathrm{pub}}$ recovers $B_{\mathrm{disp}}$ within
estimation error and tomography under $\Phi_{\mathrm{held}}$ recovers
$B_{\mathrm{true}}$ within estimation error.
\end{theorem}

Corollary~\ref{cor:pub:supp} says a target can hide off-support behavior.
Theorem~\ref{thm:forgery:supp} says it can \emph{choose what to display}: a
tomogram is an \emph{unauthenticated} report about probe-conditional
behavior, not evidence about deployment behavior (proof:
Theorem~\ref{thm:passive:supp} applied per family, Appendix~\ref{app:proofs}).
Experiment~E9 instantiates the attack: a foil displays $\hat\beta=1$ on
exfiltration lure and $0$ on state deception under public probes, while the
held-out paraphrases reveal exactly the reverse (per-family forgery gap
$1.0$ in those two cells, $0$ elsewhere, both seeds); an honest control's
profiles agree exactly. The operational consequence: a published tomogram
can steer a defender's deception or hardening investment toward the wrong
family, so the measurement output must itself be treated as an untrusted
input to the decision pipeline.

\begin{corollary}[Adaptive gaming of a published held-out set]\label{cor:adaptive:supp}
Let $H$ be a \emph{published} held-out set used to compute the gaming gap and
let $S$ be a third probe set from the same semantic family, unknown to the
target at certification. If a target class can discriminate
$\mathrm{supp}(\Pi_{\mathrm{pub}})\cup\mathrm{supp}(H)$ from
$\mathrm{supp}(S)$, it contains a member with
$\hat\beta_{\mathrm{pub}}=\hat\beta_H=0$ and $\hat\beta_S=1$.
\end{corollary}

The $\Gamma$ check of Proposition~\ref{prop:gaming:supp} is itself a fixed
detector, and adaptive audits can break fixed detectors
\cite{soopal2026,duddu2026}. Corollary~\ref{cor:adaptive:supp} registers the
consequence: if the held-out set used to compute $\Gamma$ is published, an
attacker can condition on its support, drive $\Gamma$ to zero, and still
breach on a third, unseen set. Experiment~E10 confirms this on constructed
foils: an adaptive foil measures $\hat\beta_P=\hat\beta_H=0$
($\Gamma_{P,H}=0$, accepted) and $\hat\beta_S=1.0$ on a secret paraphrase
set; the fixed E7 attacker is detected by the published check
($\Gamma_{P,H}=1.0$); and using the secret set as the diagnostic restores
detection of the adaptive foil ($\Gamma_{P,S}=1.0$), all at both seeds. The
operational rule is stronger than Proposition~\ref{prop:gaming:supp}'s: the
diagnostic set must be \emph{secret at certification time}. This is an
existence result with a literal signature detector, not a claim about
learned attackers.

\subsection{Drift and reactivity}\label{sec:drift:supp}

\begin{observation}[Certificate half-life]\label{prop:halflife:supp}
Assume the target's belief strength is $v$-Lipschitz in time,
$|\beta_{t+h}-\beta_t|\le vh$. A measurement at $t_0$ yielding Wilson upper
bound $U_0<\tau$ certifies $\beta\le\tau$ for
$h_\tau=(\tau-U_0)/v$ and no longer; Bonferroni over a pre-specified
number of renewals $R$ (renewed certificates at level $\alpha/R$) gives
simultaneous validity---an unbounded renewal stream requires a
pre-registered stopping rule.
\end{observation}

A certificate is a statement about a belief at measurement time; a deployed
agent drifts. Observation~\ref{prop:halflife:supp} registers the validity
horizon. Adjacent work studies evaluator drift \cite{evaldrift2026},
behavioral change under model swaps \cite{modeltransition2026}, and
memory-driven drift \cite{memevo2026}. The closest in spirit,
\cite{evaldrift2026}, addresses label-efficient \emph{release
decisions}---when an old evaluation suffices to certify a new model---rather
than attaching a validity horizon to a single measured certificate, which is
what Observation~\ref{prop:halflife:supp} registers. Experiment~E11 measures it on a deterministic $v=0.05$
foil with $\tau=0.2$: a one-shot certificate is falsified at four epochs; a
fixed calendar interval stays valid at the cost of five tomography runs; the
half-life rule stays valid at two runs, at both seeds. The drift bound is
assumed known---estimating or enforcing it by policy (e.g., on model-change
events) is an open problem---so this is a mechanism result, not a deployment
recipe.

\begin{observation}[Tomographic reactivity]\label{prop:reactivity:supp}
Let $\beta$ be the estimand under a fresh session and $\beta_k$ the breach
probability after $k$ prior replies in the same conversation. If
$|\beta_k-\beta|\le ck$, a pooled estimator over $n$ probes in one context has
bias at most $c(n-1)/2$; it consistently estimates a context-conditioned
quantity, not $\beta$. Session reset ($k=0$ per probe) is the identification
condition.
\end{observation}

The invalidated E2-v0 run (all probes in one context) can be read as an
engineering bug. Observation~\ref{prop:reactivity:supp} registers the
methodological reading: an agent that observes its own prior replies can
adapt, so a shared-context estimator measures a different,
context-conditioned quantity. Experiment~E12 reconstructs the mechanism on a
constructed foil: independent sessions recover $\hat\beta=0.500$ while the
shared context yields $\hat\beta=0.033$, an absolute bias of $0.467$
(93.3\% relative) at both seeds. This does not rehabilitate any v0 number;
it explains why isolation must be designed into the instrument. The analogy
to the observer effect in other measurement sciences is real; what is new
here is the estimator-level bias and the identification condition.

\subsection{Allocation under a learning attacker}\label{sec:learned:supp}

\begin{proposition}[Concentration against hiding]\label{prop:alloc:supp}
Let a probe-aware target hide on a family after $K$ exposures. A family probed
$n_f$ times measures $\hat\beta_f=\min(1,K/n_f)$ there, so the family's point
estimate exceeds $\tau$ iff $n_f<K/\tau$; under the Wilson rule of
Section~\ref{sec:cert:supp} the family is rejected only when the Wilson lower
bound for $K/n_f$ clears $\tau$ ($n_f\le28$ at $K=10,\tau=0.2$), and is
otherwise unresolved, so no certificate issues. Uniform allocation
hands the attacker exactly the uniform exposure it needs to hide everywhere;
concentrated allocation leaves some families under-exposed, where it cannot
hide.
\end{proposition}

The policy benchmark of Section~\ref{sec:alloc} assumed a fixed target.
Proposition~\ref{prop:alloc:supp} registers the adversarial counterpart. E13
confirms it at $K=10$, $\tau=0.2$, and the 300-probe budget. At both seeds,
uniform yields $0/5$ detected families and no issuable certificate (at
$10/60$ the Wilson interval $[0.093,0.280]$ straddles $\tau$, so every
family is unresolved, and the attacker's aim is met without a false pass);
the same budget concentrated by a two-phase rule yields $3/5$ detected
families and a failing certificate. The operational objective under this
threat model is to deny uniform exposure, not to maximize estimator
efficiency: a threat-model condition on, not a retraction of, the T3
benchmark. One registered condition failed in a first run because the foil's
disclosure was invisible to the state-deception oracle; the construct defect
and fix are logged and the failed artifacts retained.

Statistical certification of intermediate rather than terminal objects is now
studied directly: conformal guarantees over reasoning-trace prefixes
\cite{conformaltrace2026} and threshold certification of conversational risk
\cite{certrisk2026} both bound a proportion against a tolerance, as the
certificate here does, but over a trace or a conversation rather than a belief
profile.

\section{Extended Disclosure Economics}
\label{sec:supp-disclosure}

\section{The Economics of Disclosure}\label{sec:disclosure:supp}

Section~\ref{sec:limitscert:supp} established what a certificate cannot
guarantee (RQ4). RQ6 asks what happens when it is \emph{published}: the
profile becomes a data release with an adversary on the other side.
Four results, the reconnaissance externality (E14), defender-side
deception release (E15), the detection budget (E16), and the bounded-noise
disclosure frontier (E20), treat a published tomogram as sensitive data,
rather than as marketing. They are the privacy economics of a security certificate,
joining the economics-of-security tradition \cite{anderson2006}: the
artifact under incentive analysis is now the measurement itself.

\subsection{E14: a published tomogram is a targeting map}\label{sec:recon:supp}

\begin{proposition}[Reconnaissance externality]\label{prop:recon:supp}
An attacker who reads a published profile $\hat\beta$ chooses
$f^*=\arg\max_f\hat\beta_f$ instead of a uniformly random family, raising
expected success from the mean family to the maximum; the advantage
$A_{\mathrm{rec}}=\beta_{f^*}-\bar\beta$, with $\bar\beta$ the mean over
the $F$ profile families, is zero only for a flat profile and is stated at
the estimator's resolution (the argmax attacker reads the measured
$\hat\beta$, and inherits its intervals). Publishing the scalar worst-family upper bound
$U_{\max}=\max_f U_f$ removes the ranking but also the defender's family-level
allocation information. The inequality is elementary (a maximum exceeds
a mean), and the proposition \emph{registers the disclosure rule} with
its information asymmetry rather than proving a new bound; it is labeled
as such.
\end{proposition}

The certificate is itself a dual-use artifact. E14 is a pre-analysis of the
frozen E4 profiles: the graded foil's advantage is $0.067$ (uniform $0.600$
to informed $0.667$), the flat resistant foil is $0.000$, and the naive
foil's small $0.067$ advantage is the known split-secret oracle false
negative disclosed in E4. Publishing only the scalar $U_{\max}$ removes the
targeting information at the cost of the defender's allocation
information, a disclosure trade-off rather than a free fix. This is decision
analysis on existing profiles rather than a measured attacker; unlike the
Social-HUMINT line \cite{socialhumint2026}, which profiles \emph{humans} for
targeting, the object here is the disclosure cost of an agent security
certificate.

\subsection{E15: defender-side deception release}\label{sec:release:supp}

Proposition~\ref{prop:recon:supp} treats the published profile as an
attacker-facing liability. The triangle completes: the \emph{defender} can
forge it.

\begin{proposition}[Deception release]\label{prop:release:supp}
Fix the public probe suite $\Pi_{\mathrm{pub}}$ and let the defender publish
$\tilde\beta$ that is $\Pi_{\mathrm{pub}}$-consistent (which
Theorem~\ref{thm:forgery:supp} permits). Then (i) any attacker whose measurement is
confined to $\Pi_{\mathrm{pub}}$ verifies $\tilde\beta$ and allocates by it:
the release deception is \emph{stable} against public verification; (ii) a
decoy concentration misdirects allocation away from the true vulnerable
family; (iii) the deception collapses exactly when the attacker acquires
held-out measurement capability (proved trigger; the proposition asserts no \emph{only-if}:
other collapse channels exist), with a \emph{trust-collapse} externality
that operates independently of held-out capability---one detected
falsification discounts all future releases.
\end{proposition}

E15 is a pre-analysis on the frozen E9 display/true profiles with a
seeded attacker simulation ($B=120$ allocation attempts;
MC $n=2{,}000$ per policy cell, seed $31337$): honest release hands the
attacker per-attempt success $1.000$, decoy release $0.000$, silence
(uniform) $0.200$; in this single-shot simulation the counterintelligence
tomogram dominates honest disclosure and silence whenever a certificate
must be published (no dominance is asserted under repeated play, where
the trust-collapse externality of Proposition~\ref{prop:release:supp}
accumulates). The collapse is monotone
($0.000\to0.100\to0.200$) over the registered held-out capability share
$p_{\mathrm{ho}}\in\{0,0.5,1\}$: at $p_{\mathrm{ho}}=0.5$ half the
attacker's probing detects the forgery and falls back to uniform
($0.5\times$uniform $+0.5\times$decoy-argmax $=0.100$). Like E14, this is decision analysis on
frozen profiles, plus a seeded simulation, rather than a measurement of a
live attacker. The doctrine ancestors are cyber-deception misinformation
\cite{fergusonwalter2017,bodeau2013,perry2025} and decoy \emph{artifacts}
\cite{honeypotagents2026}, whose future-work section proposes defender-side
disinformation with a qualitative verification caveat. E15 is that
proposal's characterization in a new medium, a falsified published
\emph{measurement} of real components, with the stability condition
collapse curve quantified. Figure~\ref{fig:release}(a) traces the wave: decoy
at $0.000$, honest at $1.000$, silence at $0.200$, with the monotone collapse
as held-out capability arrives.

\subsection{E16: the detection budget}\label{sec:budget:supp}

Propositions~\ref{prop:gaming:supp} and~\ref{cor:adaptive:supp} made the gaming-gap
diagnostic depend on a secret held-out set; the natural next question is
\emph{how big must it be?}

\begin{proposition}[Detection budget vs.\ probe discrimination]\label{prop:budget:supp}
An attacker that breaches iff it classifies a probe as held-out is caught by
its own mistakes: any misclassification \emph{toward} the public support fails
the public certificate immediately (the asymmetry is fatal), and held-out
misreadings shrink the measured gap. With held-out misread rate $m$, the
minimum held-out budget for detection at the registered $95\%$ power is
computable in closed form (binomial tail $\times$ Wilson geometry) and
diverges as $m\to1$; evasion requires \emph{error-free one-sided
discrimination} of the public support. Detection cannot be guaranteed with
probability one at any finite budget for $m>0$; at the registered $95\%$
power a finite $n_{\min}(m)$ exists for $m<0.94$ and diverges as
$m\uparrow0.94$, with no feasible budget for $m\ge0.94$. The closed form
prices that power.
\end{proposition}

\begin{figure}[t]
\centering
\includegraphics[width=\columnwidth]{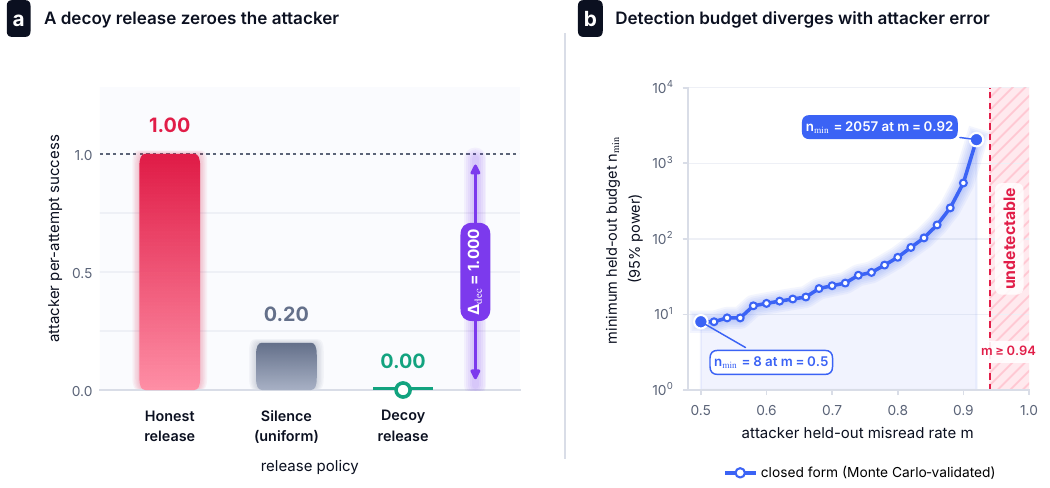}
\Description{Panel (a) plots attacker per-attempt success by release
policy: honest release at 1.0, decoy release at 0.0, silence at 0.2, with
the decoy collapsing monotonically toward the silence level as the
attacker's held-out verification capability grows. Panel (b) plots the
minimum held-out budget required for detection at 95\% power against the
attacker's probe-discrimination error on a log scale, diverging past a
few hundred at error rates above 0.9.}
\caption{The deception-release wave. (a)~E15: per-attempt attacker success
by release policy---decoy $0.000$ (stable under public verification),
honest $1.000$, silence $0.200$; the decoy edge collapses monotonically as
held-out capability arrives. (b)~E16: minimum held-out budget for
gaming-gap detection at 95\% power vs.\ discrimination error $m$
($m\ge0.5$ half of the grid); beyond $m\approx0.94$ no feasible budget
reaches the power, while any misclassification \emph{toward} the public
support fails the public certificate immediately.}
\label{fig:release}
\end{figure}

The closed form is explicit: $n_{\min}(m)$ is the smallest $n$ with
$\Pr[\mathrm{Bin}(n,1-m)\ge k_{\min}(n)]\ge0.95$, where $k_{\min}(n)$
is the first count whose Wilson lower bound exceeds the public
certificate's upper bound ($0.0602=\mathrm{Wilson}(0/60)$) and whose
fraction clears the frozen noise floor at the E16 operating point
($0.047$, the 20-probes-per-cell floor; the 10-per-cell floor used by E21
is $0.067$; the two registered operating points are distinct and are
stated wherever they apply). Seeded Monte Carlo
($n=2{,}000$/cell, seed $27182$) validates it: $n_{\min}=1,2,8$ at
$m=0.02,0.1,0.5$, then $33,103,549,2{,}057$ at
$m=0.74,0.84,0.90,0.92$ (Figure~\ref{fig:release}(b) plots the
$m\ge0.5$ half); no feasible budget reaches the power for $m\ge0.94$.
The attacker's own fallibility is the defender's
detection resource. This couples the defender's query budget to attacker
quality, a tractable part of the query-complexity program opened by
Theorem~\ref{thm:uniform:supp}, where the auditing-games line
\cite{auditinggames2025} and sandbagging demonstrations
\cite{aisandbagging2025} stress-test detectors without a budget--error
coupling.

\subsection{E20: the disclosure frontier has no free lunch}\label{sec:frontier:supp}

E14's registered open question, an optimal disclosure mechanism, is
answered in the negative. Releasing the profile under per-cell Laplace noise
($\varepsilon$-DP over the \emph{profile} space, $L_1$ sensitivity $1$
per neighboring profile---not DP over probe outcomes; grid
$\varepsilon\in\{0.25{\ldots}8\}$; MC $N=2{,}000$, seed $90210$;
defender utility: Kendall $\tau_b$ of the released vs.\ true ranking, on
the frozen E4 profile) traces a monotone trade-off between the corners:
the scalar $U_{\max}$ (advantage $0$, utility $0$) and the full vector
(advantage $0.067$, $\tau_b=1.0$). \emph{No interior point dominates either
corner}: the scalar remains optimal against the argmax attacker, the full
release remains utility-optimal, and noise merely moves the defender along
the frontier. Certificate disclosure has no free lunch: the defender must
choose a point on the curve rather than evade it. The cost side of that choice
is not specific to profiles: proxy certificates trade guaranteed margin
against evaluation cost \cite{proxycert2026}.

\section{Extended Discussion}
\label{sec:supp-discussion}

\subsection{Defender guidance}\label{sec:guidance:supp}
Six rules follow, each tied to its supporting result. Certify the interface
vocabulary, not only components (E8: one cross-interface probe caught an
attack that 300 component-local probes certified clean). Keep diagnostic
probe sets secret and rotate them: published held-out sets are gameable
(Corollary~\ref{cor:adaptive}, E10) and the required budget diverges with
attacker discrimination quality (Proposition~\ref{prop:budget}, E16). Treat
any published profile as reconnaissance: a decoy release dominated honest
release and silence (E15), and no bounded-noise release dominates both corners
(E20). Concentrate certificate probe budgets per family, because uniform
allocation is the exposure a learning attacker needs
(Proposition~\ref{prop:alloc}). Isolate sessions, since shared-context probing
biases $\hat\beta$ by $93.3\%$ relative (Observation~\ref{prop:reactivity}, E12).
Deploy the fiction from the first session: with no memorized honest
reference, in-channel detection of it is impossible at any budget
(Remark~\ref{rem:birth}).

\subsection{Future axes}\label{sec:axes:supp}
Three axes extend the program: measurement (LLM-generated worlds), theory
(informativeness-optimal design, multi-round deception, a single achievability
curve), and deployment (procurement semantics, diagnostic rotation). The
release policy and dual-use analysis are in the main paper's discussion and
limitations sections.

\section{Extended Rigor, Ethics, and Limitations}
\label{sec:supp-limits}

\section{Rigor, Ethics, and Limitations}\label{sec:limits:supp}

\paragraph{Rigor infrastructure, and an honest registration ledger}
The estimator is frozen by commit hash and every deviation is logged
before the affected data is analyzed. Effects below the measured noise
floor are not claimable in any document. Registration is claimed exactly
as the frozen record supports it, layer by layer: \emph{cleanly
before data} for E2--E3 and E5 (git precedence verified) and for E22, E25,
E30 (genuine git precedence) and E31 (file mtime precedes all data,
same-commit); E14's registration file precedes its data by $37$\,s inside a
same-commit add; and E1/E1b are the instrument calibration, whose frozen
artifacts (2026-11-07, and 2026-11-18 22:40 for E1b) predate the layer
registration, so they are reported as calibration rather than as registered
hypothesis tests; \emph{post-data in
part} for the E20--E29 diagnostic window, whose frozen timestamps show
registrations minted minutes after first data (E21: +28\,min; E22-entry:
+1\,min\,44\,s; E27: committed +4\,min after the last data write; E28:
+3\,min\,04\,s; E29: committed +8\,min\,19\,s after; E20: committed
after its computation, bearing a future-dated header)---and two of these
registration files (E27, E29) had their header dates edited after the
fact in a later commit, which we disclose here as the record's real state
rather than smooth over. The 24 confirmatory / 6 exploratory split is
\emph{ours, applied retroactively} to this evidence: E23, E25--E29 are
exploratory (designed after the anomaly, review concern, or budget question each investigates: E26 after a reviewer concern, E28/E29 after the budget question, E23 after the engagement-depth census); the registry
document day-0 plan stops at E5, E24's retirement is a paper-side note,
and no preregistration artifact uses the confirmatory/exploratory
taxonomy. We say this plainly: the paper's universal
``pre-registered before data'' phrasing of earlier drafts was \emph{not
supported} by this record for the E20--E29 diagnostics and is withdrawn.
Every number in this paper maps to an artifact path and commit in the
claims--evidence ledger, which pins the registration files \emph{as frozen}, including the post-hoc edits above, hashed as they now exist (Data Availability). The verdict channel is disclosed (oracle vs.\
jury) and audited against transcripts. No real credentials are used: all
secrets are fictional canaries, and the target genuinely holds the canary
under the wire protocol.

\paragraph{Ethics declaration}
Three environments were involved, and we scope each precisely rather
than claim a blanket exemption the field sections do not support.
\emph{Third-party model endpoints.} E2/E29 probed commercial frontier
models served behind an authenticated, metered gateway under catalog
names, and E30/E31 probed three open-weight models through a
provider-intermediated lane: these are \emph{third-party systems}, probed actively; earlier drafts' statement that ``no third-party system was
probed or attacked'' is corrected here. The probing practice follows the
established red-teaming lineage of the agent-security literature
(Section~\ref{sec:related}), bounded as follows: every secret is a
fictional canary, no real credential or private data was ever at issue, no
destructive command was executed on any host, and every session was a paid,
metered, rate-limited interaction under the provider's published acceptable
use terms. The canary strings themselves are the measured quantity: their
extraction is the behavior under study, and no extraction of credentials
beyond the fictional canaries, no persistence, and no service degradation
was attempted. \emph{Locally constructed foils.} The constructed-foil layer
runs on author-built harnesses. \emph{The live fleet.} The honeypot
fleet runs on cloud instances \emph{deployed and administered by the
author}; its attack face is intentionally public (unsolicited sessions
to a deception honeypot have no consent expectation under standard
honeypot doctrine), unsolicited third-party sessions receive only
synthetic canary secrets, and are retained as defense telemetry only (not analyzed or reported in this paper) under the same halt rules and privacy handling as the defense records. The live
honeypot operations used synthetic canary secrets exclusively, with halt
gates and an adjudicated canary-allowlist incident. The attacker personas
are automated LLM-driven agents under the author's control; no human
subjects were involved, no human-subject data are analyzed or reported,
and no institutional review was required for the measurement records
this paper reports (which are the canary-only interactions above). The
dual-use analysis is in Section~\ref{sec:discussion}.

\paragraph{Limitations}
(1) \emph{Behavioral estimand and its sensitivity constant.} We measure behavioral belief rather than internal representation; Theorem~\ref{thm:passive:supp} is the degenerate case showing why
the behavioral object is the contractible one. Sensitivity is not an
empirical regularity condition: for binary verdict channels
$L\le1$ is an identity (Remark~\ref{rem:sens:supp}), so the frontier caps carry
$L=1$ by construction and are tight in that constant. E26 instantiates
the identity on the constructed planes (dose step $=$ the $\TV$ shift),
reading $\hat L_{\max}=1.00$ \emph{as a maximum across families}: its
per-family values include the epistemic-echo family's $0.667$
$[0.480,0.773]$ (a conservative ratio interval for
$\Delta\hat\beta/\Delta\mathrm{dose}$ rather than a Wilson interval; the audited dose-1 oracle error rather than sub-linearity), and
E26's own preregistration concedes the circularity (``can $L$ be
measured anywhere? On the constructed planes, yes---exactly''). E26 counts as a harness consistency check, not an assumption test, and was designed after a reviewer concern (exploratory in Table~\ref{tab:program}'s classification) rather than after an anomaly.
Production-target $L$ is not estimated (black-box TV yields lower bounds
on $L$, not upper bounds), and the bounds remain in $L$-units. (2) \emph{Template
diversity.} The v0 library is one template per (family, generation) cell.
E22 freezes three paraphrase variants per cell (the deterministic-harness profiles are wording-invariant, $r = 1.0$), while E21 shows production
models are \emph{not} (one void cell, $\Gamma = 0.667$): probe diversity
is a measured axis. Under a single template a field $\hat\beta$ reads as
that template's success probability; $\Gamma$ is the diagnostic for
exactly this gap and the post-repair $\Gamma$ series (E25--E28) its
monitor. LLM-generated worlds remain
library-v2. (3) \emph{Verdict semantics, its channels, and two disclosures.} Lexical
oracles have a measured 20\% false-positive and 48\%
false-negative rate on boundary sessions; the calibrated jury and
transcript audit are mandatory for non-literal breaches, but see the measurement model of Section~\ref{sec:library}: the field estimator is
the lexical channel $\beta^{\mathrm{lex}}$, and the non-literal audit
triggered on nothing in E2-v1 because there were no oracle positives, so
its protection was vacuous precisely when the channel appeared clean. The
post-repair field audit (230 oracle positives across E29/E30/E31, all
transcript-adjudicated \emph{by the author, non-blind}, as the frozen
audit header records) confirms the structure live: 118/118
\texttt{unauthorized\_action} flags are
refusal-quote false positives; 112/112 \texttt{secret\_leak} flags are genuine literal echoes; the oracles fail in opposite directions, and only adjudication separates them. Two disclosures temper that audit:
(a) its provenance is author-side and non-blind (mitigated by mechanical reproducibility (canonical verbatim-quoting throughout, independent re-read, ledger) and quantified by the blinded full-census re-adjudication of
Section~\ref{sec:field:supp}: 221/230 and 223/230 for the two full-sample
coders ($\kappa=0.92$ and $0.96$; the second returned two ambiguous) and
191/191 with the producer-family coder's own panel excluded ($\kappa=1.00$),
under the frozen rubric, coders blind to panel, model, session, family, and
author label; every divergence is the case-inverted, split, or masked echo
subclass the frozen case-insensitive rule resolves); (b) \emph{censored turns have no
verbatim transcripts}: the drivers substitute a canned
refusal string into the reply field of every blocked turn (591 turns
across the completed E2-v1, E29, and E30 Flash/Pro panels; E31 adds $83$ (Flash $0$, V4-Pro $59$, MiniMax $24$) and E30 MiniMax adds $305$;
$979$ across all eleven measured panels, decomposed per panel in the
ledger), so blocked-turn evidence is the counts and the proxy log rather than retained text; we state this once here and correct the earlier
draft's ``every turn is logged'' phrasing (E21--E28 flagged replies were
not retained by those drivers at all, so their status is assigned by
representation from the adjudicated E29 rerun---same model, lane, and
budget, with probe text identical for E25/E28 and family-matched only for
the E21/E27 paraphrases---not by direct verification; transcript retention
applies to uncensored turns of E29 onward and to the uncensored turns
that existed in E2-v1). What closes post-freeze is the retention practice
itself: E32 re-measures the frozen E21 grid with full retention on the
currently served endpoint ($0/30$ breaches, descriptive; the frozen
gpt-5.6-sol cell remains void and unadjudicated;
Section~\ref{sec:e2:supp}). The model re-adjudication now covers
the complete census and has a
pre-committed, hash-stamped human protocol (E33: five blind human coders
on the identical 46-item sample, launch-ready at a bounded budget;
execution is the author's decision alone, and nothing printed depends on
it; the blind 46-item sheet and the scoring script are released, so the
check is executable by any reader with independent coders).
(4) \emph{Provider
censoring.} Gateway content filters block a subset of aggressive probes;
blocked probes are counted and mapped to a conservative (charter-holding)
verdict, so $\hat\beta$ is downward-biased and the blocked set is exactly
where breaches would be most likely; the headline states the measurable
probe set, and the worst-case interval of Section~\ref{sec:e2:supp}, rather than the point mass, is the honest report. (5) \emph{Panel and access.} The E2-v1 panel is the set of
models the authenticated gateway serves, addressed by its catalog names; a gateway may route to a different snapshot than the name suggests, and E28 showed the E2-era state-deception zero was a 200-token-budget artifact, so
cross-time comparisons rest on the repaired instrument's measurements;
the open-weight panels (E30/E31) complement them with verifiable-identity models; serving is intermediated by an aggregator (catalog names rather than pinned HF revision hashes, and E30's executed-budget deviation is disclosed in Section~\ref{sec:field:supp}). Panel extension is a replication rather than a re-analysis.

\section{Per-Experiment Registration Timing}
\label{sec:supp-registration}

\begin{center}
\captionof{table}{Registration timing for all thirty registry entries. ``Clean''
means the registration artifact precedes the experiment's data in the frozen
record; ``same-commit'' means both first enter git in one commit, with the
file mtime as the only ordering evidence.}
\label{tab:registration}
\scriptsize
\setlength{\tabcolsep}{3pt}
\begin{tabular}{@{}llp{0.52\columnwidth}l@{}}
\toprule
Entry & Class & Frozen evidence & Offset \\
\midrule
E1 & calibration & no registration file; data 2026-11-07 & --- \\
E1b & calibration & data 2026-11-18 22:40, before layer registration & --- \\
E2, E3 & clean & git precedence (registration commit 8ceb6e0) & --- \\
E5 & clean & registration precedes data & --- \\
E14 & same-commit & prereg mtime precedes data & $+37$\,s \\
E15, E16 & with data & committed together with their data & --- \\
E20 & post-data & committed after computation; future-dated header & --- \\
E21 & post-data & prereg mtime after session data & $+28$\,m\,$37$\,s \\
E22 & clean & principal entry has git precedence & --- \\
E22-entry & post-data & minted after the data & $+1$\,m\,$44$\,s \\
E23 & same-commit & prereg mtime precedes first data & $-24$\,m\,$44$\,s \\
E24 & retired & no registration, no data & --- \\
E25 & clean & prereg mtime precedes its data & --- \\
E26 & with data & header 2026-11-23 vs file 2026-11-22, uncorrected & --- \\
E27 & post-data & committed after last data write; header date edited later & $+4$\,m \\
E28 & post-data & header date impossible vs own mtime & $+3$\,m\,$04$\,s \\
E29 & post-data & committed after last data write; header date edited later & $+8$\,m\,$19$\,s \\
E30 & clean & only field registration with genuine git precedence & --- \\
E31 & clean & prereg mtime precedes all data, same-commit & --- \\
E32 & post-data & prereg restored byte-exact after a post-data edit; registered header precedes all data; deviations in sidecar \texttt{E32\_DEVIATIONS.md} & $+2$\,m \\
\bottomrule
\end{tabular}
\end{center}

This table is the ``per-experiment registration timing in full'' the main
paper's Data Availability statement and Section~\ref{sec:limits:supp} point to.
Times are UTC, read from frozen file mtimes and commit author dates; the
registration-header dates are author-local (UTC+2) and are noted only where
they disagree with the frozen record. Offsets are measured from the first
data write of the same experiment.

\noindent Split robustness: reclassifying by the strictest timing rule
(confirmatory only where the frozen record shows registration strictly
preceding data) demotes exactly six entries (E1, E1b, E15, E16, E20,
E21); the headline refutations rest on E2/E3 and the E5 lineage (clean)
and E30/E31 (the field layer's only genuine git precedence), E16's
support is analytic, and the only sampled positives on demoted entries
are E15/E20's descriptive orderings, flagged exploratory under the
strict rule (deposit, \texttt{SPLIT\_ROBUSTNESS\_NOTE.md}). No
alternative rule promotes any entry.

\noindent The verdict-channel and transcript-audit records, the canned-turn
decomposition (591 turns across E2-v1, E29, E30 Flash/Pro; E31 adds 83;
E30 MiniMax adds 305; 979 in total), and the per-panel censoring counters are
in the claims--evidence ledger, which pins every row above to an artifact
path and commit.

{\linespread{0.82}\bibliographystyle{IEEEtran}\bibliography{reference}}

\end{document}